\documentclass[prb,a4paper,twocolumn,superscriptaddress,longbibliography
]{revtex4-2}
\usepackage{multirow}
\usepackage{amssymb}
\usepackage{amsmath}
\usepackage{amsfonts}
\usepackage{graphicx}
\usepackage{bm}
\usepackage{multirow}
\usepackage{float}
\usepackage{comment}
\usepackage{relsize}
\usepackage{cmap}
\usepackage{bbold}
\usepackage{physics}
\usepackage{setspace}
\usepackage{cancel}
\usepackage[dvipsnames]{xcolor}
\usepackage[colorlinks,citecolor=blue,linkcolor=red,urlcolor=blue]{hyperref}

\definecolor{myGray}{gray}{0.9}

\usepackage[final]{pdfpages}
\usepackage{pgffor}

\makeatletter
\AtBeginDocument{\let\LS@rot\@undefined}
\makeatother

\DeclareMathOperator{\sgn}{sgn}

\begin{document}

\title{\hbox{Fluctuating hydrodynamics of two-band fermions under number-conserving dissipation}}

\author{A. A. Lyublinskaya}	

\affiliation{\hbox{L.~D.~Landau Institute for Theoretical Physics, acad. Semenova av. 1-a, 142432 Chernogolovka, Russia}}

\affiliation{Department of Physics, HSE University, 101000 Moscow, Russia}

\author{P. A. Nosov}	

\affiliation{\hbox{Department of Physics, Harvard University, Cambridge, Massachusetts 02138, USA}}

\author{I. S. Burmistrov}	

\affiliation{\hbox{L.~D.~Landau Institute for Theoretical Physics, acad. Semenova av. 1-a, 142432 Chernogolovka, Russia}}

\affiliation{Laboratory for Condensed Matter Physics, HSE University, 101000 Moscow, Russia}

	
\begin{abstract}
Particle--number--conserving dissipation offers a promising route to preparing correlated quantum states, including topologically nontrivial phases. Understanding the associated dynamics requires determining how a classical stochastic hydrodynamic description emerges from microscopic quantum evolution and how conservation laws constrain its fluctuations. Here we derive a long-wavelength, slow-time fluctuation theory for a class of particle--conserving two-band fermionic Lindblad models designed to host an absorbing dark state in which the lower band is filled and the upper band is empty. Starting from a fermionic Keldysh field theory in the weak-dissipation regime, we obtain a Doi--Peliti action describing diffusion, recombination, and impact ionization, with microscopically determined coefficients and non-Gaussian reaction fluctuations. The resulting theory belongs to the family of two-component parity-conserving reaction--diffusion systems. Microscopic particle--number conservation further constrains the allowed reactions and their fluctuations to preserve the total $U(1)$ charge carried by particle and hole excitations, while allowing their total density to change. At the mean-field level, the excitation densities obey coupled Fisher--Kolmogorov--Petrovsky--Piskunov equations, which predict an instability of the absorbing state. Renormalization-group analysis near two dimensions and exact one-dimensional scaling exponents further show that fluctuations weaken but do not eliminate this instability in the thermodynamic limit. The same stochastic theory describes the collective extinction of excitations in a finite system, where an instanton calculation predicts an exponentially long-lived active state before eventual absorption into the dark state. Our results highlight the crucial role of particle--number conservation in shaping absorbing-state criticality in dissipative quantum systems.

\end{abstract}

\maketitle

\section{Introduction}

Open quantum many-body systems with dissipative dynamics have recently become a subject of considerable interest~\cite{Diehl2016,LeHur2018,Skinner2019,Rudner2020,Thompson2023,Diehl2023r}. 
Their particular appeal stems from the possibility of employing dissipation to stabilize correlated stationary states, including states that are inaccessible in equilibrium~\cite{Lechner2013,Piazza2014,Keeling2014,Altman2015,Devoret2015,Kollath2016}. Over the past few decades, a variety of dissipation-induced phases and associated non-equilibrium phase transitions have been found~\cite{Diehl2008,Kraus2008,Verstraete2009,Weimer2010,Diehl2011,Tomadin2011,Bardyn2012,Bardyn2013,Otterbach2014,Koenig2014,Lang2015,Budich2015,Iemini2016,Zhou2017,Gong2017,Goldstein2019,Fisher2019a,Fisher2019b,Shavit2020,Tonielli2020,Yoshida2020,Gau2020a,Gau2020b,Bandyopadhyay2020,Santos2020,Altland2021,Beck2021,Nava2023,Shkolnik2023,Fava2023,Poboiko2023,Perfetto2023,Rowlands_2024,Gerbino2024,Poboiko2024,Yoshida2024,Kawabata2024}.
Dissipative protocols are commonly described by the Gorini-Kossakowski-Sudarshan-Lindblad (GKSL) master equation for the density matrix $\rho$ \cite{Lindblad1976,GKS1976}. A widely studied class consists of fermionic models with quadratic Hamiltonians and jump operators linear in creation and annihilation operators. Such dissipation does not conserve particle number, and the resulting Gaussian dynamics significantly simplifies the theoretical treatment~\cite{Diehl2016,Thompson2023,Prosen2008,Prosen2010}.

Particle--conserving  dissipation has recently attracted considerable attention~\cite{Diehl2023r}, in particular owing to its capacity to stabilize topologically non-trivial steady states \cite{Iemini2016,Tonielli2020,Liu2021,Pokart2026}. However, the kinetics and relaxation in such systems are more intricate: the simplest nontrivial number-conserving jump operators are already bilinear in creation and annihilation operators and generally induce effective interactions even in the absence of Hamiltonian dynamics. These systems also provide a setting for investigating the emergence of classical fluctuating hydrodynamics from microscopic quantum dynamics~\cite{Carollo2017,Huang2025,Hauser2026}. For protocols targeting an absorbing state, the slow dynamics can involve competing processes of recombination and proliferation of charged defects. These processes preserve the net $U(1)$ charge while changing the total defect density, and their competition determines whether the system approaches the target state or sustains an active phase with a finite density of defects. Understanding the role of collective fluctuations in this competition is therefore essential for determining the universal long-time behavior and assessing the robustness of dissipative state preparation.

\begin{figure}[t]
\centerline{\includegraphics[width=\columnwidth]{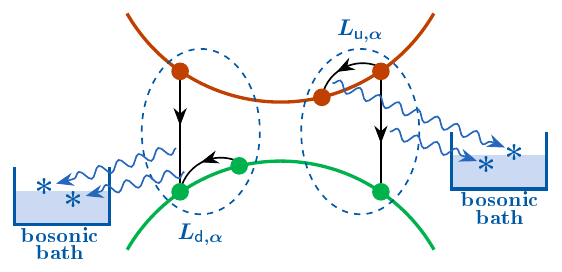}}
\caption{Schematic representation of the fermion spectrum and the action of the jump operators $L_{\textsf{u},\alpha}$ and $L_{\textsf{d},\alpha}$. A single jump operator cannot transfer a particle from the lower band to the upper one.}
\label{Fig:model}
\end{figure}

This question can be addressed within a two-band fermion model with 
number-conserving dissipation designed to stabilize a topological insulator by emptying the upper band and filling the lower one~\cite{Tonielli2020,Lyublinskaya2023} (see Fig.~\ref{Fig:model}). For a finite lattice realization of this model, the engineered dark state has been shown to be the unique stationary state in the half-filled sector~\cite{Pokart2026}. Finite-size uniqueness, however, does not by itself determine the thermodynamic behavior. Global $U(1)$ particle--number conservation supports slow density modes, whose diffusive dynamics leads to a closing Liouvillian gap and diverging relaxation times as the system
size increases~\cite{Nosov2023,Lyublinskaya2023}. The long-time and thermodynamic limits, therefore, need not commute, and the stability of the dark state in the thermodynamic limit remains to be established.

Analytical studies of this model in the weak-dissipation limit 
~\cite{Nosov2023,Lyublinskaya2023,Lyublinskaya2025} have derived coupled Fisher-Kolmogorov-Petrovsky-Piskunov (FKPP) 
equations~\cite{Fisher1937,Kolmogorov1937} for the deterministic evolution of the band densities. These equations are widely used to describe nonlinear front
propagation in various settings~\cite{FKPP1988,FKPP2,FKPP3,Aleiner2016,Zhou2023}. In the present setting, the FKPP equations capture three key processes: diffusion, 
direct transitions from the upper to the lower band (reminiscent of nonradiative 
recombination in semiconductors), and a second-order process in which existing excitations generate additional particle--hole pairs
(analogous to impact ionization)~\cite{Nosov2023,Lyublinskaya2023,Lyublinskaya2025}. 
The latter process generically destabilizes the dark state
within this deterministic description, leading to an active
state with nonzero upper-band occupancy. Recent numerical simulations of finite one-dimensional systems \cite{Pokart2026} confirm the existence of diffusion and impact ionization processes predicted in \cite{Nosov2023,Lyublinskaya2023,Lyublinskaya2025}, but find relaxation to the dark state in the limit where coherent Hamiltonian dynamics is absent, corresponding to the strong-dissipation regime.

These results leave unresolved the fate of the instability predicted at weak dissipation in the thermodynamic limit. In particular, the deterministic FKPP equations~\cite{Cross1993,Smoller1994} do not describe the fluctuations of the underlying reaction--diffusion processes, although such fluctuations
can profoundly alter the phase diagram ~\cite{Kamenev-book2025}. The effects of quantum coherence and fluctuations on reaction kinetics and absorbing-state transitions have been investigated in models without particle--number conservation~\cite{Marcuzzi2016,Buchhold2017,Perfetto2023,
Rowlands_2024,Gerbino2024Keldysh}. In the present setting, however, exact particle--number conservation constrains defect recombination and proliferation to preserve the net $U(1)$ charge. Establishing whether fluctuations suppress defect proliferation and stabilize the engineered dark state therefore requires a microscopic stochastic description that respects this conservation law.

In this work, we investigate the role of fluctuations in the long-wavelength, 
slow-time effective description of this two-band fermion model with 
number-conserving dissipation (see Fig.~\ref{Fig:model}). Starting from the GKSL equation, we formulate a fermionic Keldysh path integral and show how it can be transformed into a bosonic long-distance effective field theory of the Doi--Peliti type \cite{Doi1976,Doi1976b,Peliti1985}. This non-Gaussian action, cf. Eq.~\eqref{eq:S:final}, is our main result: it establishes the emergence of a classical stochastic field theory for the slow band populations in the weak-dissipation regime. We demonstrate how diffusion, nonradiative recombination, and impact ionization emerge in this description, with coefficients determined by the microscopic quantum model. The previously derived FKPP equations, cf. Eq.~\eqref{eq:FKPP:00}, are recovered at the mean-field level of this theory, while Gaussian fluctuations near the homogeneous active state obey the Langevin-type equations, cf. Eq.~\eqref{eq:noisy_Langevin}, characterized by an effective temperature.

Remarkably, the resulting theory belongs to the family of two-component parity-conserving reaction--diffusion (PCRD) systems~\cite{Cardy1996,cardy1998field,tauber2014}. Parity conservation distinguishes this theory from ordinary directed percolation, while global $U(1)$ particle--number conservation further forbids same-species annihilation and distinguishes its critical behavior from that of standard single-component PCRD models~\cite{Kamenev-book2025}. The renormalization group analysis summarized in Eqs.~\eqref{eq:RG:beta}--\eqref{eq:nunu}, together with the exact one-dimensional exponents in Eq.~\eqref{eq:nu:G:d1}, determines the fluctuation-induced scale dependence of the impact-ionization rates. In one dimension, these exponents depend continuously on the ratio of the diffusion coefficients. Branching remains relevant at the annihilation fixed point both near two dimensions and in one dimension. Thus, in these regimes at sufficiently weak dissipation, fluctuations do not protect the engineered dark state from instability towards an active phase with nonzero upper-band occupancy. The same fluctuation theory also describes the rare processes responsible for eventual absorption in finite systems. A spatially uniform instanton calculation, cf. Eq.~\eqref{eq:timeMS:2}, predicts an exponentially long active-state lifetime governed by the collective extinction action. This provides a dynamical
connection between the active thermodynamic phase and
finite-system metastability.

The remainder of this paper is organized as follows.  In Sec.~\ref{Sec:Model}, we introduce the model both in terms of the GKSL equation and via the Keldysh path integral. In Sec.~\ref{Sec:GS-action}, we introduce auxiliary bosonic fields (the so-called $G\Sigma$-action), integrate out the fermions, and discuss the structure of the saddle-point manifold of the resulting action. The hydrodynamic action, obtained as an expansion around the saddle-point solution within the soft-mode sector, is presented in Sec.~\ref{Sec:Hydro-action}. Also in Sec.~\ref{Sec:Hydro-action}, we compute the correction to the hydrodynamic action due to massive modes. The discussion of physics behind 
the hydrodynamic action is presented in Sec. \ref{Sec:Phys}. The role of a system's finite size is 
discussed in detail in Sec. \ref{Sec:finiteL}.
We end the main text with conclusions in Sec.~\ref{Sec:Disc}. Various technical details of the derivation are relegated to the Appendices.

\section{Model\label{Sec:Model}}

\subsection{The GKSL equation}

We study the dissipative dynamics of two-band fermions governed by the GKSL master equation \cite{Lyublinskaya2023,Lyublinskaya2025},
\begin{gather}
\frac{d\rho}{dt} {=} \int\limits_{\bm{x}} 
\Bigl \{ i [\rho,H_{\rm 0}] {+}\sum_{j{=}\{\textsf{a},\alpha\}} \gamma_j
\Bigl (2 L_j \rho L_j^{\dagger} 
{-} \{L_j^{\dagger} L_j, \rho\}\Bigr )\Bigr \} ,
\label{eq:GKSL}
\end{gather}
where $\int_{\bm{x}}{\equiv}\int d^dx$, and the index $j$ runs over band indices $\textsf{a}{=}\textsf{u},\textsf{d}$ and spin indices $\alpha{=}\uparrow,\downarrow$. The unitary dynamics is generated by the translationally invariant Hamiltonian density
\begin{equation}
    H_0 {=} \sum\limits_{\alpha\beta}\psi^{\dag}_{\alpha}(\bm{x}) \hat{h}_{\alpha\beta}\psi_{\beta}(\bm{x}),\quad \hat{h}(\bm{p}){=}\xi_p U_{\bm{p}} \sigma_z U^{\dagger}_{\bm{p}}\;.
\end{equation}
The dispersion $\xi_p$ is a non-negative function of momentum $p{=}|\bm{p}|$, and $\sigma_z{=}{\rm diag}\{1,{-}1\}$ is the standard Pauli matrix. The unitary matrix $U_{\bm{p}}$, which depends on momentum, rotates the fermionic operators from the spin basis to the band basis $c_{\bm{p}} {=} \{c_{\bm{p},\textsf{u}},c_{\bm{p},\textsf{d}}\}^{\texttt{T}}{=} U^{\dagger}_{\bm{p}} \psi_{\bm{p}}$, thereby diagonalizing the single-particle Hamiltonian as $\xi_p \sigma_z$. The jump operators involve another set of fermionic operators: 
$l_{\bm{p},\textsf{a}}{=} v_{\bm{p}} c_{\bm{p},\textsf{a}}$ and $l^\dag_{\bm{p},\textsf{a}}{=} v^*_{\bm{p}} c^\dag_{\bm{p},\textsf{a}}$, where $v_{\bm{p}}$ is a nonzero complex function of momentum:
\begin{equation}
    L_{\textsf{u},\alpha} {=} \psi^{\dag}_{\alpha}(\bm{x})  l_{\textsf{u}}(\bm{x}),\quad L_{\textsf{d},\alpha} {=} \psi_{\alpha}(\bm{x}) l^{\dag}_{\textsf{d}}(\bm{x})\;.
    \label{eq:def:LL}
\end{equation}
The parameters $\gamma_{\textsf{a},\alpha}{>}0$ are the dissipation rates in the model. The considered model generalizes the one of Ref.~\cite{Tonielli2020}, for which $U_{\bm{p}}{=}(p_x {-} ip_y\sigma_z{-}i m \sigma_y)/v_p$, $v_p{=}\sqrt{\xi_p}$, and $\xi_p{=}p^2{+}m^2$.

At half-filling, Eq.~\eqref{eq:GKSL} possesses a stationary solution, the 
dark state, with a fully occupied $\textsf{d}$-band and an empty $\textsf{u}$-band: $\rho{=}|D\rangle \langle D|$, $c^{\dagger}_{\bm{p},\textsf{d}}|D\rangle{=}c_{\bm{p},\textsf{u}}|D\rangle{=}0$. This follows from the fact that $L_{\textsf{u}/\textsf{d},\alpha}$ cannot transfer particles from the $\textsf{d}$-band to the $\textsf{u}$-band (see Fig.~\ref{Fig:model}).

\subsection{Keldysh action}

The GKSL equation~\eqref{eq:GKSL} can be mapped onto an equivalent path integral on the Keldysh contour \cite{Diehl2016,Thompson2023}, with the generating function
\begin{equation}
Z = \int \mathcal{D}[\overline{c},c]\,  e^{i \mathcal{S}_{\rm 0} {+} i \mathcal{S}_{\rm L}},  
\label{eq:Action:Z}
\end{equation}
where the unitary part of dynamics is described by
\begin{equation}
\mathcal{S}_{\rm 0}
=\int\limits_{\bm{p},t}
\sum_{s=\pm} s\,
\overline{c}_{\bm{p},s} \bigl(  i \partial_t - \xi_{\bm{p}}\sigma_z \bigr )  c_{\bm{p},s} . 
\label{eq:Action:Hamiltonian}
\end{equation}
The dissipative part of the action is as follows
\begin{align}
\mathcal{S}_{\rm L} {=} &  i  (2\pi)^d \!\!
\int\limits_{\bm{p_{j}},t}
\! \delta(\bm{p_1}{-}\bm{p_2}{+}\bm{p_3}{-}\bm{p_4}) 
\sum_{s,s^\prime{=}\pm} \hspace{-0.1em}(\delta_{s,s^\prime}{-}
2\delta_{s,{-}}\delta_{s^\prime,{+}})
\notag \\
 & \times \sum_{\textsf{a},\alpha}  \gamma_{\textsf{a},\alpha}\overline{c}_{\bm{p_1},s}(t{+}s\epsilon_{\textsf{a}})[\mathcal{L}^{(\textsf{a},\alpha)}_{\bm{p_2p_1}}]^{\dagger} 
c_{\bm{p_2},s}(t)\notag\\
 & \times
\overline{c}_{\bm{p_3},s^\prime}(t{-}s'\epsilon)\mathcal{L}^{(\textsf{a},\alpha)}_{\bm{p_3p_4}}
c_{\bm{p_4},s^\prime}(t{-}s'(\epsilon{+}\epsilon_{\textsf{a}}))
.
\label{eq:SL:cccc}
\end{align}
Here and below we use the shorthand notation for the momentum and time integrals, $\int_{\bm{p},t}{\equiv}\int dt\int d^d\bm{p}/(2\pi)^d$. The quantity $d$ is the spatial dimension, and $c_{\bm{p},\pm}{=}\{c_{\bm{p},\textsf{u},\pm},c_{\bm{p},\textsf{d},\pm}\}^{\texttt{T}}$ and $\bar{c}_{\bm{p},\pm}{=}\{\bar{c}_{\bm{p},\textsf{u},\pm},\bar{c}_{\bm{p},\textsf{d},\pm}\}$ are Grassmann fields on the forward and backward branches of the Keldysh contour. 
The action $\mathcal{S}_L$, which accounts for the dissipative part of the dynamics, contains four fermionic operators at equal time $t$ and thus formally resembles an instantaneous interaction with momentum and energy relaxation. However, this dissipative coupling connects different branches of the Keldysh contour and requires a specific equal-time regularization \cite{Diehl2016,Tonielli2020,Nosov2023,Lyublinskaya2023}, represented here by the infinitesimal corrections $\epsilon{=}0^+$ and $\epsilon_{\textsf{u,d}}{=}{\pm}\epsilon/3$.
The four matrices $\mathcal{L}^{(\textsf{a},\alpha)}$, which act in band space, are defined as
\begin{equation}
[\mathcal{L}^{(\textsf{u},\alpha)}_{\bm{pq}}]_{\textsf{ab}}{=}v_{\bm{q}} [U_{\bm{p}}^{\dagger}]_{\textsf{a}\alpha}\delta_{\textsf{bu}}, \quad[\mathcal{L}^{(\textsf{d},\alpha)}_{\bm{pq}}]_{\textsf{ab}} {=} {-}v_{\bm{p}}^* [U_{\bm{q}}]_{\alpha\textsf{b}}\delta_{\textsf{ad}}  .
\label{eq:A:matrices:0}
\end{equation}

\subsection{Symmetries of the action}

Lindbladians and the corresponding Keldysh actions are known to possess both strong and weak symmetries \cite{Diehl2016,Buca2012,Albert2014,Diehl2023r}. The Lindblad dynamics \eqref{eq:GKSL} conserves the total particle number that manifests as a strong $U(1)$ symmetry of the action \eqref{eq:SL:cccc} under the transformations 
\begin{equation}
\bar{c}_{\bm{p},s}\to e^{-i\alpha_s}\bar{c}_{\bm{p},s}, \quad c_{\bm{p},s}\to e^{i\alpha_s} c_{\bm{p},s} .
\label{eq:strong:symmetry}
\end{equation}
No other strong symmetry is present in our generic model. As we shall see below, this global strong $U(1)$ symmetry will be of crucial importance, with many implications.

The action \eqref{eq:SL:cccc} has a weak symmetry corresponding to simultaneous translation invariance on both Keldysh branches: 
$\bar{c}_{\bm{p},s}{\to} e^{-i\bm{p}\bm{a}}\bar{c}_{\bm{p},s}$ and $c_{\bm{p},s}{\to} e^{i\bm{p}\bm{a}} c_{\bm{p},s}$. 
Since translation invariance is not a strong symmetry of the Lindbladian in our model, the behavior on short length scales resembles that of disordered fermionic systems.

\subsection{Equivalent bosonic bath}

To make the physics of the model more transparent, it is useful to note that the dissipative term $\mathcal{S}_{\rm L}$ can be viewed as arising from fermion-boson scattering after tracing out the bosonic degrees of freedom \cite{Lyublinskaya2023}. Specifically, we consider an action describing free fermions scattering off random Gaussian bosonic fields $\Phi$ and $\overline{\Phi}$:
\begin{align}
 \mathcal{S}_{\Phi} {=} & \int\limits_{\bm{x},t} \sum_{\alpha{=}1,2}\sum_{s{=}\pm}s 
 \notag \\
 & {\times} \Bigl\{
\overline{l}_{\textsf{u},s}(\bm{x},t{-}s \epsilon){\Phi}^{(\textsf{u},\alpha)}_{s}(\bm{x},t)\psi_{\alpha,\tau}(\bm{x},t{-}2s \epsilon) \notag \\
&  {+} \overline{\psi}_{\alpha,s}(\bm{x},t{-}s \epsilon) \overline{\Phi}^{(\textsf{u},\alpha)}_{s}(\bm{x},t)
l_{\textsf{u},s}(\bm{x},t{-}2s \epsilon) 
\notag \\
&   {+}  \overline{l}_{\textsf{d},s}(\bm{x},t{-}2 s \epsilon)\overline{\Phi}^{(\textsf{d},\alpha)}_{s}(\bm{x},t)\psi_{\alpha,s}(\bm{x},t{-}s \epsilon) \notag \\
&  {+} \overline{\psi}_{\alpha,s}(\bm{x},t{-}2 s \epsilon) {\Phi}^{(\textsf{d},\alpha)}_{s}(\bm{x},t)
l_{\textsf{d},s}(\bm{x},t{-}s\epsilon) 
\Bigr \} .
\label{eq:def:S:Phi}
\end{align}
Here $\epsilon{=}0^+$, and we introduce two additional sets of fermionic fields, $\overline{l}_{\bm{q},\textsf{a}}{=}v^*_{\bm{q}}\overline{c}_{\bm{q},\textsf{a}}$ and $l_{\bm{q},\textsf{a}}{=} v_{\bm{q}} c_{\bm{q},\textsf{a}}$, as well as $\bar{\psi}_{\bm{q}}{=}\bar{c}_{\bm{q}}U^\dag_{\bm{q}}$ and $\psi_{\bm{q}}{=}U_{\bm{q}} c_{\bm{q}}$. These correspond to the fermionic operators $l^\dag_{\textsf{a}}$, $l_{\textsf{a}}$ and $\psi^\dag$, $\psi$ in Eq.~\eqref{eq:def:LL}, respectively. The action $\mathcal{S}_L$ can then be recovered as $\mathcal{S}_L{=}i \langle \mathcal{S}_{\Phi}^2\rangle/2$ after averaging over the Gaussian boson fields $\Phi$ and $\bar{\Phi}$ with the following propagators ($s{=}\pm$):
\begin{align}
\langle {\Phi}^{(\textsf{a},\alpha)}_{s}(\bm{x},t) \overline{\Phi}^{(\textsf{a},\alpha)}_{s}(\bm{x'},t') \rangle & = \gamma_{\textsf{a},\alpha}\delta(t-t'-s \epsilon)\delta(\bm{x}-\bm{x}') ,\notag \\
\langle {\Phi}^{(\textsf{a},\alpha)}_{+}(\bm{x},t) \overline{\Phi}^{(\textsf{a},\alpha)}_{-}(\bm{x'},t') \rangle & = 0 ,\notag \\
\langle {\Phi}^{(\textsf{a},\alpha)}_{-}(\bm{x},t) \overline{\Phi}^{(\textsf{a},\alpha)}_{+}(\bm{x'},t') \rangle & = \gamma_{\textsf{a},\alpha}[\delta(t-t'-\epsilon)
\notag \\ 
 +\delta(t-t'+\epsilon) & +2 \delta(t-t')]\delta(\bm{x}-\bm{x}') .
 \label{eq:boson:c}
\end{align}
These correlation functions imply that the bosons have vanishing occupation numbers. Hence, all elementary fermionic transitions occur via spontaneous emission of bosons (see Fig.~\ref{Fig:model}), which facilitates the realization of the desired dark state with an empty upper band. Once these bosons reach the reservoir, they are removed to maintain the distribution functions in the form of Eq.~\eqref{eq:boson:c}. 

We note that the absence of bosons in the reservoir does not prevent fermions from being excited from the lower band to the upper one. For such a transition to occur, a fermion in the upper band must emit a boson, which, before reaching the reservoir, is absorbed by a fermion in the lower band (see Fig.~\ref{Fig:model}).

\section{$G\Sigma$-action\label{Sec:GS-action}}

As a convenient way to derive the hydrodynamic action, we employ the Luttinger-Ward functional \cite{Luttinger1960}. The corresponding $G\Sigma$-action can be constructed in the standard way \cite{Bagrets2016,Poboiko2023}. After performing the Keldysh rotation (see, e.g., Ref.~\cite{Kamenev2009}) and multiplying the statistical sum in Eq.~\eqref{eq:Action:Z} by unity,
\begin{gather}
	1= \int \mathcal{D}[G,\!\Sigma]\exp\int\limits_{\bm{p_j},t_j} \operatorname{tr}  \Sigma_{\bm{p_1}\bm{p_2}}(t_1,t_2) \Bigl [i c_{\bm{p_2}}(t_2)\bar{c}_{\bm{p_1}}(t_1)\notag \\
    +G_{\bm{p_2}\bm{p_1}}(t_2,t_1)\Bigr ] ,
    \label{eq:unity:res}
\end{gather}
the action can be rewritten in terms of bosonic $4{\times}4$ matrix fields $G$ and $\Sigma$, which are nonlocal in space and time:
\begin{widetext}
\begin{gather}
Z{=} \! \int \! \mathcal{D}[G,\!\Sigma]\,  e^{i\mathcal{S}},\,\,i \mathcal{S}{=}\operatorname{Tr}\ln\left[i\partial_t{-}H_0{-}\Sigma\right]{+}\operatorname{Tr}\Sigma G{+}\frac{(2\pi)^d}{4}\!\int_{\bm{p_{j}},t}\!\delta(\bm{p_1}{-}\bm{p_2}{+}\bm{p_3}{-}\bm{p_4})\sum\limits_{\textsf{a}=\textsf{u},\textsf{d}}\sum_{s,s^\prime{=}\pm} \hspace{-0.1em}(2\delta_{s,s_\textsf{a}}\delta_{{-}s^\prime,s_\textsf{a}}{-}\delta_{s,s^\prime})\notag \\ 
{\times}v_{\bm{p_1}}^*v_{\bm{p_4}}\Big\{\sum\limits_{\textsf{b}=\textsf{u},\textsf{d}}\operatorname{tr_K}[G_{\bm{p_4}\bm{p_1}}(t{-}s\delta_{s,s^\prime}\epsilon_\textsf{a}{-}s\delta_{s,-s^\prime}\epsilon,t)]_{\textsf{aa}}A_{s'}[U^\dag_{\bm{p_3}}\hat{\gamma}_{\textsf{a}}U_{\bm{p_2}}G_{\bm{p_2}\bm{p_3}}(t{+}s\delta_{s,s^\prime}\epsilon_\textsf{a}{+}s\delta_{s,-s^\prime}\epsilon,t)]_{\textsf{bb}}A_{s} \notag \\ 
{-}\bigl [\operatorname{tr_K}(G_{\bm{p_4}\bm{p_3}}(t{-}s\epsilon_\textsf{a},t)A_s)U^\dag_{\bm{p_3}}\hat{\gamma}_{\textsf{a}}U_{\bm{p_2}}\operatorname{tr_K}(G_{\bm{p_2}\bm{p_1}}(t{-}s'\epsilon_\textsf{a},t)A_{s'})\bigr ]_{\textsf{aa}}\Big\}.\label{eq:S:GSigma}
\end{gather}
\end{widetext}
Here $\operatorname{tr_K}$ denotes the trace over Keldysh indices only, while $\operatorname{Tr}$ denotes the full trace including convolution in momentum and time. We also introduce the following notations:
\begin{equation}
    \hat{\gamma}_{\textsf{a}}=\begin{pmatrix}
			\gamma_{\textsf{a},\uparrow}&0\\
			0&\gamma_{\textsf{a},\downarrow}
            \end{pmatrix},\quad A_{\pm}=\tau_1{\pm}\tau_0,\quad s_{\textsf{u,d}}=\pm1.
\end{equation}
where $\tau_0$ is the unit matrix and $\tau_1$ is the Pauli matrix; both act in Keldysh space.

The field $G$ plays the role of the Green's function, while $\Sigma$ is the self-energy. A subtle point should be noted here. The introduction of the $G\Sigma$-action for an interacting fermionic action is a kind of Hubbard-Stratonovich transformation. To express $\mathcal{S}_L$ in terms of $G$, one must choose the combinations of the fermion fields $c$ and $\bar{c}$ that will be substituted by $G$. Assuming that $G$ (and $\Sigma$) are slowly varying fields, one must include both Hartree and Fock contributions to this substitution \cite{Poboiko2023}. If the fields are not slow, one has to take into account only one among two terms quadratic in $G$ in Eq.~\eqref{eq:S:GSigma} (see Sec.~\ref{Sec:Massive}).

\subsection{Structure of the saddle point solution}

From now on, we work with the action~\eqref{eq:S:GSigma}. As usual, to derive the low-energy effective action, one must examine the saddle-point solution. The saddle-point equations are obtained by varying the action with respect to $\Sigma$ and $G$. Varying Eq.~\eqref{eq:S:GSigma} with respect to $G$, we obtain
\begin{widetext}
\begin{align}
	[\Sigma_{\bm{p}\bm{p'}}(t,t')]_{\textsf{ab}}{=}\frac{(2\pi)^d}{4}\delta(t{-}t')&\!\int\limits_{\bm{k},\bm{k'}}\!\delta(\bm{p}{-}\bm{p'}{+}\bm{k}{-}\bm{k'})\!\sum_{s,s^\prime{=}\pm} \hspace{-0.1em}\Big\{(2\delta_{s,s_\textsf{b}}\delta_{{-}s^\prime,s_\textsf{b}}{-}\delta_{s,s^\prime})v_{\bm{k}}^*v_{\bm{p'}}A_s\bigl [U^\dag_{\bm{p}}\hat{\gamma}_{\textsf{b}}U_{\bm{k'}}\operatorname{tr_K}(G_{\bm{k'}\bm{k}}(t{-}s'\epsilon_\textsf{b},t)A_{s'})\bigr ]_{\textsf{ab}}\notag \\ 
	&{+}(2\delta_{s,s_\textsf{a}}\delta_{{-}s^\prime,s_\textsf{a}}{-}\delta_{s,s^\prime})v_{\bm{p}}^*v_{\bm{k'}}A_{s'}\bigl [\operatorname{tr_K}(G_{\bm{k'}\bm{k}}(t{-}s\epsilon_\textsf{a},t)A_s)U^\dag_{\bm{k}}\hat{\gamma}_{\textsf{a}}U_{\bm{p'}}\bigr ]_{\textsf{ab}}
    \notag \\
    & {-}\sum\limits_{\textsf{c}=\textsf{u},\textsf{d}} (2\delta_{s,s_\textsf{c}}\delta_{{-}s^\prime,s_\textsf{c}}{-}\delta_{s,s^\prime}) v_{\bm{k}}^*v_{\bm{k'}}A_{s}
     [G_{\bm{k'}\bm{k}}(t{-}s\delta_{s,s^\prime}\epsilon_\textsf{c}{-}s\delta_{s,-s^\prime}\epsilon,t)]_{\textsf{cc}}A_{s'}[U^\dag_{\bm{p}}\hat{\gamma}_{\textsf{c}}U_{\bm{p'}}]_{\textsf{ab}} \notag\\ 
	& {-}\delta_{\textsf{ab}}\sum\limits_{\textsf{c}=\textsf{u},\textsf{d}}(2\delta_{s,s_\textsf{a}}\delta_{{-}s^\prime,s_\textsf{a}}{-}\delta_{s,s^\prime})v_{\bm{p}}^*v_{\bm{p'}}A_{s'}[U^\dag_{\bm{k}}\hat{\gamma}_{\textsf{a}}U_{\bm{k'}}G_{\bm{k'}\bm{k}}(t{+}s\delta_{s,s^\prime}\epsilon_\textsf{a}{+}s\delta_{s,-s^\prime}\epsilon,t)]_{\textsf{cc}}A_{s}\Big\}.
\label{eq:saddle:G}
\end{align}
\end{widetext}

This equation is exact because the action in Eq.~\eqref{eq:S:GSigma} depends quadratically on $G$. Varying with respect to $\Sigma$ yields the Dyson equation
\begin{equation}
G=\left[i\partial_t{-}H_0{-}\Sigma\right]^{-1} ,
\label{eq:saddle:Sigma}
\end{equation}
which is, however, restricted to the saddle-point approximation. It is natural to seek a solution of Eqs.~\eqref{eq:saddle:G} and \eqref{eq:saddle:Sigma} in which $\Sigma$ is diagonal in band and momentum space and independent of time:
\begin{equation}
\underline{\Sigma}_{\bm{p}\bm{p'}}(t,t'){=}(2\pi)^{d}\delta(t{-}t')\delta(\bm{p}{-}\bm{p'})
\begin{pmatrix}
\underline{\Sigma}_{\textsf{u},\bm{p}} & 0 \\
0 & \underline{\Sigma}_{\textsf{d},\bm{p}}
\end{pmatrix} .\label{eq:Sigma:diagonal}
\end{equation}
The details of the calculation are presented in Appendix~\ref{App:Saddle}. Indeed, one finds the following exact solution:
\begin{equation}
        \underline{\Sigma}_{\textsf{a}\bm{p}}{=}-i\bar{\gamma}_\textsf{a}|v_{\bm{p}}|^2\begin{pmatrix}
		1{-}s_{\textsf{a}}\pi_{\textsf{a}}&2s_{\textsf{a}}{-}\pi_{\textsf{a}}\\
		\pi_{\textsf{a}}&s_{\textsf{a}}\pi_{\textsf{a}}{-}1
	\end{pmatrix} ,
\label{eq:Sigma:saddle}
\end{equation}
where $\pi_{\textsf{a}}$ is an arbitrary complex constant. Correspondingly, the solution of Eqs.~\eqref{eq:saddle:G} and \eqref{eq:saddle:Sigma} for the Green's function is
\begin{equation}
    \underline{G}_{\bm{p}\bm{p}'}(\varepsilon){=}(2\pi)^{d}\delta(\bm{p}{-}\bm{p}')
    \begin{pmatrix}
        \underline{G}_{\textsf{u},\bm{p}}(\varepsilon) & 0 \\
        0 & \underline{G}_{\textsf{d},\bm{p}}(\varepsilon)
    \end{pmatrix} ,
\end{equation}
with
\begin{equation}
  \underline{G}_{\textsf{a},\bm{p}}^{-1}(\varepsilon){=}\varepsilon{-}\xi_{\bm{p}} s_{\textsf{a}}{-}\underline{\Sigma}_{\textsf{a},\bm{p}} .
\end{equation}
Below, we use the following representation for the saddle-point Green's function:
\begin{gather}
\underline{G}_{\textsf{a}\bm{p}}(\varepsilon){=}\frac{1}{2}\sum\limits_{\sigma=\pm}\mathcal{G}_{\textsf{a}\bm{p}}^{\sigma}(\varepsilon)\left[1{+}\sigma\begin{pmatrix}
		1{-}s_{\textsf{a}}\pi_{\textsf{a}}&2s_{\textsf{a}}-\pi_{\textsf{a}}\\
		\pi_{\textsf{a}}&s_{\textsf{a}}\pi_{\textsf{a}}{-}1
	\end{pmatrix}\right],\label{eq:G:saddle}
    \end{gather}
    where
\begin{equation}
    \mathcal{G}_{\textsf{a}\bm{p}}^{\sigma}(\varepsilon)=(\varepsilon{-}s_{\textsf{a}}\xi_{\bm{p}}{+} i\sigma \bar{\gamma}_{\textsf{a}}|v_{\bm{p}}|^2)^{-1}
    \label{eq:Gst}
\end{equation}
has retarded (advanced) structure for $\sigma{=}+$ ($\sigma{=}-$). Finally, we define
\begin{equation}
 \bar{\gamma}_{\textsf{a}}{=}\int_{\bm{p}}[U^{\dagger}_{\bm{p}}\hat{\gamma}_{\textsf{a}}U_{\bm{p}}]_{\textsf{aa}} .   
\end{equation}
For $\pi_{\textsf{a}}{=}0$, the Green's function in Eq.~\eqref{eq:G:saddle} reduces to that obtained within the self-consistent Born approximation \cite{Tonielli2020,Nosov2023}. This Green's function corresponds to the distribution function $(1{-}s_\textsf{a})/2$ for $c$-fermions in the $\textsf{a}$-band and thus describes the dark state with an empty upper band.
We note that the dark state is the ground state of the Hamiltonian and can be considered as a state corresponding to zero temperature, $T{=}0$.

We note that both the saddle-point self-energy in Eq.~\eqref{eq:Sigma:saddle} and the Green's function in Eq.~\eqref{eq:G:saddle} depend linearly on $\pi_{\textsf{a}}$. This is a consequence of the fact that the matrix on the right-hand side of Eq.~\eqref{eq:Sigma:saddle} has eigenvalues equal to $\pm 1$.

\subsection{Symmetries of the saddle-point manifold}

The strong $U(1)$ symmetry in Eq.~\eqref{eq:strong:symmetry} suggests that the parameters $\pi_{\textsf{a}}$ may be related to the parameters $\alpha_{\pm}$. To clarify the meaning of $\pi_{\textsf{a}}$, it is convenient to rewrite the solution in Eq.~\eqref{eq:Sigma:saddle} as
\begin{equation}
    \underline{\Sigma}_{\textsf{a}\bm{p}}{=}-i\bar{\gamma}_\textsf{a}|v_{\bm{p}}|^2
    e^{i \varphi_{\textsf{a}}\tau_1}
    \begin{pmatrix}
		1&2s_{\textsf{a}}\\
		0&-1
	\end{pmatrix}e^{-i \varphi_{\textsf{a}}\tau_1} ,
\end{equation}
where $\pi_{\textsf{a}}$ and $\varphi_{\textsf{a}}$ are related by
\begin{equation}
    \pi_{\textsf{a}} = i \sin 2\varphi_{\textsf{a}} +2 s_{\textsf{a}}\sin^2\varphi_{\textsf{a}}.
\label{eq:pi:phi}
\end{equation}
We note that the above relation demonstrates again that, generically, $\pi_{\textsf{a}}$ is a complex parameter. 

The $U(1)$ symmetry~\eqref{eq:strong:symmetry} acts on the self-energy and the Green's function as a rotation $\exp[i \alpha_q \tau_1]$ where $\alpha_q{=}(\alpha_+{-}\alpha_-)/2$ is the quantum component of the $U(1)$ transformation. Hence, the parameter $\pi_{\textsf{a}}$ is indeed connected to the strong $U(1)$ symmetry of the action. Remarkably, the saddle-point solution possesses an extended $[U(1)]_{\textsf{u}}{\times} [U(1)]_{\textsf{d}}$ symmetry, corresponding to particle number conservation in each band separately.

\section{Hydrodynamic action\label{Sec:Hydro-action}}

The saddle-point solution \eqref{eq:Gst} for the Green's function suggests that the decay of single-particle excitations within each band is characterized by a timescale $\tau_{p,\textsf{a}}=1/(\bar{\gamma}_{\textsf{a}}|v_{\bm{p}}|^2)$. In the present problem, this timescale acts as the elastic scattering time in disordered systems. By analogy with disordered systems, we introduce a mean free path $l_{p,\textsf{a}}=\tau_{p,\textsf{a}} (\partial \xi_{\bm{p}}/\partial p)$. In this section, we focus on the effective action describing the dynamics of the system at times much larger than $\max\limits_{p,\textsf{a}} \tau_{p,\textsf{a}}$ and length scales much larger than 
\begin{equation}
l=\max\limits_{p,\textsf{a}} l_{p,\textsf{a}}  = \max\limits_{p,\textsf{a}}
\frac{\partial \xi_{\bm{p}}/\partial p}{\bar{\gamma}_{\textsf{a}}|v_{\bm{p}}|^2} .
\label{eq:l:UV}
\end{equation}

\subsection{Hierarchy of modes}

The saddle-point action, obtained by substituting the saddle-point solutions~\eqref{eq:Sigma:saddle} and \eqref{eq:G:saddle} into Eq.~\eqref{eq:S:GSigma}, does not depend on the parameters $\pi_{\textsf{a}}$. Therefore, one could try to construct the zero modes' action by allowing these parameters to have a slow spatial and time dependence: $\pi_{\textsf{a}} \to \pi_{\textsf{a}}(\bm{x},t)$. Such a spatial and time-varying field does not satisfy the saddle-point equations. However, even in this case the resulting action is independent of the $\pi_{\textsf{a}}(\bm{x},t)$ field (see Sec.~\ref{Sec:sub:Deriv}).   

Since the saddle-point Green's function in Eq.~\eqref{eq:G:saddle} has a nonzero anti-Keldysh component proportional to $\pi_{\textsf{a}}$, the field $\pi_{\textsf{a}}$ is conjugate to the particle density in the corresponding band. The results of Refs.~\cite{Nosov2023,Lyublinskaya2023,Lyublinskaya2025} suggest that the densities in each band are slow modes with diffusive spreading. However, they are not exact zero modes of the saddle-point action, because they interact with each other via nonradiative recombination. We will refer to such modes as soft modes. They describe deviations of the self-energy and the Green's function (both still diagonal in momentum space) from the saddle-point solution. 

Finally, there are modes $\underline{\Sigma}_{\bm{p}\bm{p'}}$ and $\underline{G}_{\bm{p}\bm{p}'}$ with non-nearby momenta. Such modes describe standard massive fluctuations around the saddle point. Their contribution to the effective action can typically be neglected. However, as we will see below, these are precisely the modes responsible for impact ionization processes, since such processes require transitions from one band to the other.

\subsection{Contribution from  the soft modes}

\subsubsection{Derivativeless terms}

The spreading of the particle density through the system is described by soft modes, which are fluctuations around the saddle-point approximation, see Eqs.~\eqref{eq:Sigma:saddle}--\eqref{eq:G:saddle}, that remain diagonal in momentum and band spaces. To introduce them, we need to parametrize ${\Sigma}_{\textsf{a}\bm{p}}$ and $G_{\textsf{a}\bm{p}}$. We start with the following general ansatz for the band-diagonal self-energy:
\begin{gather}
	\Sigma^{\mathrm h}_{\textsf{a}\bm p}{=}\chi_{\textsf{a}\bm{p}}\tau_0{-}i\bar{\gamma}_{\textsf{a}}|v_{\bm{p}}|^2\bigg[
    (1{+}\lambda_{\textsf{a}\bm{p}})\!\begin{pmatrix}
        1&2s_{\textsf{a}}\\
		0&-1
	\end{pmatrix}
     \notag\\
    {+}
    \eta_{\textsf{a}\bm{p}}\!\begin{pmatrix}
        0&2\\
		0&0
	\end{pmatrix}{-}\pi_{\textsf{a}\bm{p}}\!\begin{pmatrix}
		s_{\textsf{a}}&1\\
		{-}1&{-}s_{\textsf{a}}
	\end{pmatrix}\bigg],
    \label{eq:Sigma:h}
\end{gather}
where $\chi_{\textsf{a}\bm{p}}$, $\lambda_{\textsf{a}\bm{p}}$, $\eta_{\textsf{a}\bm{p}}$, and $\pi_{\textsf{a}\bm{p}}$ are some parameters. Note that since $\Sigma^{\mathrm h}_{\textsf{a}\bm p}$ is not the saddle-point self-energy, we allow for a possible momentum dependence of the parameter $\pi_{\textsf{a}\bm{p}}$. We restrict ourselves to band-diagonal fluctuations near the saddle point. Off-diagonal fluctuations are not soft and will be addressed separately below in Sec.~\ref{Sec:Massive}.

Formally, the parametrizations of the self-energy and  the Green's function should be independent and expressed in terms of two separate sets of four scalar modes. However, the parameters entering the Green's function and the self-energy are related by the exact relation in Eq.~\eqref{eq:saddle:G}. Owing to this equation, it is sufficient to use a single set of soft modes $\chi_{\textsf{a}\bm{p}}$, $\lambda_{\textsf{a}\bm{p}}$, $\eta_{\textsf{a}\bm{p}}$, and $\pi_{\textsf{a}\bm{p}}$ for the derivation of the effective action up to second order in the soft modes $\chi_{\textsf{a}\bm{p}}$, $\lambda_{\textsf{a}\bm{p}}$, and $\eta_{\textsf{a}\bm{p}}$ (see Appendix~\ref{App:Hydro}). The parametrization of the Green's function can then be written as 
\begin{gather}
	G^{\mathrm h}_{\textsf{a}\bm{p}}(\varepsilon){=}\sum\limits_{\sigma=\pm}\frac{(1{+}\sigma Q_{\textsf{a}\bm{p}})/2}{\varepsilon{-}s_{\textsf{a}}\xi_{\bm{p}}{-}\chi_{\textsf{a}\bm{p}}{+}i\sigma \bar{\gamma}_\textsf{a}|v_{\bm{p}}|^2 Z_{\textsf{a}\bm{p}}},\label{eq:G:h}
\end{gather}
where $Z_{\textsf{a}\bm{p}}=\sqrt{(1{+}\lambda_{\textsf{a}\bm{p}})^2{+}2\pi_{\textsf{a}\bm{p}}\eta_{\textsf{a}\bm{p}}}$. Also we introduce the notation
\begin{gather}
	Q_{\textsf{a}\bm{p}}{=}\frac{1}{\sqrt{1{+}2\Pi_{\textsf{a}\bm{p}}\Phi_{\textsf{a}\bm{p}}}}\!\begin{pmatrix}
			1{-}s_{\textsf{a}}\Pi_{\textsf{a}\bm{p}}&2s_{\textsf{a}}{+}2\Phi_{\textsf{a}\bm{p}}{-}\Pi_{\textsf{a}\bm{p}}\\
			\Pi_{\textsf{a}\bm{p}}&s_{\textsf{a}}\Pi_{\textsf{a}\bm{p}}{-}1
		\end{pmatrix}\!,\label{eq:Q}
\end{gather}
where 
\begin{equation}
	\Pi_{\textsf{a}\bm{p}}=\frac{\pi_{\textsf{a}\bm{p}}}{1{+}\lambda_{\textsf{a}\bm{p}}},\quad\Phi_{\textsf{a}\bm{p}}=\frac{\eta_{\textsf{a}\bm{p}}}{1{+}\lambda_{\textsf{a}\bm{p}}}.\label{eq:PiPhi:1}
\end{equation}
We note that the matrix $Q_{\textsf{a}\bm{p}}$ satisfies $Q^2_{\textsf{a}\bm{p}}{=}1$.

Before proceeding further, it is instructive to discuss the physical meaning of the soft modes introduced in Eq.~\eqref{eq:Sigma:h}. As can be seen from Eq.~\eqref{eq:G:h}, the parameter $\chi_{\textsf{a}\bm{p}}$ describes the renormalization of the bare fermion spectrum due to dissipation. It is natural to assume that $\chi_{\textsf{a}\bm{p}}$ is real. We next compute the deviation of the particle density in the $\textsf{a}$-band from its value in the engineered dark state:
\begin{align}
 \delta n_{\textsf{a}} &= \int\limits_{\bm{p}}  \Bigl[ \frac{s_{\textsf{a}}}{2} -\frac{i}{2}\int\limits_{\varepsilon} \tr_{\rm K} \tau_1 G^{\mathrm h}_{\textsf{a}\bm{p}}(\varepsilon) \Bigr] \notag \\
 & = \frac{1}{2}\int\limits_{\bm{p}} \Bigl[ s_{\textsf{a}}
 - \frac{s_{\textsf{a}}+\Phi_{\textsf{a}\bm{p}}}
 {\sqrt{1+2\Pi_{\textsf{a}\bm{p}}\Phi_{\textsf{a}\bm{p}}}} \Bigr].
 \label{eq:density:def}
\end{align}

For $\delta n_{\textsf{a}}$ to be real, the parameters $\Phi_{\textsf{a}\bm{p}}$ and $\Pi_{\textsf{a}\bm{p}}$ must be real. This, in turn, implies that $\lambda_{\textsf{a}\bm{p}}$, $\pi_{\textsf{a}\bm{p}}$, and $\eta_{\textsf{a}\bm{p}}$ are also real. We note that in accordance with Eq. \eqref{eq:pi:phi}, a real field $\pi_{\textsf{a}}$ implies purely imaginary angle, $\phi_{\textsf{a}}{=}{-}i s_{\textsf{a}} \psi_{\textsf{a}}$, where $\psi_{\textsf{a}}$ is real, such that $s_{\textsf{a}}\pi_{\textsf{a}}{=}1{-
}\exp({-}2\psi_{\textsf{a}})$.

Next, using the parametrizations in Eqs.~\eqref{eq:Sigma:h} and \eqref{eq:G:h}, we compute the corresponding action:
\begin{gather}
	i\mathcal{S}^{\mathrm h}=-\operatorname{Tr}\ln G^{\mathrm h}+\operatorname{Tr}\Sigma^{\mathrm h}G^{\mathrm h}+i\mathcal{S}_{\mathrm L}^{\mathrm h}.\label{eq:S:h}
\end{gather}
Here $\mathcal{S}_{\mathrm L}^{\mathrm h}$ is obtained from the last term of the action in Eq.~\eqref{eq:S:GSigma} by substituting $G$ with $G^{\mathrm h}$. 
We then find
\begin{gather}
  \operatorname{Tr}\ln G^{\mathrm h}= \operatorname{Tr}\Sigma^{\mathrm h}G^{\mathrm h}{=}{-}\!\!\sum\limits_{\textsf{a}=\textsf{u},\textsf{d}}\int_{\bm{p},\bm{x},t}\bar{\gamma}_{\textsf{a}}|v_{\bm{p}}|^2Z_{\textsf{a}\bm{p}} ,\label{eq:TrSigmaG:h}
  \end{gather}
and
  \begin{gather}
    i\mathcal{S}_{\mathrm L}^{\mathrm h}{=}{-}\beta\int_{\bm{x},t}(\Pi_{\textsf{u}}{-}\Pi_{\textsf{d}}{+}\Pi_{\textsf{u}}\Pi_{\textsf{d}})\Phi_{\textsf{u}}\Phi_{\textsf{d}} + O(\Phi^3_{\textsf{a}}). \label{eq:SL:h}
\end{gather}
Here we assume the following specific dependence of the parameters $\Pi_{\textsf{a}\bm{p}}$ and $\Phi_{\textsf{a}\bm{p}}$:
\begin{equation}
\Pi_{\textsf{a}\bm{p}}\equiv\Pi_{\textsf{a}},\quad\Phi_{\textsf{a}\bm{p}}\equiv -\frac{2[U^\dag_{\bm{p}}\hat{\gamma}_{\textsf{a}}U_{\bm{p}}]_{\textsf{aa}}|v_{\bm{p}}|^{-2}}{\int_{\boldsymbol{k}} [U_{\boldsymbol{k}}^{\dagger}\hat{\gamma}_{\textsf{a}}U_{\boldsymbol{k}}]_{\textsf{aa}}|v_{\bm{k}}|^{-2}}\Phi_{\textsf{a}},\label{eq:PiPhi:2}
\end{equation}
in order to eliminate the terms linear in both $\Pi_{\textsf{a}}$ and $\Phi_{\textsf{a}}$ (see Appendix~\ref{App:Hydro}). In other words, generically, fluctuations around the saddle point are massive in the sense that there is a quadratic term in the action. However, this term can be avoided by a suitable choice of the momentum dependence of the fluctuations. Since the contributions from $\operatorname{Tr}\ln G^{\mathrm h}$ and $\operatorname{Tr}\Sigma^{\mathrm h}G^{\mathrm h}$ cancel each other, we find that the action $\mathcal{S}^{\mathrm h}$ starts only at second order in $\Phi_{\textsf{a}}$ and involves only combinations of $\Pi_{\textsf{a}}$ and $\Phi_{\textsf{a}}$, rather than all four soft modes parametrizing the self-energy and the Green's function.

The coefficient $\beta$ in Eq.~\eqref{eq:SL:h} is expressed in terms of the model parameters as
\begin{gather}
    \beta{=}\frac{\sum_{\textsf{a}}2 \bar{\gamma}_{\bar{\textsf{a}}}\int_{\bm{k}}[U^\dag_{\bm{k}}\hat{\gamma}_{\bar{\textsf{a}}}U_{\bm{k}}]_{\textsf{aa}}[U^\dag_{\bm{k}}\hat{\gamma}_{\textsf{a}}U_{\bm{k}}]_{\textsf{aa}}|v_{\bm{k}}|^{-2}}{\int_{\boldsymbol{k}} [U_{\boldsymbol{k}}^{\dagger} \hat{\gamma}_{\textsf{u}} U_{\boldsymbol{k}}]_{\textsf{uu}}|v_{\bm{k}}|^{-2}\int_{\boldsymbol{k}} [U_{\boldsymbol{k}}^{\dagger}\hat{\gamma}_{\textsf{d}}U_{\boldsymbol{k}}]_{\textsf{d}\textsf{d}}|v_{\bm{k}}|^{-2}}.\label{eq:beta} 
\end{gather}
We emphasize that $\beta$ coincides with the nonradiative recombination rate computed in Ref.~\cite{Lyublinskaya2025}.

\subsubsection{Terms with spatial and time derivatives\label{Sec:sub:Deriv}}

To derive a full hydrodynamic action for the soft modes, we assume that they vary slowly in space and time:
$\chi_{\textsf{a}\bm{p}}{\to}\chi_{\textsf{a}\bm{p}}(\bm{x},t)$, $\lambda_{\textsf{a}\bm{p}}{\to}\lambda_{\textsf{a}\bm{p}}(\bm{x},t)$, $\pi_{\textsf{a}\bm{p}}{\to}\pi_{\textsf{a}\bm{p}}(\bm{x},t)$, and $\eta_{\textsf{a}\bm{p}}{\to}\eta_{\textsf{a}\bm{p}}(\bm{x},t)$. A remark is in order here. The fields $G$ and $\Sigma$ in Eq.~\eqref{eq:unity:res} originally depend on momenta. Therefore, we can define an object 
\begin{equation}
\Sigma_{\bm{p}}(\bm{x},t)=\int_{\bm{q}} \Sigma_{\bm{p_{+}}\bm{p_{-}}}(t,t)\exp(i\bm{q}\bm{x}),
\end{equation}
where $\bm{p_{\pm}}{=}\bm{p}{\pm} \bm{q}/2$, and similarly for 
\begin{equation}
G_{\bm{p},\varepsilon}(\bm{x},t){=}
\int_{\bm{q},T} G_{\bm{p_{+}}\bm{p_{-}}}(t_+,t_-)\exp(i\bm{q}\bm{x}{+}i \varepsilon T), 
\end{equation}
with $t_{\pm}{=}t{\pm} T/2$. The dependence of $\Sigma_{\bm{p}}(\bm{x},t)$ on $\bm{x}$ and $t$ induces a similar dependence in the soft modes. The slowness of this dependence implies that typically $p x{\gg} 1$ and $t {\gg} T$. 

Next, we proceed with the following parametrization of the self-energy, see Eq.~\eqref{eq:Sigma:h}:
\begin{align}
	\Sigma^{\mathrm h}_{\textsf{a}\bm p} & =\chi_{\textsf{a}\bm{p}}\tau_0{-}i\bar{\gamma}_{\textsf{a}}|v_{\bm{p}}|^2 Z_{\textsf{a}\bm{p}}Q_{\textsf{a}\bm{p}}  \notag \\
    & = \chi_{\textsf{a}\bm{p}}\tau_0 {-} i\bar{\gamma}_{\textsf{a}}|v_{\bm{p}}|^2 Z_{\textsf{a}\bm{p}} \mathcal{W}^{-1}_{\textsf{a}\bm{p}}\tau_3 \mathcal{W}_{\textsf{a}\bm{p}} .
    \label{eq:Sigma:h:1}
\end{align}
 Here the matrix 
 \begin{equation}
     \mathcal{W}_{\textsf{a}\bm{p}} = \frac{1}{2}\begin{pmatrix}
    \frac{\sqrt{1+2 \Pi_{\textsf{a}\bm{p}}\Phi_{\textsf{a}\bm{p}}}+1-s_{\textsf{a}}\Pi_{\textsf{a}\bm{p}}}{2s_{\textsf{a}}-\Pi_{\textsf{a}\bm{p}}+2\Phi_{\textsf{a}\bm{p}}}  & 1 \\
    \frac{\sqrt{1+2 \Pi_{\textsf{a}\bm{p}}\Phi_{\textsf{a}\bm{p}}}-1+s_{\textsf{a}}\Pi_{\textsf{a}\bm{p}}}{2s_{\textsf{a}}-\Pi_{\textsf{a}\bm{p}}+2\Phi_{\textsf{a}\bm{p}}} & 
    -1
     \end{pmatrix} 
 \end{equation}
diagonalizes $Q_{\textsf{a}\bm{p}}$. Substituting the above representation into the term $\operatorname{Tr}\ln G^{\mathrm h}$, we find
\begin{align}
-\operatorname{Tr}\ln G^{\mathrm h}  \simeq &
\sum_{\textsf{a}} \int\limits_{\bm{x},t,\bm{p},\varepsilon} \tr_K \ln \Bigl (\varepsilon {-} s_{\textsf{a}} \xi_{\bm{p}}
{+}i \tau_3 \bar{\gamma}_{\textsf{a}} |v_{\bm{p}}|^2 Z_{\textsf{a}\bm{p}} \notag \\
& {\color{black}-}\chi_{\textsf{a}\bm{p}}
{+}i \mathcal{W}_{\textsf{a}\bm{p}}\partial_t \mathcal{W}^{-1}_{\textsf{a}\bm{p}}{+} i s_{\textsf{a}} \mathcal{W}_{\textsf{a}\bm{p}}\nabla \mathcal{W}^{-1}_{\textsf{a}\bm{p}} \partial_{\bm{p}} \xi_{\bm{p}} \notag \\
& {+} \frac{s_{\textsf{a}} }{2}  \mathcal{W}_{\textsf{a}\bm{p}}\nabla_\alpha\nabla_\beta \mathcal{W}^{-1}_{\textsf{a}\bm{p}}\partial_{p_\alpha}\partial_{p_\beta} \xi_{\bm{p}}
\Bigr )
\end{align}
Expanding the above expression up to first order in the time derivative and to second order in spatial gradients, we obtain 
\begin{gather}
-\operatorname{Tr}\ln G^{\mathrm h} \simeq \sum\limits_{\textsf{a}}\int_{\bm{x},t,\bm{p}}
\Bigl [ \bar{\gamma}_{\textsf{a}}|v_{\bm{p}}|^2Z_{\textsf{a}\bm{p}}  
 {-} \frac{1}{2} \Pi_{\textsf{a}\bm{p}}\partial_t \Phi_{\textsf{a}\bm{p}} 
 \notag \\
 {+} \frac{
(\nabla_{\bm{p}}\xi_{\bm{p}})^2}{4 d\bar{\gamma}_{\textsf{a}}|v^2_{\bm{p}}|} \Pi_{\textsf{a}\bm{p}} \nabla^2 \Phi_{\textsf{a}\bm{p}}\Bigr ] .
\end{gather}
In the terms containing time and spatial derivatives, we restrict ourselves to first order in $\Phi_{\textsf{a}\bm{p}}$. The other terms in Eq.~\eqref{eq:S:h} do not contribute to the derivative terms. 

Finally, using Eqs.~\eqref{eq:PiPhi:2} and \eqref{eq:SL:h}, we obtain the following hydrodynamic action:
\begin{gather}
 i\mathcal{S}^{\mathrm h} \simeq \sum_{\textsf{a}}  \int\limits_{\bm{x},t} \Pi_{\textsf{a}}  \Bigl [ \partial_t 
 - D_{\textsf{a}} \nabla^2 
 {-}\frac{\beta}{2}(2s_{\textsf{a}}{+}\Pi_{\bar{\textsf{a}}})\Phi_{\bar{\textsf{a}}} \Bigr ] \Phi_{\textsf{a}} .
 \label{eq:hydro:full:0}
\end{gather}
Here the diffusion coefficient is given by
\begin{equation}
D_{\textsf{a}}\simeq \frac{\int_{\bm{p}} 
[U^\dag_{\bm{p}} \hat{\gamma}_{\textsf{a}} U_{\bm{p}}]_{\textsf{aa}}
(\nabla_{\bm{p}}\xi_{\bm{p}})^2 |v^{-4}_{\bm{p}}|}{2 d\bar{\gamma}_{\textsf{a}}\int_{\bm{k}}  [U^\dag_{\bm{k}} \hat{\gamma}_{\textsf{a}} U_{\bm{k}}]_{\textsf{aa}} |v^{-2}_{\bm{k}}|} .
\label{eq:diff:coef:sim}
\end{equation}
We note that the derivation outlined above yields the expression for the diffusion coefficient in Eq.~\eqref{eq:diff:coef:sim}, which is valid only for $\bar{\gamma}_{\textsf{a}}{\ll}1$. To recover the full accurate expression, a more sophisticated derivation is required (see Ref.~\cite{Lyublinskaya2023}).

\subsection{Contribution from the massive modes \label{Sec:Massive}}

In the standard derivation of a hydrodynamic long-wavelength effective theory, the contribution of massive modes is usually disregarded. In the present two-band case, however, interband transitions are known to give rise to an important physical process—impact ionization~\cite{Lyublinskaya2025}. Therefore, despite being massive, these interband modes must be retained in the derivation of the hydrodynamic theory to correctly account for the relevant physical processes.

\subsubsection{Massive modes} 

Let us now consider massive modes as deviations $\delta\Sigma^{\textsf{m}}{=}\Sigma{-}\Sigma^{\textsf{h}}$ and $\delta G^{\textsf{m}}{=} G{-} G^{\textsf{h}}$ from the hydrodynamic ansatz in Eqs.~\eqref{eq:Sigma:h}--\eqref{eq:G:h}. Neglecting the equal-time regularization, we write the massive part of the action $\delta \mathcal{S}^{\textsf{m}}{=} \mathcal{S}{-} \mathcal{S}^{\textsf{h}}$ as
\begin{align}
i\delta \mathcal{S}^{\textsf{m}}& {=}\operatorname{Tr}\ln\left[1{-}G^{\textsf{h}}\delta\Sigma^{\textsf{m}}\right]{+}\operatorname{Tr}G^{\textsf{h}}\delta\Sigma^{\textsf{m}}{+}\operatorname{Tr}\delta G^{\textsf{m}}\delta\Sigma^{\textsf{m}}\notag\\
& {+}\frac{(2\pi)^d}{2}\!\int\limits_{\bm{p_{j}},t}\!\delta(\bm{p_1}{-}\bm{p_2}{+}\bm{p_3}{-}\bm{p_4})\sum\limits_{\textsf{a}=\textsf{u},\textsf{d}}\sum\limits_{\mu,\nu=0,1}P_{\mu\nu}^{(\textsf{a})}v_{\bm{p_1}}^*\notag\\ 
& {\times}v_{\bm{p_4}} \Big([\operatorname{tr_K}\{\delta G^{\textsf{m}}_{\bm{p_4p_3}}\tau_\nu\} U^{\dagger}_{\bm{p_3}}\hat{\gamma}_{\textsf{a}}U_{\bm{p_2}}\operatorname{tr_K}\{\delta G^{\textsf{m}}_{\bm{p_2p_1}}\tau_\mu\}]_{\textsf{aa}} \notag \\ 
& {-}\sum\limits_{\textsf{b}=\textsf{u},\textsf{d}}\operatorname{tr_K}\big\{[\delta G^{\textsf{m}}_{\bm{p_4p_1}}]_{\textsf{aa}}\tau_\mu[U^{\dagger}_{\bm{p_3}}\hat{\gamma}_{\textsf{a}}U_{\bm{p_2}}\delta G^{\textsf{m}}_{\bm{p_2p_3}} ]_{\textsf{bb}}\tau_\nu\big\}\Big) .
\label{eq:deltaS:m}
\end{align}
Here we introduce the following $2{\times}2$ matrix:
\begin{gather}
	P^{(\textsf{a})}=\begin{pmatrix}
    2&s_\textsf{a}\\
    -s_\textsf{a}&0
    \end{pmatrix}.
\end{gather}
The first term in Eq.~\eqref{eq:deltaS:m} represents the difference between $\operatorname{Tr}\ln\left[i\partial_t{-}H_0{-}\Sigma\right]$ and $\operatorname{Tr}\ln\left[i\partial_t{-}H_0{-}\Sigma^{\textsf{h}}\right]$. Linear terms in the massive modes are absent because $G^{\textsf{h}}$ and $\Sigma^{\textsf{h}}$ satisfy the saddle-point equations~\eqref{eq:saddle:Sigma}--\eqref{eq:saddle:G}; hence, the variations of $\delta \mathcal{S}^{\textsf{m}}$ with respect to $\delta\Sigma^{\textsf{m}}$ and $\delta G^{\textsf{m}}$ vanish.

Since the action~\eqref{eq:deltaS:m} is quadratic in $\delta G$, the saddle-point treatment of $\delta \mathcal{S}^{\textsf{m}}$ with respect to $\delta G^{\textsf{m}}$ is exact. Varying $\delta \mathcal{S}^{\textsf{m}}$ with respect to $\delta G^{\textsf{m}}$ yields the following exact relation:
\begin{align}
& [\delta\Sigma^{\textsf{m}}_{\bm{p_1p_2}}(t)]_{\textsf{ab}}=\frac{(2\pi)^d}{2}\int\limits_{\bm{p_{3}},\bm{p_{4}}}\delta(\bm{p_1}{-}\bm{p_2}{+}\bm{p_3}{-}\bm{p_4}) \sum\limits_{\textsf{c}=\textsf{u},\textsf{d}}\notag\\
& 	\hspace{.5cm} \times\Big(v_{\bm{p_3}}^*v_{\bm{p_4}}[U^{\dagger}_{\bm{p_1}}\hat{\gamma}_{\textsf{c}}U_{\bm{p_2}}]_{\textsf{ab}}P_{\mu\nu}^{(\textsf{c})}\tau_\nu[\delta G^{\textsf{m}}_{\bm{p_4p_3}}(t)]_{\textsf{cc}}\tau_\mu\notag\\
       & \hspace{0.5cm} -v_{\bm{p_1}}^*v_{\bm{p_4}}[U^{\dagger}_{\bm{p_3}}\hat{\gamma}_{\textsf{a}}U_{\bm{p_2}}]_{\textsf{cb}}P_{\mu\nu}^{(\textsf{a})}\tau_\mu\operatorname{tr_K}\{[\delta G^{\textsf{m}}_{\bm{p_4p_3}}(t)]_{\textsf{ac}}\tau_\nu\}\notag \\		
        & \hspace{.5cm}+v_{\bm{p_1}}^*v_{\bm{p_2}}\delta_{\textsf{ab}}P_{\mu\nu}^{(\textsf{a})}\tau_\mu[U^{\dagger}_{\bm{p_3}}\hat{\gamma}_{\textsf{a}}U_{\bm{p_4}}\delta G^{\textsf{m}}_{\bm{p_4p_3}}(t) ]_{\textsf{cc}}\tau_\nu \notag\\
      & \hspace{.5cm} -v_{\bm{p_3}}^*v_{\bm{p_2}}[U^{\dagger}_{\bm{p_1}}\hat{\gamma}_{\textsf{b}}U_{\bm{p_4}}]_{\textsf{ac}}P_{\mu\nu}^{(\textsf{b})}\tau_\nu\operatorname{tr_K}\{[\delta G^{\textsf{m}}_{\bm{p_4p_3}}(t)]_{\textsf{cb}}\tau_\mu\}\Big) .\notag \\
       & \label{eq:deltaSigma:m}
\end{align}
An exact relation~\eqref{eq:deltaSigma:m} allows us to rewrite the action in Eq.~\eqref{eq:deltaS:m} in a compact form:
\begin{gather}
	i\delta \mathcal{S}^{\textsf{m}}=\frac{1}{2}\operatorname{Tr}\delta\Sigma^{\textsf{m}} \delta G^{\textsf{m}}-\sum\limits_{k=2}^{+\infty}\frac{1}{k}\operatorname{Tr}(G^{\textsf{h}}\delta\Sigma^{\textsf{m}})^k.\label{eq:deltaS:m:short}
\end{gather}
Here we have expanded the logarithm in a series. According to Eq.~\eqref{eq:deltaSigma:m}, $\delta\Sigma^{\textsf{m}}{\sim}\bar{\gamma}_{\textsf{a}}\delta G^{\textsf{m}}$; therefore, the first term of the action in Eq.~\eqref{eq:deltaS:m:short} is the leading one in powers of the dissipative rate. This allows us to treat the second term perturbatively. Thus, to zeroth order in perturbation theory, we have
\begin{gather}
	i\delta \mathcal{S}^{\textsf{m}}_0{=}\frac{1}{2}\operatorname{Tr}\delta\Sigma^{\textsf{m}} \delta G^{\textsf{m}} .
  \end{gather}  
This Gaussian action implies that  
\begin{gather}    
 \big\langle[\delta\Sigma^{\textsf{m}}_{\bm{p_1p_2}}(t)]_{\textsf{ab}}^{\alpha\beta}[\delta G^{\textsf{m}}_{\bm{p_4p_3}}(t')]_{\textsf{cd}}^{\gamma\delta}\big\rangle_{0}
    {=}{-}\delta(t{-}t')\delta(\bm{p_1}{-}\bm{p_3})\notag\\ \times \delta(\bm{p_2}{-}\bm{p_4})\delta_{\textsf{ad}}\delta_{\textsf{bc}}\delta_{\alpha\delta}\delta_{\beta\gamma}.
    \label{eq:SigmaG:m}
\end{gather}
Here, Greek indices correspond to Keldysh components, while Latin indices denote band components. Substituting Eq.~\eqref{eq:deltaSigma:m} into Eq.~\eqref{eq:SigmaG:m}, we obtain
\begin{gather}
	\big\langle[\delta\Sigma^{\textsf{m}}_{\bm{p_1p_2}}(t)]_{\textsf{ab}}^{\alpha\beta}[\delta\Sigma^{\textsf{m}}_{\bm{p_3p_4}}(t')]_{\textsf{dc}}^{\gamma\delta}\big\rangle_{0}{=}{-}\delta(\bm{p_1}{-}\bm{p_2}{+}\bm{p_3}{-}\bm{p_4})\notag\\
		\frac{(2\pi)^d}{2}\delta(t{-}t')\Big(v_{\bm{p_1}}^*v_{\bm{p_2}}\delta_{\textsf{ab}}[U^\dag_{\bm{p_3}}\hat{\gamma}_{\textsf{a}}U_{\bm{p_4}}]_{\textsf{dc}}P_{\mu\nu}^{(\textsf{a})}\tau_\mu^{\alpha\delta}\tau_\nu^{\gamma\beta}\notag\\
        {-}v_{\bm{p_3}}^*v_{\bm{p_2}}\delta_{\textsf{bd}}[U^\dag_{\bm{p_1}}\hat{\gamma}_{\textsf{b}}U_{\bm{p_4}}]_{\textsf{ac}}P_{\mu\nu}^{(\textsf{b})}\tau_\mu^{\gamma\delta}\tau_\nu^{\alpha\beta}\notag\\
		{+}v_{\bm{p_3}}^*v_{\bm{p_4}}\delta_{\textsf{cd}}[U^\dag_{\bm{p_1}}\hat{\gamma}_{\textsf{c}}U_{\bm{p_2}}]_{\textsf{ab}}P_{\mu\nu}^{(\textsf{c})}\tau_\mu^{\gamma\beta}\tau_\nu^{\alpha\delta}\notag\\
        {-}v_{\bm{p_1}}^*v_{\bm{p_4}}\delta_{\textsf{ac}}[U^\dag_{\bm{p_3}}\hat{\gamma}_{\textsf{a}}U_{\bm{p_2}}]_{\textsf{db}}P_{\mu\nu}^{(\textsf{a})}\tau_\mu^{\alpha\beta}\tau_\nu^{\gamma\delta}\Big).\label{eq:SigmaSigma:m}
\end{gather}
An important remark is in order here. Since the massive modes are fast, the two terms quadratic in $\delta G$ in Eq.~\eqref{eq:deltaS:m} are fully equivalent, contain exactly the same physics, and there is no reason to keep both of them. Their appearance in Eq.~\eqref{eq:deltaS:m} should therefore be compensated by an additional factor of $1/2$ in front of the integral. The same factor should also appear on the right-hand side of Eq.~\eqref{eq:SigmaSigma:m}. Although we do not write this factor explicitly in Eq.~\eqref{eq:SigmaSigma:m}, it will be taken into account in the computations below.

Finally, the correction to the hydrodynamic action due to the massive modes can be written as
\begin{equation}
  i\delta\mathcal{S}^{\rm h} = \ln \left \langle \exp \left (-\sum\limits_{k=2}^{+\infty}\frac{1}{k}\operatorname{Tr}(G^{\textsf{h}}\delta\Sigma^{\textsf{m}})^k\right )\right  \rangle_{\rm m0}  \label{eq:deltaS:h}
\end{equation}
Here the subscript `{\rm m0}' indicates averaging over the gaussian field $\delta\Sigma^{\textsf{m}}$ with a pair correlation function given by Eq. \eqref{eq:SigmaSigma:m} with an additional factor $1/2$.

\subsubsection{Contribution to the effective hydrodynamic action from averaging over massive modes}

Our aim is to compute the correction in Eq.~\eqref{eq:deltaS:h} to lowest order in $\bar{\gamma}_{\textsf{a}}$. We are not interested in the constant term independent of $\Pi_{\textsf{a}}$ and $\Phi_{\textsf{a}}$. Expanding in powers of $\delta \Sigma$, we obtain
\begin{gather}
    i\delta\mathcal{S}^{\rm h} {=} {-}\frac{1}{2} \left \langle \Tr (G^{\textsf{h}}\delta\Sigma^{\textsf{m}})^2\right \rangle_{\rm m0} {+}
    \frac{1}{8}\big\langle\!\big\langle\big[\operatorname{Tr}(G^{\textsf{h}}\delta\Sigma^{\textsf{m}})^2\big]^2\big\rangle\!\big\rangle_{\rm m0}\notag \\
    {-}\frac{1}{4}\big\langle\operatorname{Tr}(G^{\textsf{h}}\delta\Sigma^{\textsf{m}})^4\big\rangle_{\rm m0}+\dots ,
    \label{eq:Seff}
\end{gather}
where $\langle\!\langle A^2\rangle\!\rangle{=}\langle A^2\rangle{-}\langle A\rangle^2$. Using the pair correlation function in Eq.~\eqref{eq:SigmaSigma:m} (with the additional factor of $1/2$), we find that $\big \langle \Tr (G^{\textsf{h}}\delta\Sigma^{\textsf{m}})^2\big \rangle_{\rm m0}$ is independent of the soft modes $\Pi_{\textsf{a}}$ and $\Phi_{\textsf{a}}$. Next, we obtain (see Appendix~\ref{App:Massive} for details)
\begin{gather}
	\big\langle\operatorname{Tr}(G^{\textsf{h}}\delta\Sigma^{\textsf{m}})^4\big\rangle_{\rm m0}{=}
    {-}\frac{1}{2}\big\langle\big[\operatorname{Tr}(G^{\textsf{h}}\delta\Sigma^{\textsf{m}})^2\big]^2\big\rangle_{\rm m0}{=}2 \sum\limits_{\textsf{a}{=}\textsf{u},\textsf{d}}\Gamma_{\textsf{a}}
    \notag\\
    {\times}\int_{\bm{x},t}\Phi_{\textsf{a}}(s_{\textsf{a}}{-}\Pi_{\textsf{a}})(\Pi_{\textsf{u}}{-}\Pi_{\textsf{d}}{+}\Pi_{\textsf{u}}\Pi_{\textsf{d}}){+}O(\Phi_{\textsf{a}}^2),\label{eq:deltaS:hydro:massive contribution}
    \end{gather}
    where 
\begin{gather}
    \Gamma_{\textsf{a}} {=} 
\pi (2\pi)^d \int_{\boldsymbol{p}_i}
\delta(\boldsymbol{p}_1{-}\boldsymbol{p}_2{+}\boldsymbol{p}_3{-}\boldsymbol{p}_4) \delta(\xi_{\boldsymbol{p}_1}{-}\xi_{\boldsymbol{p}_2}{-}\xi_{\boldsymbol{p}_3}{-}\xi_{\boldsymbol{p}_4})
\notag \\
\times
\frac{\left[U^{\dag}_{\boldsymbol{p}_1}\hat{\gamma}_{\textsf{a}} U_{\boldsymbol{p}_1}\right]_{\textsf{a}\textsf{a}}
\left|\left(v_{\boldsymbol{p}_4} U^{\dag}_{\boldsymbol{p}_3}\hat{\gamma}_{\textsf{a}} U_{\boldsymbol{p}_2}{-}v_{\boldsymbol{p}_2} U^{\dag}_{\boldsymbol{p}_3}\hat{\gamma}_{\textsf{a}} U_{\boldsymbol{p}_4}\right)_{\bar{\textsf{a}}\textsf{a}}\right|^2}
{\int_{\boldsymbol{k}}[U_{\boldsymbol{k}}^{\dagger} \hat{\gamma}_{\textsf{a}} U_{\boldsymbol{k}}]_{\textsf{aa}}\left|v_{\boldsymbol{k}}\right|^{{-}2}}
 .
\label{eq:res:tau}
\end{gather}
We note that $\Gamma_{\textsf{a}}$ is non-negative by definition and coincides with the impact ionization rate $1/|\tau_{\textsf{a}}|$ derived in Ref.~\cite{Lyublinskaya2025}.
Therefore, we obtain finally the following correction to the hydrodynamic action due to their interaction with massive modes:
\begin{gather}
    i\delta\mathcal{S}^{\rm h} \simeq
- \!\sum\limits_{\textsf{a}{=}\textsf{u},\textsf{d}}\Gamma_{\textsf{a}}
 \int_{\bm{x},t}\Phi_{\textsf{a}}(s_{\textsf{a}}{-}\Pi_{\textsf{a}})(\Pi_{\textsf{u}}{-}\Pi_{\textsf{d}}{+}\Pi_{\textsf{u}}\Pi_{\textsf{d}}) .
 \label{eq:hydro:full:00m}
\end{gather}

We note that the contribution $\delta\mathcal{S}^{\rm h}$ computed above vanishes for $\Phi_{\textsf{a}}=0$. We emphasize that this is a general fact going beyond the fourth-order expansion of $\operatorname{Tr}\ln$ (see Appendix~\ref{App:NoGo} for a general proof). Physically, this property follows from the existence of the engineered dark state and the absence of processes inverse to nonradiative recombination, in which a particle in the $\textsf{u}$-band and a hole in the $\textsf{d}$-band are created without involving other states. If the effective action contained terms linear in $\Pi_{\textsf{a}}$, these terms could be interpreted as noise with a nonzero effective temperature, which would contradict the fact that the engineered dark state corresponds to zero temperature.

\subsection{Final form of the hydrodynamic action}

Combining the pure soft-mode action in Eq.~\eqref{eq:hydro:full:0} with the contribution from averaging over massive modes in Eq.~\eqref{eq:hydro:full:00m}, we obtain the effective hydrodynamic action $\mathcal{S}_{\textsf{eff}}{=}\mathcal{S}^{\rm h}{+}\delta \mathcal{S}^{\rm h}$,
\begin{align}
	i\mathcal{S}_{\textsf{eff}}& {=}{\color{black}-}\sum\limits_{\textsf{a}=\textsf{u},\textsf{d}}\int_{\bm{x},t}\!\Big[\Phi_{\textsf{a}}\big(\partial_t{+}D_{\textsf{a}}\nabla^2\big)\Pi_{\textsf{a}}\notag \\
    & {\color{black}+}\Bigl ({\color{black}\frac{\beta}{2}}\Phi_{\textsf{u}}\Phi_{\textsf{d}}{+}\Gamma_{\textsf{a}}(s_{\textsf{a}}{-}\Pi_{\textsf{a}})\Phi_{\textsf{a}}\Bigr )(\Pi_{\textsf{u}}{-}\Pi_{\textsf{d}}{+}\Pi_{\textsf{u}}\Pi_{\textsf{d}})\Big] .\label{eq:S:effective}
\end{align}
To bring the action in Eq.~\eqref{eq:S:effective} into canonical form, we introduce new variables
$\rho_{\textsf{a}}{=}1{-}s_{\textsf{a}}\Pi_{\textsf{a}}$ and $\phi_\textsf{a}{=}s_\textsf{a}\Phi_\textsf{a}$. We then obtain
\begin{equation}
	\begin{gathered}   i\mathcal{S}_{\textsf{eff}}= \color{black} \int_{\bm{x},t}\Big[\sum\limits_{\textsf{a}=\textsf{u},\textsf{d}}\phi_{\textsf{a}}\left(\partial_t+D_{\textsf{a}}\nabla^2\right)\rho_{\textsf{a}}+H\Big],\\
    H=(1{-}\rho_{\textsf{u}}\rho_{\textsf{d}})[\beta \phi_{\textsf{u}}\phi_{\textsf{d}}{-}\Gamma_{\textsf{u}} \rho_{\textsf{u}}\phi_{\textsf{u}}{-}\Gamma_{\textsf{d}} \rho_{\textsf{d}}\phi_{\textsf{d}}].
\end{gathered}\label{eq:S:final}
\end{equation}
The hydrodynamic action \eqref{eq:S:final} is the main result of our work. This action describes a two-component PCRD model.

\color{black}
We note that expanding to the first order in $\Phi_{\textsf{a}}$ in Eq. \eqref{eq:density:def} results in the following relation between deviations of the fermion density in the up and down 
bands
\begin{equation}
    \delta n_{\textsf{a}}=s_{\textsf{a}}\rho_{\textsf{a}}\phi_{\textsf{a}}  .
    \label{eq:dens:rho:phi}
\end{equation}
\color{black}

Also we mention that in the absence of $\lambda_{\textsf{a}\bm{p}}$ the variable $\rho_{\textsf{a}}$ is given as $\exp({-}2\psi_{\textsf{a}})$. This relation suggests that the global $U(1)$ symmetry of the problem is realized in the action~\eqref{eq:S:final} as the symmetry
$\rho_{\textsf{a}}{\to} \exp(s_{\textsf{a}}\alpha) \rho_{\textsf{a}}$ and $\phi_{\textsf{a}}{\to} \exp({-}s_{\textsf{a}}\alpha) \phi_{\textsf{a}}$, where $\alpha$ is an arbitrary real parameter. 
The action in Eq.~\eqref{eq:S:final} also possesses a parity symmetry: $\rho_{\textsf{a}}{\to}{-}\rho_{\textsf{a}}$ and $\phi_{\textsf{a}}{\to}{-}\phi_{\textsf{a}}$. It formally corresponds to the $U(1)$ symmetry with the parameter $\alpha{=}i \pi$.

\begin{figure*}[t]
\centerline{\includegraphics[width=0.8\textwidth]{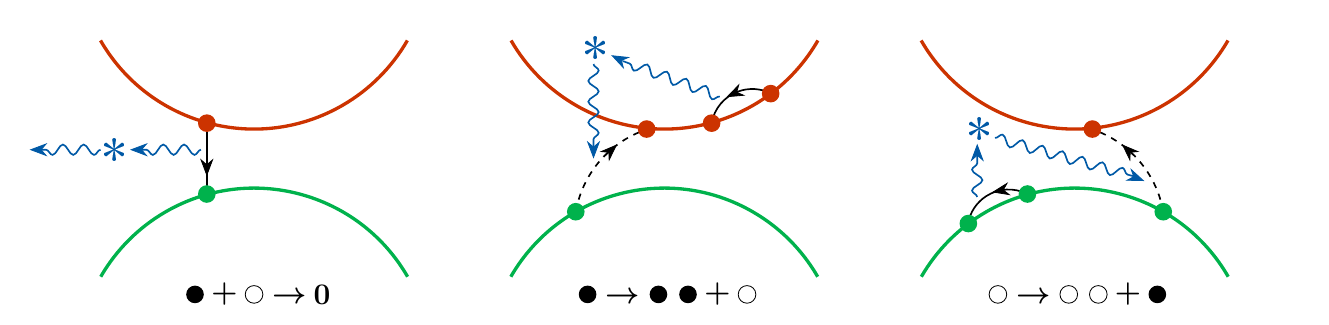}}
\caption{Schematic representation of the relevant physical processes: (left panel) nonradiative recombination, (middle panel) impact ionization for the particles, and (right panel) impact ionization for holes.}
\label{Fig:Processes}
\end{figure*}

\section{Physics behind the effective hydrodynamic action\label{Sec:Phys}}

\subsection{Classical reactions}

Let us consider a system of classical particles of two types, $\textsf{u}$ (denoted by $\bullet$ below) and $\textsf{d}$ (denoted by $\circ$ below), whose dynamics are governed by the following set of reactions with the corresponding rates:
\begin{gather}
\bullet+ \circ \xrightarrow{\beta} \emptyset, \quad  \bullet \xrightarrow{\Gamma_{\textsf{u}}} \bullet+\bullet+
\circ , \quad
\circ \xrightarrow{\Gamma_{\textsf{d}}} \circ+\circ+
\bullet .
\label{eq:el:proc}
\end{gather}
These classical processes destroy or create a $\textsf{u}$-$\textsf{d}$ pair. Obviously, they correspond to nonradiative recombination and impact ionization (see Fig.~\ref{Fig:Processes}).
The master equation for the probability $P_t(k_{\textsf{u}},k_{\textsf{d}})$ of finding $k_{\textsf{u}}$ particles of type $\textsf{u}$ and $k_{\textsf{d}}$ particles of type $\textsf{d}$ at time $t$ is given by the following equation
\begin{gather}
  \partial_t P_t(k_{\textsf{u}},k_{\textsf{d}}) = \sum_{\textsf{a}} \Gamma_{\textsf{a}}\Bigl [k^{-}_{\textsf{a}} P_t(k_{\textsf{u}}^{-},k_{\textsf{d}}^{-}){-}k_{\textsf{a}} P_t(k_{\textsf{u}},k_{\textsf{d}}) \Bigr ]
  \notag \\
  {+}\beta \Bigl [k_{\textsf{u}}^{+}k_{\textsf{d}}^{+} P_t(k_{\textsf{u}}^{+},k_{\textsf{d}}^{+}){-} k_{\textsf{u}} k_{\textsf{d}} P_t(k_{\textsf{u}},k_{\textsf{d}})\Bigr ] ,  \label{eq:Master:eq}
\end{gather}
where $k_{\textsf{a}}^{\pm}{=}k_{\textsf{a}}{\pm}1$. To facilitate the analysis of the master equation, we introduce the generating function
\begin{equation}
  G_t(\rho_{\textsf{u}},\rho_{\textsf{d}})=\sum_{k_{\textsf{u}},k_{\textsf{d}}} \rho_{\textsf{u}}^{k_{\textsf{u}}}\rho_{\textsf{d}}^{k_{\textsf{d}}} P_t(k_{\textsf{u}},k_{\textsf{d}}) .
  \label{eq:def:Gt}
\end{equation}
In terms of this generating function, the evolution is governed by
\begin{equation}
    \partial_t G_t(\rho_{\textsf{u}},\rho_{\textsf{d}}) = H\left (\rho_{\textsf{a}},\frac{\partial}{\partial\rho_{\textsf{a}}}\right) G_t(\rho_{\textsf{u}},\rho_{\textsf{d}}),
    \label{eq:chG}
\end{equation}
where the Hamiltonian $H(\rho_{\textsf{a}},\phi_{\textsf{a}})$, with $\phi_{\textsf{a}}{=}\partial/\partial\rho_{\textsf{a}}$, coincides with the Hamiltonian~\eqref{eq:S:final}. Thus, we conclude that the hydrodynamic action \eqref{eq:S:final} describes a classical diffusive system of two species of particles, with dynamics governed by the reactions \eqref{eq:el:proc}. All information about the quantum dynamics of the original two-band fermion model is encoded in the expressions for the diffusion constants $D_{\textsf{a}}$ and the rates $\beta$ and $\Gamma_{\textsf{a}}$.

At half filling, the engineered dark state of the original GKSL equation \eqref{eq:GKSL} corresponds to the absorbing state with zero particle number, $P_t(k_{\textsf{u}},k_{\textsf{d}}){=}\delta_{k_{\textsf{u}},0}\delta_{k_{\textsf{d}},0}$, i.e., $G_t(\rho_{\textsf{u}},\rho_{\textsf{d}}){=}1$. As one can show, this absorbing state is the only solution of the master equations \eqref{eq:Master:eq} reached as $t{\to}\infty$. Although Eq.~\eqref{eq:chG} admits an additional steady-state solution corresponding to an active phase, this solution is not reachable (see Appendix~\ref{App:0DRD} for further details).

\subsection{Description of dynamics within FKPP equation}

As a first step in the analysis of the action \eqref{eq:S:final}, we recall its fully classical behavior. Varying the action with respect to $\rho_{\textsf{a}}$ and then setting it to unity, we obtain a set of two coupled FKPP equations:
\begin{equation}
 (\partial_t -D_{\textsf{a}}\nabla^2)\phi_{\textsf{a}} + \beta \phi_{\textsf{u}}\phi_{\textsf{d}}-\Gamma_{\textsf{u}} \phi_{\textsf{u}} -  \Gamma_{\textsf{d}} \phi_{\textsf{d}} = 0  .
 \label{eq:FKPP:00}
\end{equation}
As one can see, these equations conserve the total particle number, $\int_{\bm{x}} \sum_{\textsf{a}} s_{\textsf{a}} \phi_{\textsf{a}}$, see Eq.~\eqref{eq:dens:rho:phi}. Next, we observe that for $\Gamma_{\textsf{a}}{>}0$ the absorbing state with 
$\phi_{\textsf{a}}{=}0$ is unstable, whereas the active state with $\phi_{\textsf{a}}{=}\Gamma/\beta$, where $\Gamma{=}\Gamma_{\textsf{u}}{+}\Gamma_{\textsf{d}}$, is stable. 

 It is instructive to examine the vicinity of the active state in more detail. Parametrizing $\rho_{\textsf{a}}{=}1{+}\delta \rho_{\textsf{a}}$ and $\phi_{\textsf{a}}{=}\Gamma/\beta{+}s_{\textsf{a}}\delta n_{\textsf{a}}{-}\Gamma \delta \rho_{\textsf{a}}/\beta$, cf. Eq.~\eqref{eq:dens:rho:phi}, and expanding the hydrodynamic action \eqref{eq:S:final} to second order in $\delta n_{\textsf{a}}$ and $\delta \rho_{\textsf{a}}$, we derive the following Langevin-type equations for the density deviations $\delta n_{\textsf{a}}$:
\begin{equation}
\begin{aligned}
s_{\textsf{a}}(\partial_t{-}D_{\textsf{a}}\nabla^2)\delta n_{\textsf{a}} & {+} \Gamma_{\textsf{d}}
\delta n_{\textsf{u}}{-}\Gamma_{\textsf{u}}
\delta n_{\textsf{d}}{=}\zeta {+}\nabla \cdot \bm{\varpi_{\textsf{a}}},\\
\langle\zeta(\bm{x},t)\zeta(0,0)\rangle & = 2 T_{\rm eff} \Gamma\delta(\bm{x})\delta(t),\\
\langle\varpi_{\textsf{a}i}(\bm{x},t)\varpi_{\textsf{b}j}(0,0)\rangle & = 2 T_{\rm eff}D_{\textsf{a}} \delta_{ij}\delta_{\textsf{a}\textsf{b}}\delta(\bm{x})\delta(t),\label{eq:noisy_Langevin}
\end{aligned}
\end{equation}
and the cross-correlations between $\zeta$ and $\bm{\varpi_{\textsf{a}}}$ vanish.
\color{black} Here $T_{\rm eff}{=}\Gamma/\beta$ can be regarded as the effective temperature of the active phase. Thus, the nonzero density of fermions in the upper band controls also the effective temperature of the active phase in the hydrodynamic description. 
We emphasize that the full hydrodynamic action \eqref{eq:S:final} is non-Gaussian in $\rho_{\textsf{a}}$ and therefore cannot be recast in the form of Langevin-type equations.

\color{black}

\subsection{Summary of RG behavior for the hydrodynamic action near $d{=}2$}

The action \eqref{eq:S:final} describes a two-component PCRD model. 
From a field-theoretical point of view the parameters $D_{\textsf{a}}$, $\beta$, and $\Gamma_{\textsf{a}}$ in the action \eqref{eq:S:final} acquire renormalization.  
The model has the upper critical dimension $d{=}2$ \cite{Cardy1996,cardy1998field}. Above the upper 
critical dimension, the theory can be treated within classical equations of 
motion that reduces to the coupled FKPP equations for $\phi_{\textsf{u,d}}$ studied in Refs.~\cite{Lyublinskaya2025,Baburin2026}. 

The RG behavior of the hydrodynamic action \eqref{eq:S:final}  is studied in detail in Appendix~\ref{App:RG}. Here we present only the RG equations that describe the flow of its coefficients near the critical dimension $d{=}2$:
\begin{align}
 \frac{d\bar{\beta}}{d\ln L/l} & =(2-d) \bar{\beta}-\bar{\beta}^2 ,
\label{eq:RG:beta}\\
\frac{d\ln |\bar{\Gamma}_{\textsf{a}}|}{d \ln L/l} & = 2 \left (1{-} \bar{\beta}{+}\frac{\bar{\beta}^2}{2} \ln \frac{D^2}{D^2{-}D^2_{\bar{\textsf{a}}}}\right )+O(\bar{\beta}^3) ,
\label{eq:RG:Gamma}
\end{align} 
Here $L$ is a running length scale, $l$ is the ultra violet length scale, defined in Eq. \eqref{eq:l:UV}, and $D{=}D_{\textsf{u}}{+}D_{\textsf{d}}$. RG equation \eqref{eq:RG:beta}  for dimensionless rate $\bar{\beta}(L) {\sim} \beta(L) L^{2-d}$ is exact, while RG equation \eqref{eq:RG:Gamma} for dimensionless parameter $\bar{\Gamma}_{\textsf{a}}(L){=} L^{2} {\Gamma}_{\textsf{a}}(L)$ is computed only upto two-loop order. The diffusion coefficients $D_{\textsf{u,d}}$ have no renormalization.

For $d{<}2$ RG Eqs. \eqref{eq:RG:beta}-\eqref{eq:RG:Gamma} have a non-trivial stable fixed point $\bar{\beta}_*{=}\epsilon{=}2{-}d$. At this fixed point the dimensionless impact ionization rate becomes
$\bar{\Gamma}_{\textsf{a}}(L) {=} \bar{\Gamma}_{\textsf{a},0} (L/l)^{1/\nu_{\textsf{a}}}$, 
where $\bar{\Gamma}_{\textsf{a},0}{=}\Gamma_{\textsf{a},0} l^2$ is its bare 
magnitude and the critical exponent is
\begin{equation}
  1/\nu_{\textsf{a}}=2- 2\epsilon-\epsilon^2\ln \Bigl (1-\frac{D^2_{\bar{\textsf{a}}}}{D^2} \Bigr )  +O(\epsilon^3) .
  \label{eq:nunu}
\end{equation}
We note that $1{-}1/(2\nu_{\textsf{a}})$ coincides with the exponent governing the time scaling of the non-intersection probability for three vicious walkers partitioned into groups of one and two~\cite{Cardy_2003}.

Although the result \eqref{eq:nunu} is derived for $\epsilon{\ll}1$, we note that formally for $0{<}\epsilon{\leqslant}1$ we have $\nu_{\textsf{a}}{>}0$. Then the 
absolute value of $\bar{\Gamma}_{\textsf{a}}$ grows towards the infinity with increase of the length scale $L$. There are two relevant directions for positive exponents 
 $\nu_{\textsf{u,d}}$. Then the correlation length can be written as 
$\xi{=}l |\bar{\Gamma}_{\textsf{u},0}|^{-\nu_{\textsf{u}}} \mathcal{F}(|\bar{\Gamma}_{\textsf{d},0}|  |\bar{\Gamma}_{\textsf{u},0}|^{-\nu_{\textsf{u}}/\nu_{\textsf{d}}})$, 
where $\mathcal{F}(X)$ is a regular function of $X$ with the asymptotics 
$\mathcal{F}(X){\sim} X^{-\nu_{\textsf{d}}}$ for $X{\to}\infty$.

\begin{figure}[t]
\centerline{\includegraphics[width=0.95\columnwidth]{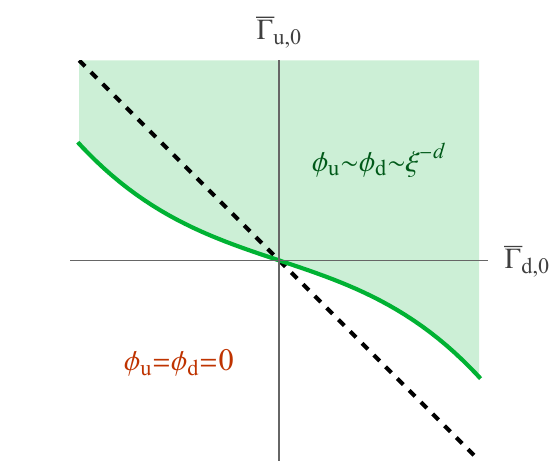}
}
\caption{Phase diagram of the effective model in Eq.~\eqref{eq:S:final} for $\nu_{\textsf{d}}{>}\nu_{\textsf{u}}{>}0$ and $d{<}2$. The green area corresponds to the active state, and the rest of the plot --- to the absorbing state. Black dashed line depicts a phase boundary in the absence of renormalization effects, in particular, for $d{>}2$. The microscopically derived values of $\bar{\Gamma}_{\textsf{u}/\textsf{d},0}$ belong to
the nonnegative quadrant.
}
\label{Fig:PhaseDiag}
\end{figure}

Although the microscopic impact-ionization rates derived from our fermionic model are nonnegative, it is still instructive to discuss a broader phase diagram of the field theory in Eq.~\eqref{eq:S:final}. The diverging correlation length describes a phase transition between the absorbing state (corresponding to the engineered dark state in the two-band model) with $\phi_{\textsf{u,d}}{=}0$ and the active state with nonzero $\phi_{\textsf{u,d}}$. In the limit, $L{\to}\infty$, the phase boundary 
depends on the ratio $\nu_{\textsf{d}}/\nu_{\textsf{u}}$ and is given as (see Fig.~\ref{Fig:PhaseDiag}):
\begin{equation}
\begin{cases}
\phi_{\textsf{u}},\phi_{\textsf{d}}\sim \xi^{-d}, & \quad \bar{\Gamma}_{\textsf{u},0} \gtrsim -\sgn(\bar{\Gamma}_{\textsf{d},0})|\bar{\Gamma}_{\textsf{d},0}|^{\nu_{\textsf{d}}/\nu_{\textsf{u}}},  \\
\phi_{\textsf{u}}{=}\phi_{\textsf{d}}{=}0 , & \quad {\rm otherwise} .
\end{cases}
\label{eq:Pop:d}
\end{equation}
Only the nonnegative quadrant in Fig.~\ref{Fig:PhaseDiag} is realized in the original fermionic model at weak dissipation.

For renormalization to  modify the phase diagram in a universal way discussed above, the bare dimensionless rates $\bar{\Gamma}_{\textsf{a},0}$ must be sufficiently small. Achieving this, however, is a nontrivial task in the weak-dissipation regime: the ultraviolet scale $l$ is determined by the dissipation rate, $l{\sim} 1/\bar{\gamma}_{\textsf{a}}$, while $\Gamma_{\textsf{a},0}$ itself scales as $\bar{\gamma}_{\textsf{a}}^2$ \cite{Nosov2023,Lyublinskaya2023,Lyublinskaya2025}. Consequently, $\bar{\Gamma}_{\textsf{a},0}$ turns out to be essentially independent of $\bar{\gamma}_{\textsf{a}}$. Explicit calculations for the model of Ref.~\cite{Tonielli2020} confirm this expectation, yielding $\bar{\Gamma}_{\textsf{a},0}{\sim} 1$. \color{black} In contrast, we find the following estimate for the bare magnitude of $\beta$: $\bar{\beta}_{0}{\sim}(\bar{\gamma}_{\textsf{u}}{+}\bar{\gamma}_{\textsf{d}}){\ll} 1$  for $d{=}2$ and 
$\bar{\beta}_{0}{\sim}1$ for $d{=}1$.\color{black}
 
Although Eq.~\eqref{eq:nunu} is positive for $0{<}\epsilon{\leqslant}1$, one cannot exclude the possibility that higher-loop corrections in $\beta$ render the exponents $\nu_{\textsf{u,d}}$ negative. However, as we discuss below, this is not the case for $d {=}1$. Therefore, the two-loop expression~\eqref{eq:nunu} yields qualitatively correct behavior for $1{\leqslant}d{<}2$.

\subsection{Summary of behavior of the hydrodynamic action in $d{=}1$}

The scaling exponent of the impact ionization rate, $\nu_{\textsf{a}}$, can be computed exactly in one dimension. This solution relies on the exactness of Eq.~\eqref{eq:RG:beta} for $\bar{\beta}$, according to which the recombination vertex flows to a perfectly absorbing boundary condition for the relative coordinate of a $\textsf{u}$--$\textsf{d}$ particle pair. To first order in $\Gamma_{\textsf{a}}$, an impact ionization event creates a triplet, see Eq.~\eqref{eq:el:proc}, whose dynamics is governed by a diffusion-like equation with possible recombination entering as contact terms. Analysis of this problem, which reduces to a single walker in a plane with two absorbing lines \cite{Fisher1984}, yields an exact prediction for the critical exponent at $d{=}1$ \cite{Redner1999,blythe2002perturbation} (see also Appendix~\ref{sec:1d}):
\begin{equation}
    \frac{1}{\nu_{\textsf{a}}}=
    2-\frac{\pi}{\pi-\arccos(D_{\bar{\textsf{a}}}/D)} .
    \label{eq:nu:G:d1}
\end{equation}
As the ratio of the diffusion constants is varied, the inverse exponents $1/\nu_{\textsf{a}}$ span the interval between 0 and 1 while remaining positive. Therefore, for $d{=}1$, we expect a phase diagram qualitatively similar to that shown in Fig.~\ref{Fig:PhaseDiag}.

We note that the positivity of $1/\nu_{\textsf{a}}$ is directly tied to the global $U(1)$ conservation. Introducing annihilation of two particles of the same species renders $1/\nu_{\textsf{a}}$ strictly negative.

\section{The role of finite system size\label{Sec:finiteL}}

\subsection{Uniqueness of the engineered dark state for a lattice model}

The GKSL equation \eqref{eq:GKSL} can be studied for a finite-size system on a lattice, provided some discretization of the operators is chosen. Since the only strong symmetry of the Lindbladian is a global $U(1)$ symmetry associated with the conservation of the total particle number, one can expect the engineered dark state to be unique \cite{Pokart2026}. 

However, this uniqueness does not preclude the predicted phase transition between the engineered dark state and the state with a partially filled upper band. As in the case of equilibrium phase transitions, such a transition requires a proper thermodynamic limit. In the present case, the proper thermodynamic limit is defined as follows: the system size is sent to infinity first, $L{\to}\infty$, and the time is then sent to infinity, $t{\to}\infty$. We expect that, in the opposite order of limits, the state with a partially filled upper band appears as a metastable state of the Lindbladian \cite{Macieszczak2016,Macieszczak2021,Brown2024}.

\subsection{Applicability of Fermi-Golden rule type calculation for $\Gamma_{\textsf{a},0}$}

The instability of the engineered dark state relies on the positivity of the rates $\Gamma_{\textsf{a}}$ that govern impact ionization processes. In our calculations, the impact ionization rates $\Gamma_{\textsf{a}}$, cf. Eq.~\eqref{eq:res:tau}, were obtained essentially within the Fermi golden rule approximation. However, as is well established \cite{Sivan1994,Blanter1996,Altshuler1997,Mirlin1997,Silvestrov1997,Silvestrov2001,Auerbach2011,Gornyi2016s,Gornyi2017s,Micklitz2022}, evaluating decay widths and level broadening for a discrete spectrum (arising from a finite linear dimension $L$) is a nontrivial problem. For the Fermi golden rule approximation to be justified in a finite-size system, the impact ionization rate must exceed the level spacing of the three-particle state, $\Delta_3$. In Ref.~\cite{Lyublinskaya2025}, we showed that this requirement leads to the following inequality,
\begin{equation}
 \Gamma_{\textsf{a}}\gg \frac{2\min\{\hat{\gamma}_{\textsf{u}},\hat{\gamma}_{\textsf{d}}\} }{\max\{\hat{\gamma}_{\textsf{u}},\hat{\gamma}_{\textsf{d}}\} \int_{\bm{k}} |v_{\bm{k}}|^{-2} }\int_{{\bm{p}}}\frac{\Delta_3(\xi_p)}{|v_{\bm{p}}|^2}\,,
\end{equation}
for any choice of the unitary matrices $U_{\bm{p}}$. For the topological insulator model of Ref.~\cite{Tonielli2020}, this inequality reduces to the condition (under the natural assumption $\bar{\gamma}_{\textsf{a}} n{\gg} m^d$)
\begin{equation}
    (L/l)^d\gg \bar{\gamma}^{d-1} \left (m^d/n\right)^{1-2/(3d)} .
\end{equation}
Here we assume $\bar{\gamma}_{\textsf{u}}{=}\bar{\gamma}_{\textsf{d}}{=}\bar{\gamma}$ for simplicity. 
We note that this inequality is already satisfied at $L{=}l$, i.e., at the ultraviolet length scale of the effective hydrodynamic action. The derivation of the effective hydrodynamic action therefore appears to be self-consistent. On length scales $L{\gg}l$, the Fermi golden rule approximation used to compute the corrections from the massive modes is well justified.

\subsection{Estimate for a lifetime of the active phase}

As discussed above, in the thermodynamic limit --- where the system size is taken to infinity first, $L{\to}\infty$, and only then the time is sent to infinity, $t{\to}\infty$ --- the effective hydrodynamic action predicts a phase transition between the absorbing phase (corresponding to the engineered dark state of the GKSL equation \eqref{eq:GKSL}) and the active phase (corresponding to a steady state with a partially filled upper band). How can this be reconciled with the statement that the engineered dark state is unique for the GKSL equation \eqref{eq:GKSL} on a lattice?

We emphasize that a similar situation arises in the classical dynamics described by the hydrodynamic action. As is well known \cite{Liggett1985}, for an isolated stochastic population occupying a large but bounded refuge, extinction is ultimately inevitable. Likewise, we expect that the two-component PCRD model on a lattice possesses a unique steady state corresponding to the absorbing phase. The predicted active phase with a finite particle density, cf. Eq.~\eqref{eq:Pop:d}, is therefore a metastable state that, for a finite system size $L$, eventually decays into the absorbing state. This metastable state can be characterized by a lifetime $\tau_{\rm MS}$. 

Following the approach of Refs.~\cite{Elgart2004,Meerson2011}, we estimate the lifetime of the active phase as (see Appendix~\ref{App:InstMS})
\begin{equation}
\tau_{\rm MS}=\mathcal{R} \,\exp\Bigl(\frac{L^d\,\Gamma}{\beta}\Bigr) .
   \label{eq:timeMS:1}
\end{equation}
In the symmetric case, $\Gamma_{\sf{u}}{=}\Gamma_{\sf{d}}{=}\Gamma/2$ and $D_{\sf{u}}{=}D_{\sf{d}}{=}D/2$, the prefactor can be written explicitly as
\begin{equation}
\mathcal{R}=\frac{\beta}{L^d\,\Gamma^2}\,\prod_{\bm{q}\neq 0}\Bigl(1+\frac{2\Gamma}{Dq^2}\Bigr)^{-1/2} .
   \label{eq:timeMS:1:pref}
\end{equation}

For $d{=}1$ and $L{\gg}\xi_0{=}\sqrt{D/\Gamma}$, the lifetime takes the form
\begin{equation}
  \tau_{\rm MS} \sim \frac{\beta}{\Gamma^{3/2} \sqrt{D}} \exp \Bigl [\frac{L\Gamma}{\beta}\Bigl(1-\frac{\beta}{\sqrt{2 D\Gamma}}\Bigr )\Bigr ] . 
  \label{eq:timeMS:3}
\end{equation}
Here, the weak-coupling regime is controlled by the small parameter $\beta/\sqrt{D\Gamma}{\ll}1$, which scales as $\sqrt{\bar{\gamma}}$ and is therefore indeed small in the weak-dissipation limit. 

For $d{=}2$ and $L{\gg}\xi_0{=}\sqrt{D/\Gamma}$, the lifetime becomes
\begin{equation}
    \tau_{\rm MS} \sim \frac{\beta}{L\, \Gamma^{3/2}\sqrt{D}} \exp \Bigl[ \frac{L^2 \Gamma}{\beta} \Bigl(1-\frac{\beta}{2\pi D}\ln \frac{\xi_0}{l}\Bigr )\Bigr ]. 
  \label{eq:timeMS:2}
\end{equation}
The logarithmic correction in the exponent accounts for the renormalization of $\Gamma$ and $\beta$ in accordance with the RG equations~\eqref{eq:RG:beta} and \eqref{eq:RG:Gamma}. In this case, the weak-coupling regime is governed by the dimensionless parameter $\beta/D{\ll}1$, whose bare value scales as $\bar{\gamma}^2{\ll}1$. 

The physical origin of these estimates lies in a global fluctuation that homogeneously drives the active phase into the absorbing state throughout the entire system volume $L^d$. As can be seen, the lifetime of the active phase diverges as $L{\to}\infty$, meaning that the active state becomes a true thermodynamic phase in the thermodynamic limit.
Furthermore, Eq.~\eqref{eq:timeMS:2} suggests that for $d{<}2$ and $L{\gg}\xi$, we can write, to exponential accuracy, $\ln \tau_{\rm MS} {\sim} L^d \Gamma(\xi)/\beta(\xi){\sim} (L/\xi)^d$, where we used the scaling relations $\Gamma(\xi){\sim}\xi^{-2}$ and $\beta(\xi){\sim} \xi^{d-2}$. 
This admits an alternative physical interpretation: the fluctuations driving the metastable state into the absorbing state occur independently within correlation volumes of size $\xi^d$. Consequently, their probabilities multiply, yielding the above estimate for $\tau_{\rm MS}$.

\section{Discussion and Conclusions\label{Sec:Disc}}

We demonstrated that three physical ingredients of the dissipative dynamics of a two-band fermionic model, which include diffusion, nonradiative recombination, and impact ionization, result at large length scales and long times in classical dynamics of the reaction--diffusion type, described by an effective hydrodynamic action. Interestingly, quantum effects determine only the bare magnitudes of the parameters of this hydrodynamic action.
In general, one may try to take into account other fermion transitions, e.g., the process known in semiconductor physics as the Auger process \cite{Abakumov-book}. This process is the
inverse of impact ionization and corresponds to the reaction
$\bullet{+}\bullet{+}\circ{\to}\bullet$. Its contribution to the effective
Hamiltonian takes the form $\Gamma^{A}_{\textsf{u}}(\rho_{\textsf{u}} {-}\rho^2_{\textsf{u}}\rho_{\textsf{d}})\phi^2_{\textsf{u}}\phi_{\textsf{d}}$.
This term, however, proves to be RG-irrelevant (at least near $d{=}2$), since the engineering dimension of $\Gamma^{A}_{\textsf{u}}$ is $2{-}2d$, i.e., the dimensionless variable is $\bar{\Gamma}^{A}_{\textsf{u}}(L){=}\Gamma^{A}_{\textsf{u}}(L) L^{2{-}2d}$. Therefore, such a process leaves the phase diagram unchanged. A similar conclusion holds for processes involving more particles and holes in the initial state.

The derived effective hydrodynamic action allowed us to predict a phase transition between active and absorbing states in the thermodynamic limit, taken as $L{\to}\infty$ first and $t{\to}\infty$ second. 
For a finite system size $L$, the active state becomes metastable, with a lifetime that, as we predicted, is exponentially large in $L$. \color{black} The exponentially large lifetime of the metastable state reflects the fact that the Lindbladian \eqref{eq:GKSL} has an anomalously small nonzero minimal eigenvalue's real part proportional to $1/\tau_{\rm MS}$. In other words, $1/\tau_{\rm MS}$ gives an estimate for the Liouvillian gap, which is exponentially suppressed with a system size. 
We have also demonstrated that the metastable state possesses an effective temperature $T_{\rm eff}(L){\simeq}{\Gamma}(L)/{\beta}(L)$ which tends to a finite value $T_{\rm eff}{\sim}\xi^{-d}$ as system size exceeds the correlation length, $L{\gg}\xi$.

It is tempting to test our predictions against numerical simulations of the kind reported in Ref.~\cite{Pokart2026}. However, a direct comparison with Ref.~\cite{Pokart2026} is not possible, since our analytic theory relies on a small parameter --- the ratio between the dissipative and unitary parts of the evolution, $\bar{\gamma}_{\textsf{a}}{\ll}1$. In contrast, Ref.~\cite{Pokart2026} studied the evolution with $H{=}0$, i.e., in the opposite regime of purely dissipative dynamics. Therefore, although the numerical results of Ref.~\cite{Pokart2026} support both diffusion and impact ionization, the fact that no metastable state is observed may be related either to insufficient system sizes or to the absence of the phase transition to the active state at $\bar{\gamma}_{\textsf{a}}{\sim}1$. The latter could occur if, for example, the hydrodynamic action still corresponds to the two-component PCRD model, but the bare magnitudes $\Gamma_{\textsf{a},0}$ become negative for $\bar{\gamma}_{\textsf{a}}{\sim}1$. Thus, the regime $\bar{\gamma}_{\textsf{a}}{\sim}1$ requires a separate theoretical analysis.
{\color{black} At the same time, we note that numerical simulations in the weak-dissipation regime, $\bar{\gamma}_{\textsf{a}}{\ll}1$, are not an easy task. Indeed, for $d{=}1$ in the model of Ref.~\cite{Tonielli2020}, the mean free path can be estimated as $l{\sim}\max_{\textsf{a}}1/(\bar{\gamma}_{\textsf{a}} m)$ \cite{Lyublinskaya2025}. In units of the lattice spacing, this length is given by the product of two large parameters, $\max_{\textsf{a}}(\bar{\gamma}_{\textsf{a}})^{-1}$ and $(n/m)$. Therefore, even for $\bar{\gamma}_{\textsf{a}}{\sim 0.3}$ and $m/n{\sim}0.3$, we find that a system with more than 10 lattice sites are required to test the hydrodynamic regime and the existence of the metastable state.}

To summarize, we explored how fluctuations shape the long-wavelength, slow-time effective description of a two-band fermion model subject to number-conserving weak dissipation. Starting from the GKSL equation, we constructed a fermionic Keldysh path integral and demonstrated its transformation into a bosonic long-distance effective field theory of the Doi--Peliti type~ \cite{Doi1976,Doi1976b,Peliti1985}, which determines both the deterministic kinetics and the non-Gaussian reaction fluctuations. We showed that diffusion, nonradiative recombination, and impact ionization all arise within the effective action. Strikingly, the resulting theory belongs to the class of two-component parity-conserving reaction--diffusion systems \cite{Cardy1996,cardy1998field,tauber2014}, although conservation of total particle number forbids same-species annihilation, setting our model apart from standard single-component parity-conserving reaction--diffusion models~\cite{Kamenev-book2025}. The renormalization group  analysis of this effective field theory showed that the engineered absorbing dark state remains generically unstable
when fluctuations are included near $d{=}2$ in the thermodynamic limit, giving way to an active steady state with nonzero upper-band occupancy. The exact one-dimensional scaling exponents establish the same
conclusion in $d{=}1$, where --- unlike in single-component parity-conserving reaction--diffusion systems \cite{Cardy1996,cardy1998field} --- fluctuations fail to protect the absorbing state from instability towards the active phase driven by the impact ionization process in the thermodynamic limit. For a finite-size system, we show that the active phase (corresponding to a partially filled upper band) turns into a metastable state, whose lifetime grows exponentially with the system size.

There are several interesting directions for future work. Extending the microscopic fluctuation theory beyond the weak-dissipation regime would allow us to determine whether an absorbing phase emerges as dissipation becomes stronger relative to coherent Hamiltonian dynamics. Another important direction is to extend our theory to interacting fermionic models that preserve particle number and the target dark state, and determine how coherent interactions affect the emergent stochastic description and its critical behavior. Finally, it would be interesting to explore whether a related reaction--diffusion description, with fluctuations constrained by particle--number conservation, emerges in systems of spinful fermions subject to projective measurements~\cite{Fava2023,Poboiko2023,Poboiko2024}.

\begin{acknowledgments}
We are grateful to A. Altland, S. Diehl, A. Kamenev, I. Kolokolov, V. Mylnikov, V. Lebedev, and S. Potashin for discussions. The work of A.A.L. and I.S.B. was funded in part by  the Russian Science Foundation under Grant No. \href{https://rscf.ru/en/project/26-1200052/}{26-12-00052}  (the effective hydrodynamic action and its renormalization) and by Basic research program of HSE under Grant No. HSE-BR-2025-57 (the properties of the metastable active state). Some of the authors (A.A.L. and I.S.B.) acknowledge personal support from the Foundation for the Advancement of Theoretical Physics and Mathematics ``BASIS''. 
I.S.B. and A.A.L. acknowledge the hospitality
during the ``Nor-Amberd School in Theoretical Physics 2026” where part of this work has been performed. A.A.L. acknowledges the hospitality during the workshop ``Quantum matter beyond ergodicity and thermalization'' where this work has been finalized. 

\vspace{0.1cm}
The authors acknowledge assistance from Claude (Anthropic) with the proof presented in Appendix~\ref{App:NoGo} and calculations in Appendix~\ref{App:G:2}. All scientific arguments and results remain the
responsibility of the authors.
\end{acknowledgments}

\begin{center}
 \bf{DATA AVAILABILITY}  
\end{center}

The data that support the findings of this article are not
publicly available. The data are available from the authors
upon reasonable request.

\onecolumngrid
\appendix

\section{Saddle point approximation \label{App:Saddle}}

Let us start from the action~\eqref{eq:S:GSigma} and its saddle point equations~\eqref{eq:saddle:G}-\eqref{eq:saddle:Sigma}. To find solutions to this system of equations in diagonal form~\eqref{eq:Sigma:diagonal}, we employ ansatz~\eqref{eq:Sigma:h}-\eqref{eq:PiPhi:1}, since it represents the most general form of the diagonal solution to the Dyson equation~\eqref{eq:saddle:Sigma}. Substituting it into equation~\eqref{eq:saddle:G}, we obtain
\begin{equation}
	\begin{gathered}
		\Sigma_{\textsf{a}\bm k}=-\frac{i}{4}\int_{\bm{p}}
		\Big[v_{\bm{p}}^*v_{\bm{k}}[U^{\dag}_{\bm{k}}\hat{\gamma}_\textsf{a}U_{\bm{p}}]_{\textsf{aa}}\operatorname{tr}_{\textsf{K}}[s_{\textsf{a}}Q_{\textsf{a}\bm p}\tau_1{-}1]
		-v_{\bm{k}}^*v_{\bm{p}}[U^{\dag}_{\bm{p}}\hat{\gamma}_\textsf{a}U_{\bm{k}}]_{\textsf{aa}}
		\operatorname{tr}_{\textsf{K}}[s_{\textsf{a}}Q_{\textsf{a}\bm p}\tau_1{-}1]+\\
		+\sum\limits_{\textsf{c}}|v_{\bm{k}}|^2[U^{\dag}_{\bm{p}}\hat{\gamma}_\textsf{a}U_{\bm{p}}]_{\textsf{cc}}[2Q_{\textsf{c}\bm p}{+}s_{\textsf{a}}(Q_{\textsf{c}\bm p}\tau_1{-}\tau_1Q_{\textsf{c}\bm p}{+}2\tau_1)]+\sum\limits_{\textsf{c}}|v_{\bm{p}}|^2[U^{\dag}_{\bm{k}}\hat{\gamma}_\textsf{c}U_{\bm{k}}]_{\textsf{aa}}[2Q_{\textsf{c}\bm p}{-}s_{\textsf{c}}(Q_{\textsf{c}\bm p}\tau_1{-}\tau_1Q_{\textsf{c}\bm p}{+}2\tau_1)]
		\Big],
	\end{gathered}
\end{equation}
which can be rewritten as the closed system of equations for modes $\lambda_{\textsf{a}\bm{p}}$, $\eta_{\textsf{a}\bm{p}}$, $\pi_{\textsf{a}\bm{p}}$, and $\chi_{\textsf{a}\bm{p}}$:
\begin{equation}
	\begin{cases}
		\chi_{\textsf{a}\bf k}=\int_{\bm{p}}\operatorname{Im}(v_{\bm{p}}^*v_{\bm{k}}[U^{\dag}_{\bm{k}}\hat{\gamma}_\textsf{a}U_{\bm{p}}]_{\textsf{aa}})\left[\frac{1{+}\lambda_{\textsf{a}\bm{p}}{+}s_{\textsf{a}}\eta_{\textsf{a}\bm{p}}}{\sqrt{(1{+}\lambda_{\textsf{a}\bm{p}})^2{+}2\pi_{\textsf{a}\bm{p}}\eta_{\textsf{a}\bm{p}}}}{-}1\right],\\
		\bar{\gamma}_\textsf{a}\pi_{\textsf{a}\bm{k}}=\frac{1}{2}\int_{\bm{p}}\sum\limits_{\textsf{c}}\left([U^{\dag}_{\bm{p}}\hat{\gamma}_\textsf{a}U_{\bm{p}}]_{\textsf{cc}}\left[\frac{(1{+}s_{\textsf{a}}s_{\textsf{c}})\pi_{\textsf{c}\bm{p}}{-}s_{\textsf{a}}(1{+}\lambda_{\textsf{c}\bm{p}})}{\sqrt{(1{+}\lambda_{\textsf{c}\bm{p}})^2{+}2\pi_{\textsf{c}\bm{p}}\eta_{\textsf{c}\bm{p}}}}{+}s_{\textsf{a}}\right]+\frac{[U^{\dag}_{\bm{k}}\hat{\gamma}_\textsf{c}U_{\bm{k}}]_{\textsf{aa}}}{|v_{\bm{k}}|^2}|v_{\bm{p}}|^2\left[\frac{s_{\textsf{c}}(1{+}\lambda_{\textsf{c}\bm{p}})}{\sqrt{(1{+}\lambda_{\textsf{c}\bm{p}})^2{+}2\pi_{\textsf{c}\bm{p}}\eta_{\textsf{c}\bm{p}}}}{-}s_{\textsf{c}}\right]\right),\\
		\eta_{\textsf{a}\bm{k}}=\frac{[U^{\dag}_{\bm{k}}\hat{\gamma}_\textsf{a}U_{\bm{k}}]_{\textsf{aa}}}{\bar{\gamma}_\textsf{a}|v_{\bm{k}}|^2}\int_{\bm{p}}|v_{\bm{p}}|^2\frac{\eta_{\textsf{a}\bm{p}}}{\sqrt{(1{+}\lambda_{\textsf{a}\bm{p}})^2{+}2\pi_{\textsf{a}\bm{p}}\eta_{\textsf{a}\bm{p}}}}\quad\Rightarrow\quad1=\int_{\bm{p}}\frac{[U^{\dag}_{\bm{p}}\hat{\gamma}_\textsf{a}U_{\bm{p}}]_{\textsf{aa}}}{\bar{\gamma}_\textsf{a}}\frac{1}{\sqrt{(1{+}\lambda_{\textsf{a}\bm{p}})^2{+}2\pi_{\textsf{a}\bm{p}}\eta_{\textsf{a}\bm{p}}}},\\
		\bar{\gamma}_\textsf{a}\lambda_{\textsf{a}\bm{k}}=\frac{1}{2}\int_{\bm{p}}\sum\limits_{\textsf{c}}\left([U^{\dag}_{\bm{p}}\hat{\gamma}_\textsf{a}U_{\bm{p}}]_{\textsf{cc}}\left[\frac{s_{\textsf{a}}(s_{\textsf{c}}(1{+}\lambda_{\textsf{c}\bm{p}}){+}\eta_{\textsf{c}\bm{p}})}{\sqrt{(1{+}\lambda_{\textsf{c}\bm{p}})^2{+}2\pi_{\textsf{c}\bm{p}}\eta_{\textsf{c}\bm{p}}}}{-}s_{\textsf{a}}s_{\textsf{c}}\right]+\frac{[U^{\dag}_{\bm{k}}\hat{\gamma}_\textsf{c}U_{\bm{k}}]_{\textsf{aa}}}{|v_{\bm{k}}|^2}|v_{\bm{p}}|^2\left[\frac{s_{\textsf{c}}(s_{\textsf{a}}(1{+}\lambda_{\textsf{c}\bm{p}}){-}\eta_{\textsf{c}\bm{p}})}{\sqrt{(1{+}\lambda_{\textsf{c}\bm{p}})^2{+}2\pi_{\textsf{c}\bm{p}}\eta_{\textsf{c}\bm{p}}}}{-}s_{\textsf{a}}s_{\textsf{c}}\right]\right).
	\end{cases}\label{App:A:system}
\end{equation}

By transforming this system, we can obtain the self-consistency equation
\begin{equation}
0=\int_{\bm{p}}\frac{[U^{\dag}_{\bm{p}}\hat{\gamma}_{\bar{\textsf{a}}}U_{\bm{p}}]_{\textsf{aa}}\eta_{\textsf{a}\bm{p}}}{\sqrt{(1{+}\lambda_{\textsf{a}\bm{p}})^2{+}2\pi_{\textsf{a}\bm{p}}\eta_{\textsf{a}\bm{p}}}}+\int_{\bm{p}}\frac{\bar{\gamma}_{\textsf{a}}[U^{\dag}_{\bm{p}}\hat{\gamma}_\textsf{a}U_{\bm{p}}]_{\bar{\textsf{a}}\bar{\textsf{a}}}}{\bar{\gamma}_{\bar{\textsf{a}}}[U^{\dag}_{\bm{p}}\hat{\gamma}_\textsf{a}U_{\bm{p}}]_{\textsf{aa}}}\frac{[U^{\dag}_{\bm{p}}\hat{\gamma}_{\bar{\textsf{a}}}U_{\bm{p}}]_{\bar{\textsf{a}}\bar{\textsf{a}}}\eta_{\textsf{a}\bm{p}}}{\sqrt{(1{+}\lambda_{\bar{\textsf{a}}\bm{p}})^2{+}2\pi_{\bar{\textsf{a}}\bm{p}}\eta_{\bar{\textsf{a}}\bm{p}}}},
\end{equation}
from which it follows that $\eta_{\textsf{a}\bm{p}}{\equiv}0$. Substituting this condition into a system~\eqref{App:A:system}, we obtain
\begin{equation}
	\begin{cases}
		\chi_{\textsf{a}\bf k}=0,\quad
        \lambda_{\textsf{a}\bm{k}}=0,\\
		\bar{\gamma}_\textsf{a}\pi_{\textsf{a}\bm{k}}=\frac{1}{2}\int_{\bm{p}}\sum\limits_{\textsf{c}}[U^{\dag}_{\bm{p}}\hat{\gamma}_\textsf{a}U_{\bm{p}}]_{\textsf{cc}}
        \frac{(1{+}s_{\textsf{a}}s_{\textsf{c}})\pi_{\textsf{c}\bm{p}}}{1{+}\lambda_{\textsf{c}\bm{p}}},
	\end{cases}\Rightarrow\quad\bar{\gamma}_\textsf{a}\pi_{\textsf{a}\bm{k}}=\int_{\bm{p}}[U^{\dag}_{\bm{p}}\hat{\gamma}_\textsf{a}U_{\bm{p}}]_{\textsf{aa}}\pi_{\textsf{a}\bm{p}}.
\end{equation}
From here we see that the $\pi_{\textsf{a}\bm{p}}$ mode does not depend on the momentum, that is, $\pi_{\textsf{a}\bm{p}}{=}\pi_{\textsf{a}}$, which leads us to the result~\eqref{eq:Sigma:saddle}-\eqref{eq:G:saddle}.

\section{Hydrodynamic modes \label{App:Hydro}}

\subsection{Hydrodynamic ansatz}

In this subsection we explain in detail why coupled ansatz \eqref{eq:Sigma:h} and \eqref{eq:G:h}-\eqref{eq:PiPhi:1} can be used instead of two independent ones to obtain the effective hydrodynamic action in leading order. Indeed, let's take two sets of fields $\pi, \lambda, \eta$, and $\chi$ for the self-energy $\Sigma$ and for the Green's function $G$:
\begin{gather}
\Sigma_{\textsf{a}\bm{p}}^{\mathrm h} = \chi^{(\Sigma)}_{\textsf{a}\bm{p}}\tau_0-i\bar{\gamma}_{\textsf{a}}|v_{\bm{p}}|^2\bigg[
    (1{+}\lambda^{(\Sigma)}_{\textsf{a}\bm{p}})\begin{pmatrix}
        1&2s_{\textsf{a}}\\
		0&-1
	\end{pmatrix}+
    \eta^{(\Sigma)}_{\textsf{a}\bm{p}}\begin{pmatrix}
        0&2\\
		0&0
	\end{pmatrix}-\pi^{(\Sigma)}_{\textsf{a}\bm{p}}\begin{pmatrix}
		s_{\textsf{a}}&1\\
		{-}1&{-}s_{\textsf{a}}
	\end{pmatrix}\bigg].
\end{gather}
\begin{gather}
G^{\mathrm h}_{\textsf{a}\bm{p}}(\varepsilon)=\frac{1}{2}\sum\limits_{\sigma=\pm}\frac{1+\sigma Q^{(G)}_{\textsf{a}\bm{p}}}{\varepsilon{-}s_{\textsf{a}}\xi_{\bm{p}}{-}\chi^{(G)}_{\textsf{a}\bm{p}}{+}i\sigma \bar{\gamma}_\textsf{a}|v_{\bm{p}}|^2 Z^{(G)}_{\textsf{a}\bm{p}}},\quad Z^{(G)}_{\textsf{a}\bm{p}}=\sqrt{(1{+}\lambda^{(G)}_{\textsf{a}\bm{p}})^2{+}2\pi^{(G)}_{\textsf{a}\bm{p}}\eta^{(G)}_{\textsf{a}\bm{p}}},\\
Q^{(G)}_{\textsf{a}\bm{p}}=\frac{1}{\sqrt{1{+}2\Pi^{(G)}_{\textsf{a}\bm{p}}\Phi^{(G)}_{\textsf{a}\bm{p}}}}\!\begin{pmatrix}
			1{-}s_{\textsf{a}}\Pi^{(G)}_{\textsf{a}\bm{p}}&2s_{\textsf{a}}{+}2\Phi^{(G)}_{\textsf{a}\bm{p}}{-}\Pi^{(G)}_{\textsf{a}\bm{p}}\\
			\Pi^{(G)}_{\textsf{a}\bm{p}}&s_{\textsf{a}}\Pi^{(G)}_{\textsf{a}\bm{p}}{-}1
		\end{pmatrix},\quad\Pi^{(G)}_{\textsf{a}\bm{p}}=\frac{\pi^{(G)}_{\textsf{a}\bm{p}}}{1{+}\lambda^{(G)}_{\textsf{a}\bm{p}}},\quad\Phi^{(G)}_{\textsf{a}\bm{p}}=\frac{\eta^{(G)}_{\textsf{a}\bm{p}}}{1{+}\lambda^{(G)}_{\textsf{a}\bm{p}}}.
\end{gather}

The fields with indices $(\Sigma)$ and $(G)$ are related by the exact relation~\eqref{eq:saddle:G} (since the action is quadratic in $G$). With new notations it has form
\begin{gather}
		\Sigma_{\textsf{a}\bm k}^{\mathrm h}=-\frac{i}{4}\int_{\bm{p}}
		\Big[(v_{\bm{p}}^*v_{\bm{k}}[U^{\dag}_{\bm{k}}\hat{\gamma}_\textsf{a}U_{\bm{p}}]_{\textsf{aa}}
		{-}v_{\bm{k}}^*v_{\bm{p}}[U^{\dag}_{\bm{p}}\hat{\gamma}_\textsf{a}U_{\bm{k}}]_{\textsf{aa}})
		\operatorname{tr}_{\textsf{K}}[s_{\textsf{a}}Q^{(G)}_{\textsf{a}\bm p}\tau_1{-}1] 		+\sum\limits_{\textsf{c}{=}\textsf{u},\textsf{d}}\big(|v_{\bm{k}}|^2[U^{\dag}_{\bm{p}}\hat{\gamma}_\textsf{a}U_{\bm{p}}]_{\textsf{cc}}[2Q^{(G)}_{\textsf{c}\bm p}\notag \\
        {+}s_{\textsf{a}}(Q^{(G)}_{\textsf{c}\bm p}\tau_1{-}\tau_1Q^{(G)}_{\textsf{c}\bm p}{+}2\tau_1)]+|v_{\bm{p}}|^2[U^{\dag}_{\bm{k}}\hat{\gamma}_\textsf{c}U_{\bm{k}}]_{\textsf{aa}}[2Q^{(G)}_{\textsf{c}\bm p}{-}s_{\textsf{c}}(Q^{(G)}_{\textsf{c}\bm p}\tau_1{-}\tau_1Q^{(G)}_{\textsf{c}\bm p}{+}2\tau_1)]\big)
		\Big],
\end{gather}
which can be rewritten as the definitions of fields with superscript $(\Sigma)$ via fields with superscript $(G)$:
\begin{equation}
	\begin{cases}
		\chi^{(\Sigma)}_{\textsf{a}\bf k}=\int_{\bm{p}}\operatorname{Im}(v_{\bm{p}}^*v_{\bm{k}}[U^{\dag}_{\bm{k}}\hat{\gamma}_\textsf{a}U_{\bm{p}}]_{\textsf{aa}})\left[\frac{1{+}\lambda^{(G)}_{\textsf{a}\bm{p}}{+}s_{\textsf{a}}\eta^{(G)}_{\textsf{a}\bm{p}}}{\sqrt{(1{+}\lambda^{(G)}_{\textsf{a}\bm{p}})^2{+}2\pi^{(G)}_{\textsf{a}\bm{p}}\eta^{(G)}_{\textsf{a}\bm{p}}}}{-}1\right],\\
        \eta^{(\Sigma)}_{\textsf{a}\bm{k}}=\frac{[U^{\dag}_{\bm{k}}\hat{\gamma}_\textsf{a}U_{\bm{k}}]_{\textsf{aa}}}{\bar{\gamma}_\textsf{a}|v_{\bm{k}}|^2}\int_{\bm{p}}|v_{\bm{p}}|^2\frac{\eta^{(G)}_{\textsf{a}\bm{p}}}{\sqrt{(1{+}\lambda^{(G)}_{\textsf{a}\bm{p}})^2{+}2\pi^{(G)}_{\textsf{a}\bm{p}}\eta^{(G)}_{\textsf{a}\bm{p}}}},\\

		\bar{\gamma}_\textsf{a}\pi^{(\Sigma)}_{\textsf{a}\bm{k}}=\frac{1}{2}\int_{\bm{p}}\sum\limits_{\textsf{c}}\left([U^{\dag}_{\bm{p}}\hat{\gamma}_\textsf{a}U_{\bm{p}}]_{\textsf{cc}}\left[\frac{(1{+}s_{\textsf{a}}s_{\textsf{c}})\pi^{(G)}_{\textsf{c}\bm{p}}{-}s_{\textsf{a}}(1{+}\lambda^{(G)}_{\textsf{c}\bm{p}})}{\sqrt{(1{+}\lambda^{(G)}_{\textsf{c}\bm{p}})^2{+}2\pi^{(G)}_{\textsf{c}\bm{p}}\eta^{(G)}_{\textsf{c}\bm{p}}}}{+}s_{\textsf{a}}\right]+\frac{[U^{\dag}_{\bm{k}}\hat{\gamma}_\textsf{c}U_{\bm{k}}]_{\textsf{aa}}}{|v_{\bm{k}}|^2}|v_{\bm{p}}|^2\left[\frac{s_{\textsf{c}}(1{+}\lambda^{(G)}_{\textsf{c}\bm{p}})}{\sqrt{(1{+}\lambda^{(G)}_{\textsf{c}\bm{p}})^2{+}2\pi^{(G)}_{\textsf{c}\bm{p}}\eta^{(G)}_{\textsf{c}\bm{p}}}}{-}s_{\textsf{c}}\right]\right),\\
		\bar{\gamma}_\textsf{a}\lambda^{(\Sigma)}_{\textsf{a}\bm{k}}=\frac{1}{2}\int_{\bm{p}}\sum\limits_{\textsf{c}}\left([U^{\dag}_{\bm{p}}\hat{\gamma}_\textsf{a}U_{\bm{p}}]_{\textsf{cc}}\left[\frac{s_{\textsf{a}}(s_{\textsf{c}}(1{+}\lambda^{(G)}_{\textsf{c}\bm{p}}){+}\eta^{(G)}_{\textsf{c}\bm{p}})}{\sqrt{(1{+}\lambda^{(G)}_{\textsf{c}\bm{p}})^2{+}2\pi^{(G)}_{\textsf{c}\bm{p}}\eta^{(G)}_{\textsf{c}\bm{p}}}}{-}s_{\textsf{a}}s_{\textsf{c}}\right]+\frac{[U^{\dag}_{\bm{k}}\hat{\gamma}_\textsf{c}U_{\bm{k}}]_{\textsf{aa}}}{|v_{\bm{k}}|^2}|v_{\bm{p}}|^2\left[\frac{s_{\textsf{c}}(s_{\textsf{a}}(1{+}\lambda^{(G)}_{\textsf{c}\bm{p}}){-}\eta^{(G)}_{\textsf{c}\bm{p}})}{\sqrt{(1{+}\lambda^{(G)}_{\textsf{c}\bm{p}})^2{+}2\pi^{(G)}_{\textsf{c}\bm{p}}\eta^{(G)}_{\textsf{c}\bm{p}}}}{-}s_{\textsf{a}}s_{\textsf{c}}\right]\right).
	\end{cases}\label{App:B:system}
\end{equation}

From these equations it follows that
\begin{equation}
\Pi^{(\Sigma)}_{\textsf{a}\bm{p}}\equiv\frac{\pi^{(\Sigma)}_{\textsf{a}\bm{p}}}{1{+}\lambda^{(\Sigma)}_{\textsf{a}\bm{p}}}=\Pi^{(G)}_{\textsf{a}\bm{p}} + O(\Phi^{(G)}),\quad\Phi^{(\Sigma)}_{\textsf{a}\bm{p}}\equiv\frac{\eta^{(\Sigma)}_{\textsf{a}\bm{p}}}{1{+}\lambda^{(\Sigma)}_{\textsf{a}\bm{p}}}=\frac{[U^\dag_{\bm{p}}\hat{\gamma}_{\textsf{a}} U_{\bm{p}}]_{\textsf{aa}}}{\bar{\gamma}_{\textsf{a}} |v_{\bm{p}}|^2}
\int_{\bm{q}} |v_{\bm{q}}|^2 \Phi^{(G)}_{\textsf{a}\bm{q}} + O(\Phi^{(G)2}).
\end{equation}

Repeating the logic from the main text, cf.  Eq.~\eqref{eq:PiPhi:2}, (we note that this point will be described in detail below), we set
\begin{equation}
\Pi^{(G)}_{\textsf{a}\bm{p}}\equiv\Pi^{(G)}_{\textsf{a}},\quad\Phi^{(G)}_{\textsf{a}\bm{p}}\equiv -\frac{2[U^\dag_{\bm{p}}\hat{\gamma}_{\textsf{a}}U_{\bm{p}}]_{\textsf{aa}}|v_{\bm{p}}|^{-2}}{\int_{\boldsymbol{k}} [U_{\boldsymbol{k}}^{\dagger}\hat{\gamma}_{\textsf{a}}U_{\boldsymbol{k}}]_{\textsf{aa}}|v_{\bm{k}}|^{-2}}\Phi^{(G)}_{\textsf{a}},
\end{equation}
which leads us to
\begin{equation}
\Pi^{(\Sigma)}_{\textsf{a}\bm{p}}=\Pi^{(G)}_{\textsf{a}} + O(\Phi^{(G)}),\quad\Phi^{(\Sigma)}_{\textsf{a}\bm{p}}=\Phi^{(G)}_{\textsf{a}\bm{p}}
+ O(\Phi^{(G)2})=-\frac{2[U^\dag_{\bm{p}}\hat{\gamma}_{\textsf{a}}U_{\bm{p}}]_{\textsf{aa}}|v_{\bm{p}}|^{-2}}{\int_{\boldsymbol{k}} [U_{\boldsymbol{k}}^{\dagger}\hat{\gamma}_{\textsf{a}}U_{\boldsymbol{k}}]_{\textsf{aa}}|v_{\bm{k}}|^{-2}}\Phi^{(G)}_{\textsf{a}}
+ O(\Phi^{(G)2}).
\end{equation}

Thus, since the calculation of the hydrodynamic action uses precisely the $\Pi_{\textsf{a}\bm{p}}$ and $\Phi_{\textsf{a}\bm{p}}$ modes, we see that in the leading order the difference in the fields with superscripts $(\Sigma)$ and $(G)$ can be ignored.

\subsection{Derivativeless terms of hydrodynamic action}

When calculating the terms of the action~\eqref{eq:S:h} with the ansatz~\eqref{eq:Sigma:h}-\eqref{eq:PiPhi:1}, $\operatorname{Tr}\Sigma^{\mathrm h}G^{\mathrm h}$ is obtained by direct substitution of $\Sigma^{\mathrm h}$, $G^{\mathrm h}$ and integration over the frequencies of the Green's function. A bit more complex calculation is needed to find $\operatorname{Tr}\ln G^{\mathrm h}$, that is
\begin{equation}
	\begin{gathered}
		\operatorname{Tr}\ln G^{\mathrm h}=\int_{\bm{p},\varepsilon} d\bm{x}\,dt\ln\det G^{\mathrm h}_{\bm{p}}(\varepsilon)=		\sum\limits_{\textsf{a}=\textsf{u},\textsf{d}}\int_{\bm{p},\varepsilon,\bm{x},t}\ln\frac{1}{(\varepsilon{-}s_{\textsf{a}}\xi_{\bm{p}}{-}\chi_{\textsf{a}\bm{p}})^2{+} \bar{\gamma}_{\textsf{a}}^2|v_{\bm{p}}|^4\left[(1{+}\lambda_{\textsf{a}\bm{p}})^2{+}2\pi_{\textsf{a}\bm{p}}\eta_{\textsf{a}\bm{p}}\right]}.
	\end{gathered}
\end{equation}
This integral diverges, but we can subtract an infinite constant (the same integral with zero soft modes) from it:
\begin{equation}
	\begin{gathered}
		\operatorname{Tr}\ln G^{\mathrm h}-\operatorname{Tr}\ln G^{\mathrm h}\big|_{\eta_{\textsf{a}\bm{p}}{=}\lambda_{\textsf{a}\bm{p}}{=}\chi_{\textsf{a}\bm{p}}{=}\pi_{\textsf{a}\bm{p}}{=}0}=		\sum\limits_{\textsf{a}=\textsf{u},\textsf{d}}\int_{\bm{p},\varepsilon,\bm{x},t} \ln\frac{(\varepsilon{-}s_{\textsf{a}}\xi_{\bm{p}})^2{+} \bar{\gamma}_{\textsf{a}}^2|v_{\bm{p}}|^4}{(\varepsilon{-}s_{\textsf{a}}\xi_{\bm{p}}{-}\chi_{\textsf{a}\bm{p}})^2{+} \bar{\gamma}_{\textsf{a}}^2|v_{\bm{p}}|^4\left[(1{+}\lambda_{\textsf{a}\bm{p}})^2{+}2\pi_{\textsf{a}\bm{p}}\eta_{\textsf{a}\bm{p}}\right]}=\\
        =\sum\limits_{\textsf{a}=\textsf{u},\textsf{d}}\int_{\bm{p},\bm{x},t}\bar{\gamma}_{\textsf{a}}|v_{\bm{p}}|^2\left(1-\sqrt{(1{+}\lambda_{\textsf{a}\bm{p}})^2{+}2\pi_{\textsf{a}\bm{p}}\eta_{\textsf{a}\bm{p}}}\right).
	\end{gathered}
\end{equation}
The constant doesn't matter, so the important part is just the root.

The last term, $i\mathcal{S}_{\mathrm L}^{\mathrm h}$, without further assumptions about the modes $\Pi_{\textsf{a}\bm{p}}$ and $\Phi_{\textsf{a}\bm{p}}$, is equal to
\begin{equation}
	\begin{gathered}
    i\mathcal{S}_{\mathrm L}^{\mathrm h}=\frac{(2\pi)^d}{4}\int_{\bm{p},\bm{k}}|v_{\bm{p}}|^2\sum\limits_{\textsf{a},\textsf{c}}[U^\dag_{\bm{k}}\hat{\gamma}_{\textsf{c}}U_{\bm{k}}]_{\textsf{aa}}\operatorname{tr_K}\left[Q_{\textsf{c}\bf p}Q_{\textsf{a}\bf k}{+}\frac{s_{\textsf{c}}}{2}\tau_1[Q_{\textsf{c}\bf p},Q_{\textsf{a}\bf k}]{-}1{+}s_{\textsf{c}}\tau_1(Q_{\textsf{c}\bf p}{-}Q_{\textsf{a}\bf k})\right]=\frac{(2\pi)^d}{2}\int_{\bm{p},\bm{k}}|v_{\bm{p}}|^2\\
    \times\sum\limits_{\textsf{a},\textsf{c}}[U^\dag_{\bm{k}}\hat{\gamma}_{\textsf{c}}U_{\bm{k}}]_{\textsf{aa}}\left[2\delta_{\textsf{ac}}(\Pi_{\textsf{a}\bm{k}}{-}\Pi_{\textsf{a}\bm{p}})(1{-}\Pi_{\textsf{a}\bm{p}}\Phi_{\textsf{a}\bm{p}}){+}s_{\textsf{c}}(1{-}s_{\textsf{a}}\Pi_{\textsf{a}\bm{k}})(\Pi_{\textsf{a}\bm{k}}{-}\Pi_{\textsf{c}\bm{p}})\Phi_{\textsf{a}\bm{k}}{+}\delta_{\textsf{ac}}\Pi_{\textsf{c}\bm{p}}^2\Phi_{\textsf{c}\bm{p}}{-}\Pi_{\textsf{a}\bm{k}}^2\Phi_{\textsf{a}\bm{k}}\right]\Phi_{\textsf{c}\bm{p}}+ O(\Phi^3_{\textsf{a}}).
\end{gathered}
\end{equation}
To make the massive term $\delta_{\textsf{ac}}(\Pi_{\textsf{a}\bm{k}}{-}\Pi_{\textsf{a}\bm{p}})\Phi_{\textsf{c}\bm{p}}$ disappear, we  assume the mode $\Pi_{\textsf{a}\bm{p}}$ to be independent of momentum, $\Pi_{\textsf{a}\bm{p}}{\equiv}\Pi_{\textsf{a}}$. Then, we find
\begin{equation}
	\begin{gathered}
    i\mathcal{S}_{\mathrm L}^{\mathrm h}=\frac{(2\pi)^d}{2}\int_{\bm{p},\bm{k}}|v_{\bm{p}}|^2\sum\limits_{\textsf{a},\textsf{c}}[U^\dag_{\bm{k}}\hat{\gamma}_{\textsf{c}}U_{\bm{k}}]_{\textsf{aa}}\left[\delta_{\textsf{ac}}\Pi_{\textsf{a}}^2\Phi_{\textsf{a}\bm{p}}(\Phi_{\textsf{a}\bm{p}}{-}\Phi_{\textsf{a}\bm{k}})-\delta_{\textsf{a}\bar{\textsf{c}}}(\Pi_{\textsf{u}}{-}\Pi_{\textsf{d}}{+}\Pi_{\textsf{u}}\Pi_{\textsf{d}})\Phi_{\textsf{a}\bm{k}}\Phi_{\bar{\textsf{a}}\bm{p}}\right]+ O(\Phi^3_{\textsf{a}}).
\end{gathered}
\end{equation}
In the remaining expression, the first term $\Pi_{\textsf{a}}^2\Phi_{\textsf{a}\bm{p}}(\Phi_{\textsf{a}\bm{p}}{-}\Phi_{\textsf{a}\bm{k}})$ violates the conservation of the total number of particles, so it must also be eliminated. This can be done by setting
\begin{equation}
\Phi_{\textsf{a}\bm{p}}\equiv-\frac{2[U^\dag_{\bm{p}}\hat{\gamma}_{\textsf{a}}U_{\bm{p}}]_{\textsf{aa}}|v_{\bm{p}}|^{-2}}{\int_{\boldsymbol{k}} [U_{\boldsymbol{k}}^{\dagger}\hat{\gamma}_{\textsf{a}}U_{\boldsymbol{k}}]_{\textsf{aa}}|v_{\bm{k}}|^{-2}}\Phi_{\textsf{a}}.
\end{equation}
Therefore, we get
\begin{equation}
	\begin{gathered}
    i\mathcal{S}_{\mathrm L}^{\mathrm h}=-\beta\int_{\bm{x},t}(\Pi_{\textsf{u}}{-}\Pi_{\textsf{d}}{+}\Pi_{\textsf{u}}\Pi_{\textsf{d}})\Phi_{\textsf{u}}\Phi_{\textsf{d}} + O(\Phi^3_{\textsf{a}}),\quad\beta=\frac{\sum_{\textsf{a}}2 \bar{\gamma}_{\bar{\textsf{a}}}\int_{\bm{k}}[U^\dag_{\bm{k}}\hat{\gamma}_{\bar{\textsf{a}}}U_{\bm{k}}]_{\textsf{aa}}[U^\dag_{\bm{k}}\hat{\gamma}_{\textsf{a}}U_{\bm{k}}]_{\textsf{aa}}|v_{\bm{k}}|^{-2}}{\int_{\boldsymbol{k}} [U_{\boldsymbol{k}}^{\dagger} \hat{\gamma}_{\textsf{u}} U_{\boldsymbol{k}}]_{\textsf{uu}}|v_{\bm{k}}|^{-2}\int_{\boldsymbol{k}} [U_{\boldsymbol{k}}^{\dagger}\hat{\gamma}_{\textsf{d}}U_{\boldsymbol{k}}]_{\textsf{d}\textsf{d}}|v_{\bm{k}}|^{-2}}.
\end{gathered}
\end{equation}

\section{MASSIVE MODES \label{App:Massive}}

\subsection{Contribution to the hydrodynamic action from averaging over massive modes}

Here we calculate averages $\big\langle\operatorname{Tr}(G^{\textsf{h}}\delta\Sigma^{\textsf{m}})^4\big\rangle_0$ and $\big\langle\operatorname{Tr}(G^{\textsf{h}}\delta\Sigma^{\textsf{m}})^2\operatorname{Tr}(G^{\textsf{h}}\delta\Sigma^{\textsf{m}})^2\big\rangle_0$ with the use of hydrodynamic Green's function \eqref{eq:G:h}-\eqref{eq:PiPhi:1} and massive correlator \eqref{eq:SigmaSigma:m}. For brevity, we introduce $\tilde{\xi}_{\textsf{a}\bm{p}}{\equiv}\xi_{\bm{p}}{+}s_{\textsf{a}}\chi_{\textsf{a}\bm{p}}$, $\bar{\gamma}_{\textsf{a}\bm{p}}{=}\bar{\gamma}_{\textsf{a}}|v_{\bm{p}}|^2\sqrt{(1{+}\lambda_{\textsf{a}\bm{p}})^2{+}2\pi_{\textsf{a}}\eta_{\textsf{a}\bm{p}}}$. As in the main text, $\bm{p_\pm}{=}\bm{p}{\pm}\bm{q}/2$, $\bm{k_\pm}{=}\bm{k}{\pm}\bm{q}/2$, $\varepsilon_\pm{=}\varepsilon{\pm}\omega/2$, and $\epsilon_\pm{=}\epsilon{\pm}\omega/2$.

Let's start with $\big\langle\operatorname{Tr}(G^{\textsf{h}}\delta\Sigma^{\textsf{m}})^4\big\rangle_0$. Writing out the trace $\operatorname{Tr}$ in detail, we get
\begin{equation}
	\begin{gathered}
		\left\langle\operatorname{Tr}(\delta\Sigma^{\textsf{m}}G)^4 \right\rangle_0=\sum\limits_{\textsf{abce}}\int_{\bm{p},\bm{k},\bm{q},\varepsilon,\epsilon,\omega}\operatorname{tr}_{\rm K}\Big\langle G^{\textsf{h}}_{\textsf{a}\bm{p_+}}(\varepsilon_+)[\delta\Sigma^{\textsf{m}}_{\bm{p}_+\bm{p}_-}(\omega)]_{\textsf{ab}}G^{\textsf{h}}_{\textsf{b}\bm{p_-}}(\varepsilon_-)[\delta\Sigma^{\textsf{m}}_{\bm{p_-}\bm{k_-}}(\varepsilon{-}\epsilon)]_{\textsf{be}}\\
		\times G^{\textsf{h}}_{\textsf{e}\bm{k_-}}(\epsilon_-)[\delta\Sigma^{\textsf{m}}_{\bm{k_-}\bm{k_+}}({-}\omega)]_{\textsf{ec}}G^{\textsf{h}}_{\textsf{c}\bm{k_+}}(\epsilon_+)[\delta\Sigma^{\textsf{m}}_{\bm{k_+}\bm{p_+}}(\epsilon{-}\varepsilon)]_{\textsf{ca}}\Big\rangle_0.
	\end{gathered}
\end{equation}
After applying the expression for the correlator~\eqref{eq:SigmaSigma:m} and integrating over frequencies in the Green's functions~\eqref{eq:G:h}, this formula takes the form
\begin{equation}
	\begin{gathered}
		\left\langle\operatorname{Tr}(\delta\Sigma^{\textsf{m}}G)^4 \right\rangle_0=\frac{1}{16}\sum\limits_{\textsf{a,b,c}}\sum\limits_{\sigma{=}\pm}\int_{\bm{p_i}}\delta(\bm{p_1}{-}\bm{p_2}{+}\bm{p_3}{-}\bm{p_4})\frac{i\sigma P_{\mu'\nu'}^{(\textsf{a})}v_{\bm{p_2}}^*v_{\bm{p_1}}}{{-}s_{\textsf{a}}\tilde{\xi}_{\textsf{a}\bm{p_1}}{+}s_{\textsf{a}}\tilde{\xi}_{\textsf{a}\bm{p_2}}{-}s_{\textsf{b}}\tilde{\xi}_{\textsf{b}\bm{p_3}}{+}s_{\textsf{c}}\tilde{\xi}_{\textsf{c}\bm{p_4}}{+}i\sigma( \bar{\gamma}_{\textsf{a}\bm{p_1}}{+} \bar{\gamma}_{\textsf{a}\bm{p_2}}{+} \bar{\gamma}_{\textsf{b}\bm{p_3}}{+} \bar{\gamma}_{\textsf{c}\bm{p_4}})}\\
		\Big(2\delta_{\textsf{ac}}v_{\bm{p_1}}^*v_{\bm{p_4}}[U^\dag_{\bm{p_4}}\hat{\gamma}_{\textsf{a}}U_{\bm{p_3}}]_{\textsf{ab}}[U^\dag_{\bm{p_3}}\hat{\gamma}_{\textsf{a}}U_{\bm{p_2}}]_{\textsf{ba}}P_{\mu\nu}^{(\textsf{a})}\operatorname{tr}_{\rm K}\big[\tau_{\mu'}(1{+}\sigma Q_{\textsf{b}\bm{p_3}})\tau_\nu(1{-}\sigma Q_{\textsf{a}\bm{p_4}})\tau_{\nu'}(1{+}\sigma Q_{\textsf{a}\bm{p_1}})\tau_\mu(1{-}\sigma Q_{\textsf{a}\bm{p_2}})\big]-\\
		-\delta_{\textsf{bc}}v_{\bm{p_3}}^*v_{\bm{p_4}}[U^\dag_{\bm{p_4}}\hat{\gamma}_{\textsf{a}}U_{\bm{p_3}}]_{\textsf{bb}}[U^\dag_{\bm{p_1}}\hat{\gamma}_{\textsf{b}}U_{\bm{p_2}}]_{\textsf{aa}}P_{\mu\nu}^{(\textsf{b})}\operatorname{tr}_{\rm K}\big[\tau_{\mu'}(1{+}\sigma Q_{\textsf{b}\bm{p_3}})\tau_\mu(1{-}\sigma Q_{\textsf{a}\bm{p_2}})\big]\operatorname{tr}_{\rm K}\big[\tau_\nu(1{-}\sigma Q_{\textsf{b}\bm{p_4}})\tau_{\nu'}(1{+}\sigma Q_{\textsf{a}\bm{p_1}})\big]-\\
		-v_{\bm{p_1}}^*v_{\bm{p_2}}[U^\dag_{\bm{p_4}}\hat{\gamma}_{\textsf{a}}U_{\bm{p_3}}]_{\textsf{cb}}[U^\dag_{\bm{p_3}}\hat{\gamma}_{\textsf{a}}U_{\bm{p_4}}]_{\textsf{bc}}P_{\mu\nu}^{(\textsf{a})}\operatorname{tr}_{\rm K}\big[\tau_{\mu'}(1{+}\sigma Q_{\textsf{b}\bm{p_3}})\tau_\nu(1{-}\sigma Q_{\textsf{a}\bm{p_2}})\big]\operatorname{tr}_{\rm K}\big[\tau_\mu(1{-}\sigma Q_{\textsf{c}\bm{p_4}})\tau_{\nu'}(1{+}\sigma Q_{\textsf{a}\bm{p_1}})\big]\Big).
	\end{gathered}
\end{equation}
Now we use the definition~\eqref{eq:Q} of the matrix $Q_{\textsf{a}\bm{p}}$ with addition~\eqref{eq:PiPhi:2} and combine terms with the same coefficients to simplify the expression:
\begin{equation}
	\begin{gathered}
		\left\langle\operatorname{Tr}(\delta\Sigma^{\textsf{m}}G)^4 \right\rangle_0=8\int_{\bm{p_i}}\frac{[U^\dag_{\bm{p_1}}\hat{\gamma}_{\textsf{a}}U_{\bm{p_1}}]_{\textsf{aa}}\big|v_{\bm{p_2}}[U^\dag_{\bm{p_3}}\hat{\gamma}_{\textsf{a}}U_{\bm{p_4}}]_{\bar{\textsf{a}}\textsf{a}}{-}v_{\bm{p_4}}[U^\dag_{\bm{p_3}}\hat{\gamma}_{\textsf{a}}U_{\bm{p_2}}]_{\bar{\textsf{a}}\textsf{a}}\big|^2(\bar{\gamma}_{\textsf{a}\bm{p_1}}{+} \bar{\gamma}_{\textsf{a}\bm{p_2}}{+} \bar{\gamma}_{\bar{\textsf{a}}\bm{p_3}}{+} \bar{\gamma}_{\textsf{a}\bm{p_4}})}{(\tilde{\xi}_{\textsf{a}\bm{p_1}}{-}\tilde{\xi}_{\textsf{a}\bm{p_2}}{-}\tilde{\xi}_{\bar{\textsf{a}}\bm{p_3}}{-}\tilde{\xi}_{\textsf{a}\bm{p_4}})^2{+}(\bar{\gamma}_{\textsf{a}\bm{p_1}}{+} \bar{\gamma}_{\textsf{a}\bm{p_2}}{+} \bar{\gamma}_{\bar{\textsf{a}}\bm{p_3}}{+} \bar{\gamma}_{\textsf{a}\bm{p_4}})^2}\\
		\times\delta(\bm{p_1}{-}\bm{p_2}{+}\bm{p_3}{-}\bm{p_4})\frac{\Phi_{\textsf{a}}(s_{\textsf{a}}{-}\Pi_{\textsf{a}})(\Pi_{\textsf{u}}{-}\Pi_{\textsf{d}}{+}\Pi_{\textsf{u}}\Pi_{\textsf{d}})}{\int_{\boldsymbol{k}} [U_{\boldsymbol{k}}^{\dagger}\hat{\gamma}_{\textsf{a}}U_{\boldsymbol{k}}]_{\textsf{aa}}|v_{\bm{k}}|^{-2}}+O(\Phi^2_{\textsf{a}}).
	\end{gathered}
\end{equation}
With notation
\begin{gather}
    \Gamma_{\textsf{a}}{=}\int_{\bm{p_i}}\frac{\delta(\bm{p_1}{-}\bm{p_2}{+}\bm{p_3}{-}\bm{p_4})(\bar{\gamma}_{\textsf{a}\bm{p_1}}{+} \bar{\gamma}_{\textsf{a}\bm{p_2}}{+} \bar{\gamma}_{\bar{\textsf{a}}\bm{p_3}}{+} \bar{\gamma}_{\textsf{a}\bm{p_4}})}{\int_{\boldsymbol{k}} [U_{\boldsymbol{k}}^{\dagger}\hat{\gamma}_{\textsf{a}}U_{\boldsymbol{k}}]_{\textsf{aa}}|v_{\bm{k}}|^{-2}}\frac{[U^\dag_{\bm{p_1}}\hat{\gamma}_{\textsf{a}}U_{\bm{p_1}}]_{\textsf{aa}}\big|v_{\bm{p_2}}[U^\dag_{\bm{p_3}}\hat{\gamma}_{\textsf{a}}U_{\bm{p_4}}]_{\bar{\textsf{a}}\textsf{a}}{-}v_{\bm{p_4}}[U^\dag_{\bm{p_3}}\hat{\gamma}_{\textsf{a}}U_{\bm{p_2}}]_{\bar{\textsf{a}}\textsf{a}}\big|^2}{(\tilde{\xi}_{\textsf{a}\bm{p_1}}{-}\tilde{\xi}_{\textsf{a}\bm{p_2}}{-}\tilde{\xi}_{\bar{\textsf{a}}\bm{p_3}}{-}\tilde{\xi}_{\textsf{a}\bm{p_4}})^2{+}(\bar{\gamma}_{\textsf{a}\bm{p_1}}{+} \bar{\gamma}_{\textsf{a}\bm{p_2}}{+} \bar{\gamma}_{\bar{\textsf{a}}\bm{p_3}}{+} \bar{\gamma}_{\textsf{a}\bm{p_4}})^2},\\
\end{gather}
$\big\langle\operatorname{Tr}(G^{\textsf{h}}\delta\Sigma^{\textsf{m}})^4\big\rangle_0$ can be rewritten in the form~\eqref{eq:deltaS:hydro:massive contribution}.

Now let's process expression $\big\langle\operatorname{Tr}(G^{\textsf{h}}\delta\Sigma^{\textsf{m}})^2\operatorname{Tr}(G^{\textsf{h}}\delta\Sigma^{\textsf{m}})^2\big\rangle_0$ using the fact that the correlator~\eqref{eq:SigmaSigma:m} changes sign when the second pairs of indices are permuted, that is, $\big\langle[\delta\Sigma^{\textsf{m}}_{\bm{p_1p_2}}(t)]_{\textsf{ab}}^{\alpha\beta}[\delta\Sigma^{\textsf{m}}_{\bm{p_3p_4}}(t')]_{\textsf{dc}}^{\gamma\delta}\big\rangle_{0}{=}{-}\big\langle[\delta\Sigma^{\textsf{m}}_{\bm{p_1p_4}}(t)]_{\textsf{ac}}^{\alpha\delta}[\delta\Sigma^{\textsf{m}}_{\bm{p_3p_2}}(t')]_{\textsf{db}}^{\gamma\beta}\big\rangle_{0}$:
\begin{equation}
	\begin{gathered}
		\big\langle\operatorname{Tr}(G^{\textsf{h}}\delta\Sigma^{\textsf{m}})^2\operatorname{Tr}(G^{\textsf{h}}\delta\Sigma^{\textsf{m}})^2\big\rangle_0=2\sum\limits_{\textsf{a,b,c,e}}\sum\limits_{\sigma=\pm}\int_{\bm{p},\bm{k},\bm{q},\varepsilon,\epsilon,\omega}\Big\langle\operatorname{tr}_{\rm K}\Big(G^{\textsf{h}}_{\textsf{a}\bm{p_+}}(\varepsilon_+)[\delta\Sigma^{\textsf{m}}_{\bm{p_+}\bm{p_-}}]_{\textsf{ab}}G^{\textsf{h}}_{\textsf{b}\bm{k}_1}(\varepsilon_-)[\delta\Sigma^{\textsf{m}}_{\bm{p_-}\bm{p_+}}]_{\textsf{ba}}\Big)\\
		\times\operatorname{tr}_{\rm K}\Big(G^{\textsf{h}}_{\textsf{e}\bm{k_-}}(\epsilon_-)[\delta\Sigma^{\textsf{m}}_{\bm{k_-}\bm{k}_+}]_{\textsf{ec}}G^{\textsf{h}}_{\textsf{c}\bm{k_+}}(\epsilon_+)[\delta\Sigma^{\textsf{m}}_{\bm{k_+}\bm{k_-}}]_{\textsf{ce}}\Big)\Big\rangle_0=\\
        =-2\sum\limits_{\textsf{a,b,c,e}}\sum\limits_{\sigma=\pm}\int_{\bm{p},\bm{k},\bm{q},\varepsilon,\epsilon,\omega}\Big\langle\operatorname{tr}_{\rm K}\Big(G^{\textsf{h}}_{\textsf{a}\bm{p_+}}(\varepsilon_+)[\delta\Sigma^{\textsf{m}}_{\bm{p_+}\bm{p_-}}]_{\textsf{ab}}G^{\textsf{h}}_{\textsf{b}\bm{k}_1}(\varepsilon_-)[\delta\Sigma^{\textsf{m}}_{\bm{p_-}\bm{k_-}}]_{\textsf{be}}\\
		\times G^{\textsf{h}}_{\textsf{e}\bm{k_-}}(\epsilon_-)[\delta\Sigma^{\textsf{m}}_{\bm{k_-}\bm{k}_+}]_{\textsf{ec}}G^{\textsf{h}}_{\textsf{c}\bm{k_+}}(\epsilon_+)[\delta\Sigma^{\textsf{m}}_{\bm{k_+}\bm{p_+}}]_{\textsf{ca}}\Big)\Big\rangle_0=-2\big\langle\operatorname{Tr}(G^{\textsf{h}}\delta\Sigma^{\textsf{m}})^4\big\rangle_0.
	\end{gathered}
\end{equation}

The coefficient 2 is related to the two ways of pairing $\delta\Sigma^{\textsf{m}}$ during averaging.

\subsection{Why are there no terms without $\Phi$-mode in higher orders after integration over massive modes?\label{App:NoGo}}

Let us consider the hydrodynamic Greens' function in the presence of the $\pi_{\textsf{a}}$-mode only:
\begin{gather}
G^{\mathrm h}_{\textsf{a}\bm{p}}(\varepsilon)=\frac{1}{2}\sum\limits_{\sigma=\pm}\frac{1+\sigma Q_{\textsf{a}\bm{p}}}{\varepsilon{-}s_{\textsf{a}}\xi_{\bm{p}}{+}i\sigma \bar{\gamma}_\textsf{a}|v_{\bm{p}}|^2},\quad Q_{\textsf{a}\bm{p}}=\begin{pmatrix}
			1{-}s_{\textsf{a}}\pi_{\textsf{a}\bm{p}}&2s_{\textsf{a}}{-}\pi_{\textsf{a}\bm{p}}\\
			\pi_{\textsf{a}\bm{p}}&s_{\textsf{a}}\pi_{\textsf{a}\bm{p}}{-}1
		\end{pmatrix}.
\end{gather}

The $\pi_{\textsf{a}}$-mode can be represented by rotating the matrices $Q_{\textsf{a}\bm{p}}$ and $G^{\mathrm h}_{\textsf{a}\bm{p}}$:
\begin{gather}
Q_{\textsf{a}\bm{p}} = e^{\psi_{\textsf{a}}\tau_1} \begin{pmatrix}
1 & 2s_{\textsf{a}} \\
0 & -1\end{pmatrix}
e^{-\psi_{\textsf{a}}\tau_1}, \qquad \pi_{\textsf{a}}=\sinh(2\psi_{\textsf{a}}) -2 s_{\textsf{a}}\sinh^2\psi_{\textsf{a}},\\
G^{\mathrm h}_{\textsf{a}\bm{p}}(\varepsilon){=}\sum\limits_{\sigma=\pm}\frac{e^{\psi_{\textsf{a}}\tau_1}\Lambda_{\textsf{a}}^{(\sigma)}e^{-\psi_{\textsf{a}}\tau_1}}{\varepsilon{-}s_{\textsf{a}}\xi_{\bm{p}}{+}i\sigma \bar{\gamma}_\textsf{a}|v_{\bm{p}}|^2 }, \qquad \Lambda_{\textsf{a}}^{(+)}=\begin{pmatrix}
1 & s_{\textsf{a}} \\
0 & 0 
\end{pmatrix}, \quad \Lambda_{\textsf{a}}^{(-)}=\begin{pmatrix}
0 & -s_{\textsf{a}} \\
0 & 1 
\end{pmatrix}.
\end{gather}

Next, we make rotation in Keldysh space that translates $\tau_1\to \tau_3$:
\begin{gather}
K^{-1} \tau_1  K = \tau_3, \quad K = \begin{pmatrix}
1 &-1 \\
1 & 1
\end{pmatrix}, \quad K^{-1}  =\frac{1}{2} \begin{pmatrix}
1 &1 \\
-1 & 1
\end{pmatrix},\\
\tilde{\Lambda}^{(\sigma)}_{\textsf{a}} = K^{-1} e^{\psi_{\textsf{a}}\tau_1}\Lambda_{\textsf{a}}^{(\sigma)}e^{-\psi_{\textsf{a}}\tau_1} K,\quad 
[\tilde{\Lambda}^{(+)}_{\textsf{u}}]_{\eta\eta'} = \eta e^{\psi_{\textsf{u}}(\eta-1)}\delta_{\eta',1}, \quad [\tilde{\Lambda}^{(+)}_{\textsf{d}}]_{\eta\eta'} = -\eta e^{\psi_{\textsf{d}}(1+\eta)}\delta_{\eta',-1},\notag \\
[\tilde{\Lambda}^{(-)}_{\textsf{u}}]_{\eta\eta'} = \delta_{\eta,-1} e^{-\psi_{\textsf{u}}(\eta'+1)}, \quad [\tilde{\Lambda}^{(-)}_{\textsf{d}}]_{\eta\eta'} = \delta_{\eta,1} e^{\psi_{\textsf{d}}(1-\eta')}.
\end{gather}

Here $\eta,\eta'{=}{\pm} 1$. This means that we can write $\tilde{\Lambda}_{\textsf{a}}^{(\sigma)} {=} u^{(\sigma)}_{\textsf{a}} [v^{(\sigma)}_{\textsf{a}}]^T$, where vectors 
$u$ and $v$ are given as
\begin{gather}
u^{(+)}_{\textsf{a},\eta}=\eta s_{\textsf{a}} e^{\psi_{\textsf{a}}(\eta-s_{\textsf{a}})}, \quad v^{(+)}_{\textsf{a},\eta}=\delta_{\eta,s_{\textsf{a}}}, \quad u^{(-)}_{\textsf{a},\eta}=\delta_{\eta,-s_{\textsf{a}}}, \quad v^{(-)}_{\textsf{a},\eta}=e^{-\psi_{\textsf{a}}(\eta+s_{\textsf{a}})}.
\end{gather}

With this new notation, let us consider the diagram of the type $\langle \Tr (G^{\rm h} \delta\Sigma^{\rm m})^n\rangle$. After averaging this diagram (we exclude all terms with $G^{\rm h}(t,t)$), $\delta \Sigma^{\rm m}$ enter at times $t_1,\dots,t_{n/2}$. Depending on how times are arranged each $G^{\rm h}$ contributes either $\tilde{\Lambda}_{\textsf{a}}^{(+)}$ or $\tilde{\Lambda}_{\textsf{a}}^{(-)}$. Then $\Tr$ over Keldysh space transforms into a product of scalars of the type $v^T \delta \Sigma^{\rm m} u$. Let us assume that $t_1$ is a maximal time in a sequence. Then the scalars involving $\delta\Sigma^{\rm m}(t_1)$  can be written as  
\begin{gather}
\langle [v^{(+)}_{\textsf{a}}]^T \delta \Sigma_{\textsf{ab}}^{\rm m} u^{(-)}_{\textsf{b}}
[v^{(+)}_{\textsf{d}}]^T \delta \Sigma_{\textsf{dc}}^{\rm m} u^{(-)}_{\textsf{c}}\rangle
= \delta_{\alpha,s_{\textsf{a}}}\delta_{\gamma,s_{\textsf{d}}} 
\delta_{\beta,-s_{\textsf{b}}}\delta_{\delta,-s_{\textsf{c}}}  \langle [\delta \Sigma_{\textsf{ab}}^{\rm m}]^{\alpha\beta} [\delta \Sigma_{\textsf{cd}}^{\rm m}]^{\gamma\delta}\rangle \equiv 0 ,
\end{gather}
where we take into account that in  new basis 
\begin{gather}
	\big\langle[\delta\Sigma^{\textsf{m}}_{\bm{p_1p_2}}(t)]_{\textsf{ab}}^{\alpha\beta}[\delta\Sigma^{\textsf{m}}_{\bm{p_3p_4}}(t')]_{\textsf{dc}}^{\gamma\delta}\big\rangle_{0}=-\frac{(2\pi)^d}{2}\delta(\bm{p_1}{-}\bm{p_2}{+}\bm{p_3}{-}\bm{p_4})\delta(t{-}t')\Big(v_{\bm{p_1}}^*v_{\bm{p_2}}\delta_{\textsf{ab}}[U^\dag_{\bm{p_3}}\hat{\gamma}_{\textsf{a}}U_{\bm{p_4}}]_{\textsf{dc}}
		\tilde{P}_{\alpha\gamma}^{(\textsf{a})}\delta^{\alpha\delta}\delta^{\gamma\beta}\notag\\
        -v_{\bm{p_3}}^*v_{\bm{p_2}}\delta_{\textsf{bd}}[U^\dag_{\bm{p_1}}\hat{\gamma}_{\textsf{b}}U_{\bm{p_4}}]_{\textsf{ac}}
        \tilde{P}_{\gamma\alpha}^{(\textsf{b})}\delta^{\gamma\delta}\delta^{\alpha\beta}+v_{\bm{p_3}}^*v_{\bm{p_4}}\delta_{\textsf{cd}}[U^\dag_{\bm{p_1}}\hat{\gamma}_{\textsf{c}}U_{\bm{p_2}}]_{\textsf{ab}}P_{\gamma\alpha}^{(\textsf{c})}\delta^{\gamma\beta}\delta^{\alpha\delta}-v_{\bm{p_1}}^*v_{\bm{p_4}}\delta_{\textsf{ac}}[U^\dag_{\bm{p_3}}\hat{\gamma}_{\textsf{a}}U_{\bm{p_2}}]_{\textsf{db}}\tilde{P}_{\alpha\gamma}^{(\textsf{a})}\delta^{\alpha\beta}\delta^{\gamma\delta}\Big),
\end{gather}
where $\tilde{P}_{\eta\eta'}^{(\textsf{a})}{=} 2{+}s_{\textsf{a}}\eta'{-}s_{\textsf{a}}\eta $.

Exactly the same logic is applicable for diagrams of a type $\langle\langle \Tr (G^{\rm h} \delta\Sigma^{\rm m})^n \Tr (G^{\rm h} \delta\Sigma^{\rm m})^k\rangle\rangle$ if $\delta\Sigma^{\rm m}$ with the maximal time enter different traces. 

These results mean that $\langle \exp[\Tr\ln(1{-}G^{\rm h} \delta\Sigma^{\rm m}){+}\Tr G^{\rm h} \delta\Sigma^{\rm m}]\rangle$ is independent of $\psi_{\textsf{a}}$ and, as a consequence, of $\pi_{\textsf{a}}$. 

\vspace{1cm}
\twocolumngrid

\section{Solution of the master equation \eqref{eq:Master:eq}\label{App:0DRD}}

In this Appendix, we analyze the master equation \eqref{eq:Master:eq} for the half-filled case. We note that Eq.~\eqref{eq:Master:eq} conserves the difference $k_{\textsf{u}}{-}k_{\textsf{d}}$. Therefore, if we start from equal populations of the two particle species, $k_{\textsf{u}}{=}k_{\textsf{d}}$, then $P_t(k_{\textsf{u}},k_{\textsf{d}}){\sim} \delta_{k_{\textsf{u}},k_{\textsf{d}}}$. Consequently, as follows from Eq.~\eqref{eq:def:Gt}, the characteristic function reduces to $G_t(\rho_{\textsf{u}},\rho_{\textsf{d}}){\equiv}G_t(\rho)$, where $\rho{=}\rho_{\textsf{u}}\rho_{\textsf{d}}$. Equation~\eqref{eq:chG} then reads
\begin{equation}
 \partial_t G_t(\rho) =  (1-\rho)[\beta\rho \partial_\rho^2 G_t(\rho)+(\beta -\Gamma \rho)\partial_\rho G_t(\rho)]\, . 
 \label{eq:App:Gteq}
\end{equation}
In analysis of this equation we follow ideas of Ref.~\cite{Assaf2006}. In addition to the trivial steady-state solution $G_t{=}1$, the above equation admits a nontrivial steady-state solution $G^{\rm st}_t{=}{\rm Ei}(\Gamma \rho/\beta)/{\rm Ei}(\Gamma/\beta)$, where ${\rm Ei}(z)=-\int_{-z}^\infty dt \exp(-t)/t$ is the exponential integral. Since the average particle number is given by the derivative $\partial_\rho G_t(\rho)$ at $\rho{=}1$, the nontrivial steady-state solution corresponds to a non-zero average particle number equal to $e^{\Gamma/\beta}/{\rm Ei}(\Gamma/\beta){\simeq} \Gamma/\beta$ for $\Gamma/\beta{\gg}1$. We note that it coincides with the prediction for an active phase. 
However, $G^{\rm st}_t(\rho)$ is not reached as $t{\to}\infty$, because $G^{\rm st}_t(\rho{\to} 0){\sim} \ln \rho$, whereas, according to the definition in Eq.~\eqref{eq:def:Gt}, $G_t(\rho{\to} 0){\to} {\rm const}$.
The explicit solution of Eq.~\eqref{eq:App:Gteq} can be written as
\begin{gather}
G_t(\rho) = 1 + \sum_{n\neq 0} e^{-\lambda_n \beta t} a_n \mathcal{H}_C(\lambda_n,0;1,0,-\Gamma/\beta;\rho) ,  
\end{gather}
where $\mathcal{H}_C(a,q;\alpha,\beta,\gamma;z)$ is the confluent Heun function~\cite{ronveaux1995heun} and $\lambda_n$ are positive roots of the equation $\mathcal{H}_C(\lambda_n,0;1,0,-\Gamma/\beta;1){=}0$ following from the boundary condition $G_t(\rho{=}1){=}1$. The coefficients $a_n$ are determined by the initial characteristic function $G_{0}(\rho)$ as
\begin{equation}
 a_n {=} \frac{\int_0^1 d\rho (1{-}\rho)^{-1} e^{{-}\frac{\Gamma\rho}{\beta}} [G_{0}(\rho){-}1]\mathcal{H}_C(\lambda_n,0;1,0,{-}\frac{\Gamma}{\beta};\rho)}{\int_0^1 d\rho (1{-}\rho)^{-1} e^{{-}\frac{\Gamma\rho}{\beta}} \mathcal{H}^2_C(\lambda_n,0;1,0,-\frac{\Gamma}{\beta};\rho)}  .  
\end{equation}
We note that for $\Gamma{=}0$, the confluent Heun function reduces to the Jacobi polynomial $P_{n}^{(-1,0)}(2\rho{-}1)$ with $\lambda_n{=}n^2$, $n{=}1,2,\dots$.

In the opposite regime, $\Gamma/\beta{\gg}1$, the $n{=}1$ eigenvalue becomes exponentially small. This can be most easily seen semiclassically. Indeed, at $t{\gg}1/\Gamma$ the solution for an initial state in the active phase reduces to the term with $n{=}1$, 
\begin{equation}
G_t(\rho)= 1-e^{-\lambda_1\beta t}\Bigl [1-\tilde{G}(\rho)\Bigr ]
\label{eq:Gt:as:D}
\end{equation}
with $\tilde{G}(1){=}1$ and $\tilde{G}(0){=}0$. Essentially, Eq.~\eqref{eq:Gt:as:D} suggests that in the regime where all modes except the one with $n{=}1$ can be neglected, $\tilde{G}(\rho)$ plays the role of an initial distribution function.
Substituting Eq.~\eqref{eq:Gt:as:D} into Eq.~\eqref{eq:App:Gteq}, we find
\begin{equation}
(1-\rho)\Bigl[\rho\,\partial_\rho^2{+}\Bigl(1{-}\frac{\Gamma\rho}{\beta}\Bigr)\partial_\rho\Bigr]\tilde{G} =\lambda_1 (1-\tilde{G}) .
\label{eq:App:GQS}
\end{equation}
At $\Gamma\rho/\beta{\gg}1$ its right-hand side can be neglected, and $\tilde{G}$ coincides with the nontrivial steady-state solution, $\tilde{G}{\simeq}G^{\rm st}_t{\simeq}\rho^{-1}\exp[{-}(\Gamma/\beta)(1{-}\rho)]$. On the other hand, at $\rho{\ll}1$ one can set $1{-}\rho{\to}1$ and $1{-}\tilde{G}{\to}1$ in Eq.~\eqref{eq:App:GQS}, and the resulting solution that is regular at $\rho{=}0$ obeys $\rho\,\partial_\rho \tilde{G}{=}(\beta\lambda_1/\Gamma)[\exp(\Gamma\rho/\beta){-}1]$. By matching the two solutions at $\beta/\Gamma{\ll}\rho{\ll}1$, we find
\begin{equation}
\lambda_1\simeq\frac{\Gamma^2}{\beta^2}\exp\Bigl({-}\frac{\Gamma}{\beta}\Bigr) .
\label{eq:App:lambda1}
\end{equation}

\section{Detailed derivation of renormalization group equations}\label{App:RG}

Let us split the hydrodynamic action \eqref{eq:S:final} into a quadratic part and a quartic one, $\mathcal{S}_{\rm eff} {=}\mathcal{S}_2{+}\mathcal{S}_4$:
\begin{gather}
i\mathcal{S}_2=\int d \bm{x}\, dt \left [
\sum_{\textsf{a}}\phi_{\textsf{a}}(\partial_t {+} D_{\textsf{a}} \nabla^2{-}\Gamma_{\textsf{a}} ) \rho_{\textsf{a}} {+} \beta \phi_{\textsf{u}}\phi_{\textsf{d}}
\right],\notag\\
i\mathcal{S}_4=\int d \bm{x}\, dt \,\rho_{\textsf{u}}\rho_{\textsf{d}}\big[\Gamma_{\textsf{u}} \rho_{\textsf{u}}\phi_{\textsf{u}}{+}
\Gamma_{\textsf{d}} \rho_{\textsf{d}}\phi_{\textsf{d}}{-}\beta \phi_{\textsf{u}}\phi_{\textsf{d}}\big].
\end{gather}
This representation makes it possible to expand $e^{i\mathcal{S}}$ in terms of $\mathcal{S}_4$, thereby generating corrections to the $\beta$ and $\Gamma_{\textsf{a}}$ coefficients in the quadratic action. The scheme follows a standard format:
\begin{gather}
	\int \mathcal{D}[\rho_{\textsf{a}},\phi_{\textsf{a}}]\,e^{i\mathcal{S}_{\rm eff}}\approx \int \mathcal{D}[\rho_{\textsf{a}},\phi_{\textsf{a}}]\,e^{i\mathcal{S}_2}\Big[1{+}\left\langle  i\mathcal{S}_4\right\rangle{-}\frac{1}{2}\left\langle \mathcal{S}_4^2\right\rangle\Big]
	\notag \\
    \approx\int \mathcal{D}[\rho_{\textsf{a}},\phi_{\textsf{a}}]\,\exp\left\{i\mathcal{S}_2{+}\left\langle  i\mathcal{S}_4\right\rangle{-}\frac{\left\langle \mathcal{S}_4^2\right\rangle}{2}{+}\frac{\left\langle \mathcal{S}_4\right\rangle^2}{2}\right\}.
\end{gather}
Averaging $\left\langle\cdot\cdot\cdot\right\rangle$ is determined by propagators derived from a quadratic action:
\begin{gather}
\langle \rho_{\textsf{u}}(\omega,\bm{k}) \rho_{\textsf{d}}({-}\omega,{-}\bm{k})\rangle
{=}\frac{{-}\beta}{(i\omega{-}D_{\textsf{u}} k^2{-}\Gamma_{\textsf{u}})(i\omega{+}D_{\textsf{d}} k^2{+}\Gamma_{\textsf{d}})} ,\notag \\
\langle \rho_{\textsf{a}}(\omega,\bm{k}) \phi_{\textsf{b}}({-}\omega,{-}\bm{k})\rangle = \frac{\delta_{\textsf{ab}}}{-i\omega{+}D_{\textsf{a}} k^2{+}\Gamma_{\textsf{a}}}, \notag \\
\langle \phi_{\textsf{a}}(\omega,\bm{k}) \phi_{\textsf{b}}({-}\omega,{-}\bm{k})\rangle = 0 .
 \end{gather}

The bare scaling transformation is as follows (see e.g. Ref. \cite{Kamenev-book2025})
\begin{equation}
\begin{gathered}
	\bm{x}\rightarrow b \bm{x}, \quad t \rightarrow b^z t, \quad \phi_{\textsf{a}}(\bm{x}, t) \rightarrow b^{\chi_{\textsf{a}}} \phi_{\textsf{a}}\left(b \bm{x}, b^z t\right), \\
    \rho_{\textsf{a}}(\bm{x}, t) \rightarrow b^{s_{\textsf{a}}\tilde{\chi}} \rho_{\textsf{a}}\left(b \bm{x}, b^z t\right) .
\end{gathered}
\end{equation}
To fix the diffusion operator (which is not renormalized), one must require $d{+}s_{\textsf{a}}\tilde{\chi}{+}\chi_{\textsf{a}}{=}d{+}z{-}2{+}s_{\textsf{a}}\tilde{\chi}{+}\chi_{\textsf{a}}{=}0$, which leads to $z{=}2$ and $\chi_{\textsf{a}}{=}{-}d{-}s_{\textsf{a}}\tilde{\chi}$. Thus, the bare scaling of the rates of recombination and impact ionization processes, respectively, is
\begin{equation}
\begin{gathered}
	\beta'=b^{2-d}\beta,\quad\Gamma'_{\textsf{a}}=b^{2}\Gamma_{\textsf{a}}.
\end{gathered}
\end{equation}
The deviation from the upper critical dimension is $\epsilon{=}2{-}d$.

\begin{figure}[b]
\centerline{\includegraphics[width=1\columnwidth]{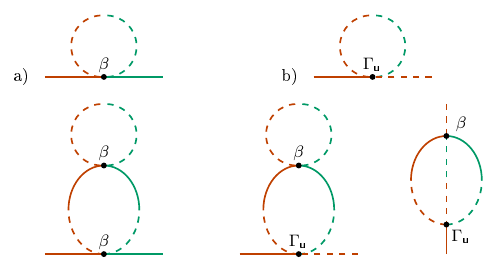}
}
\caption{One- and two-loop renormalization of running constants $\beta$ (a) and $\Gamma_{\textsf{u}}$ (b). Full and dashed lines represent $\phi$ and $\rho$ respectively. Color denotes band index. Each bold dot carries a factor of $\beta$ or $\Gamma_{\textsf{u}}$, as indicated by the labels.
}
\label{fig:RG:diag}
\end{figure}

\subsection{Renormalization of $\beta$}

One loop correction to $\beta$ comes from $\langle i\mathcal{S}_4\rangle$, see the top diagram in Fig.~\ref{fig:RG:diag}a, that is
\begin{gather}
-\beta \int\limits_{\omega,\bm{k}} \langle \rho_{\textsf{u}}(\omega,\bm{k}) \rho_{\textsf{d}}(-\omega,-\bm{k})\rangle
=-\frac{\beta^2 K_d}{D} \frac{\Gamma(1-\frac{\epsilon}{2})\Gamma(1+\frac{\epsilon}{2})}{\epsilon}
\notag\\ \simeq -\beta \frac{\beta K_d}{D\epsilon} .
\end{gather}
Here $D{=}D_{\textsf{u}}{+}D_{\textsf{d}}$ and $K_d{=}S_d h^{d-2}/[(2\pi)^d]$ where $h^2{=}\Gamma/D$ with $\Gamma{=}\Gamma_{\textsf{u}}{+}\Gamma_{\textsf{d}}$ and $S_d{=}2\pi^{d/2}/\Gamma(d/2)$ is an area of the unit $d$-dimensional sphere. We note that $h$ effectively regulates the infra-red behavior, i. e. $h$ competes with $1/L$ where $L$ is the system size. The two-loop correction from $\langle \mathcal{S}_4^2/2\rangle$ is given by the bottom diagram in Fig.~\ref{fig:RG:diag}a:
\begin{gather}
\beta^2\int\limits_{\omega,\bm{k}} \frac{1}{-i\omega+D_{\textsf{u}}k^2+\Gamma_{\textsf{u}}} \frac{1}{i\omega+D_{\textsf{d}}k^2+\Gamma_{\textsf{d}}} \notag \\
\times\int\limits_{\Omega,\bm{K}}\frac{{-}\beta}{(i\Omega{-}D_{\textsf{u}}K^2{-}\Gamma_{\textsf{u}})(i\Omega{+}D_{\textsf{d}}K^2{+}\Gamma_{\textsf{d}})} {=} \beta \Big(\frac{\beta K_d}{D\epsilon}\Big)^2.
\end{gather}
Therefore, within the two-loop approximation, we can write
\begin{equation}
\frac{\beta^\prime K_d}{D} = \frac{\beta K_d}{D} \left [1 -\frac{\beta K_d}{D\epsilon}+\left (\frac{\beta K_d}{D\epsilon}\right )^2\right ].
\end{equation}

Now we employ the minimal subtraction scheme. We introduce an arbitrary length scale $l$ (it has meaning of the ultra-violet scale) and dimensionless coupling $\bar{\beta}$ such that $\beta S_d/[(2\pi)^d D]= l^{-\epsilon} \bar{\beta} Z(\bar{\beta})$. Using these notations, we find
\begin{gather}
\frac{\beta^\prime K_d}{D} {=} (hl)^{-\epsilon}\bar{\beta} Z \left [1{-}\frac{(hl)^{-\epsilon}\bar{\beta} Z }{\epsilon}{+} \frac{(hl)^{-2\epsilon}\bar{\beta}^2 Z^2}{\epsilon^2} \right ],\notag\\
Z  = 1+\frac{\bar{\beta}}{\epsilon}+\frac{\bar{\beta}^2}{\epsilon^2}.
\end{gather} 
The RG equation for $\bar{\beta}$ can be obtained from the condition that $\beta^\prime$ is independent of a length scale $l$:
\begin{gather}
\epsilon+ \frac{d\ln\bar{\beta}}{d\ln l} + \frac{d\ln Z}{d\ln\bar{\beta}}  \frac{d\ln\bar{\beta}}{d\ln l} = 0
\end{gather}
or
\begin{gather}
\frac{d\bar{\beta}}{d\ln l/L} = \frac{-\epsilon \bar{\beta}}{1+\bar{\beta}\frac{d\ln Z}{d\bar{\beta}}} = -\epsilon \bar{\beta}{+}\bar{\beta}^2{+}O(\bar{\beta}^3).
\end{gather}
Here we added also infra-red scale $L$. Then, final result becomes Eq. \eqref{eq:RG:beta}. 
As one can check, there are no further non-trivial corrections to the renormalization of $\bar{\beta}$. So, RG Eq. \eqref{eq:RG:beta} is exact. 

\subsection{Renormalization of $\Gamma_{\textsf{a}}$}

Similarly, the one- and two-loop corrections to the $\Gamma_{\textsf{a}}$ are given by $\langle i\mathcal{S}_4\rangle$ and $\langle \mathcal{S}_4^2/2\rangle$ respectively. The corresponding diagrams are shown in Fig.~\ref{fig:RG:diag}b. The one-loop diagram (Fig.~\ref{fig:RG:diag}b, top) and the two-loop contribution from left bottom diagram in Fig.~\ref{fig:RG:diag}b are exactly the same as for $\beta$. The only new nontrivial diagram is right bottom one in Fig.~\ref{fig:RG:diag}b. It can be written as   
\begin{gather}
2\Gamma_{\textsf{u}} \beta \int_{\omega,k,\Omega,K}
\frac{1}{{-}i\omega{-}i\Omega{+}D_{\textsf{u}} (\bm{k}{+}\bm{K})^2{+}\Gamma_{\textsf{u}}}
\frac{1}{i\omega {+} D_{\textsf{d}}k^2{+}\Gamma_{\textsf{d}}}
\notag \\
{\times}\frac{(-\beta)}{(i\Omega {+} D_{\textsf{u}} K^2{+}\Gamma_{\textsf{u}})(i\Omega{-}D_{\textsf{d}}K^2{-}\Gamma_{\textsf{d}})}{\simeq} \Gamma_{\textsf{u}} \Big (\frac{\beta K_d}{D \epsilon}\Big )^2  \alpha_{\textsf{u}}^{-\epsilon/2},
\end{gather}
where $\alpha_{\textsf{u}}{=}(D^2{-}D^2_{\textsf{d}})/D^2$. 
The total result is as follows:
\begin{equation}
\Gamma_{\textsf{a}}'= \Gamma_{\textsf{a}} \left [1{-} 2\frac{\beta K_d}{D\epsilon}
{+}\left (\frac{\beta K_d}{D \epsilon}\right )^2  \left (3{-}\frac{\epsilon}{2} \ln \alpha_{\textsf{a}}\right )
\right ],
\end{equation}
 For the renormalized dimensionless $\Gamma_{\textsf{a}}$ it takes the form
\begin{equation}
\Gamma^\prime_{\textsf{a}}{=}(hl)^{2}\bar{\Gamma}_{\textsf{a}} Z_{\Gamma_{\textsf{a}}} \Bigg [1{-} 2\frac{\bar{\beta}  Z (hl)^{\epsilon}}{\epsilon}
{+}\frac{\bar{\beta}^2  Z^2 (hl)^{2\epsilon}}{2\epsilon^2}
\left (6{-} \epsilon \ln \alpha_{\textsf{a}}\right )
\Bigg ] .
\end{equation}
Employing again the minimal subtraction scheme, we find $Z_{\Gamma_{\textsf{a}}}$ as
\begin{equation}
\begin{gathered}
Z_{\Gamma_{\textsf{a}}}^{-1}{=}1{-}2\frac{\bar{\beta}}{\epsilon}{+}\left (\frac{\bar{\beta}}{\epsilon}
\right )^2  \left (1{-} \frac{\epsilon}{2} \ln \alpha_{\textsf{a}}\right ){+}O(\bar{\beta}^3), \\
\ln Z_{\Gamma_{\textsf{a}}}^{-1} {=} {-}2 \frac{\bar{\beta}}{\epsilon} {-}\left (\frac{\bar{\beta}}{\epsilon}
\right )^2  \left (1{+}\frac{\epsilon}{2} \ln \alpha_{\textsf{a}}\right ){+}O(\bar{\beta}^3).
\end{gathered}
\end{equation}
The RG equation for $\bar{\Gamma}_{\textsf{a}}$ becomes
\begin{equation}
\begin{gathered}
\frac{d\ln \bar{\Gamma}_{\textsf{a}}}{d \ln l}=-2 + \frac{d\ln Z_{\Gamma_{\textsf{a}}}^{-1}}{d\bar{\beta}}\frac{d\bar{\beta}}{d\ln l}\\
= -2 +2 \bar{\beta}+\bar{\beta}^2 \ln \alpha_{\textsf{a}}+O(\bar{\beta}^3).
\end{gathered}
\end{equation}
Rewriting this RG equation for the running infra-red length scale $L$, we find Eq. \eqref{eq:RG:Gamma}.

\section{Exact critical exponents in $d{=}1$}
\label{sec:1d}

In this section, we derive the scaling dimensions of the branching perturbations at the infrared annihilation fixed point. To this end, we consider how a single branching event of species $\textsf{a}$ creating two
$\textsf{a}$ particles and one $\bar{\textsf{a}}$ particle is dressed by the infinite series of $\beta$ recombination vertices. We introduce the coordinates $r_1{=}x_1{-}y$ and $r_2{=}x_2{-}y$, where $x_1,x_2$ are the positions of the $\textsf{a}$ particles and $y$ is the position of a single $\bar{\textsf{a}}$ particle. After integrating over their common center of mass position, the three particle propagator 
$\mathcal G_3(\bm r,\bm r';\omega)$ obeys 
\begin{equation}
\begin{aligned}
\Big[\omega&-D(\partial_{r_1}^2+\partial_{r_2}^2)
-2D_{\bar{\textsf{a}}}\partial_{r_1}\partial_{r_2}\\
&+\beta\big(\delta(r_1)+\delta(r_2)\big)\Big]\mathcal G_3
=\delta^{(2)}(\bm r-\bm r').
\end{aligned}
\label{eq:1d-triplet-resolvent}
\end{equation}
The transformation 
\begin{equation}
u_1=r_1,\qquad
u_2=\frac{Dr_2-D_{\bar{\textsf{a}}}r_1}
{\sqrt{D^2-D_{\bar{\textsf{a}}}^2}}
\label{eq:1d-isotropic-coordinates}
\end{equation}
makes the diffusion operator isotropic, $D\nabla_{\bm u}^2$. We are interested in the low-frequency solution of this equation. To this end, we introduce the length scale  $L_\omega=\sqrt{D/\omega}$, and rescale the coordinates as $\bm u=L_\omega\bm z$. After dividing the differential operator by $\omega$, the dimensionless strength of each contact term becomes
\begin{equation}
\lambda_\omega=\frac{\beta L_\omega}{D}
=\frac{\beta}{\sqrt{D\omega}}.
\label{eq:1d-contact-strength}
\end{equation}
The boundary conditions imposed by the delta functions across either contact line give
\begin{equation}
[\mathcal G_3]_-^+=0,\qquad
[\partial_{z_\perp}\mathcal G_3]_-^+
=\lambda_\omega\mathcal G_3\big|_{\mathrm{line}},
\label{eq:1d-contact-jump}
\end{equation}
where the Green function is expressed in the rescaled coordinates and $z_\perp$ is the signed normal coordinate. For any fixed microscopic $\beta{>}0$, $\lambda_\omega{\to}\infty$ as $\omega\to0$. Regularity at fixed macroscopic coordinates, away from the source and the line intersection, then requires the limiting Green function to vanish on both contact lines. This result is consistent with the RG flow of the recombination rate $\beta$ discussed in the main text. The delta functions therefore impose the Dirichlet boundary conditions at the absorbing lines $u_1{=}0$ and
$D_{\bar{\textsf{a}}}u_1{+}
\sqrt{D^2{-}D_{\bar{\textsf{a}}}^2}\,u_2{=}0$. This defines two inequivalent types of wedge, with openings
\begin{equation}
\Theta_{\mathrm{in}}=\arccos(D_{\bar{\textsf{a}}}/D)
\label{eq:1d-wedge-angles}
\end{equation}
and $\Theta_{\mathrm{out}}
{=}\pi {-} \Theta_{\mathrm{in}}$. In the outer sector, the $\bar{\textsf{a}}$ particle lies on one side
of both $\textsf{a}$ particles. In the inner sector, it lies between them. There is no delta function at $x_1{=}x_2$ since the same-species coincidence is not absorbing.

Under these conditions, we construct the exact solution of the limiting Dirichlet problem obtained from Eq.~\eqref{eq:1d-triplet-resolvent} using polar coordinates $(r,\vartheta)$ in the sector $0<\vartheta<\Theta$. The angular Dirichlet modes are $\sin(\mu_n\vartheta)$, with $\mu_n{=}n\pi/\Theta$. Regularity at the origin, decay at infinity, and the radial source condition give the Green function normalized to a unit source in the $\bm u$ plane, $\mathcal G_\Theta{=}\sqrt{1{-}D_{\bar{\textsf{a}}}^2/D^2}\,\mathcal G_3$:
\begin{equation}
\begin{aligned}
\mathcal G_\Theta(r,\vartheta;r',\vartheta';\omega)
={}&\frac{2}{D\Theta}\sum_{n=1}^{\infty}
\sin(\mu_n\vartheta)\sin(\mu_n\vartheta')\\
&\times I_{\mu_n}(r_{<}/L_\omega)
K_{\mu_n}(r_{>}/L_\omega),
\end{aligned}
\label{eq:1d-wedge-resolvent}
\end{equation}
where $r_{<}{=}\min(r,r')$, $r_{>}{=}\max(r,r')$, and $K_{\mu_n}(z), I_{\mu_n}(z)$ are modified Bessel functions.
We regularize the local branching source by a microscopic point splitting,
$r'{\sim} l$. Since $I_{\mu_n}(l/L_\omega){\propto}
(l/L_\omega)^{\mu_n}$, the lowest angular mode controls the
long-distance suppression of the source. Equivalently, the
three-particle survival probability at long times scales becomes 
\begin{equation}
S_{3,\Theta}(t)\propto
\left(\frac{l}{\sqrt{Dt}}\right)^{\pi/\Theta}.
\label{eq:1d-triplet-survival}
\end{equation}
Multiplying the branching rate by the survival factor and the diffusive
time scale $L^2/D$ gives
\begin{equation}
\bar\Gamma_{\textsf{a}}(L)\propto
\frac{\Gamma_{\textsf{a},0}L^2}{D}
\left(\frac{l}{L}\right)^{\pi/\Theta}
\propto L^{2-\pi/\Theta}.
\label{eq:1d-branching-scaling}
\end{equation}
Thus the branching eigenvalue is $2-\pi/\Theta$. It lies within the range $(0,1)$ in the outer sector and is negative in the inner sector. At equal diffusive constants, $D_{\textsf{u}}{=}D_{\textsf{d}}$, the two exponents are $1/2$ and $-1$, respectively.

A few comments are in order. First, any slight deviation from the perfect absorption point allows unlike particles to pass each other before annihilation, generating outer-sector weight even from an initially inner ordering. Consequently, the relevant exponent is always
$\nu_{\textsf{a}}^{-1}=2-\pi/\Theta_{\mathrm{out}}$, reproducing Eq.~\eqref{eq:nu:G:d1} given in the main text. The inner-sector exponent applies only when the source and the dynamics confine the triplet to that ordering, as for an inner source with perfectly absorbing contacts imposed from the ultra-violet.

Second, allowing same-species annihilation for both species makes an additional absorbing line with $x_1{=}x_2$ for the triplet considered above. This bisects the outer wedge, while leaving the inner wedges unchanged. For a generic source, the leading branching eigenvalue becomes
\begin{equation}
2-\frac{\pi}{\max\{\Theta_{\mathrm{in}},
\Theta_{\mathrm{out}}/2\}}<0,
\label{eq:1d-same-species-exponent}
\end{equation}
because both openings are smaller than $\pi/2$ for finite positive
diffusive constants. At $D_{\textsf{u}}{=}D_{\textsf{d}}$, all wedges have
opening $\pi/3$, recovering the one-component parity-conserving
branching eigenvalue $-1$ \cite{cardy1998field}.

\section{Calculation of the lifetime for the active phase\label{App:InstMS}}

\begin{figure}[t!]
\centerline{\includegraphics[width=0.95\columnwidth]{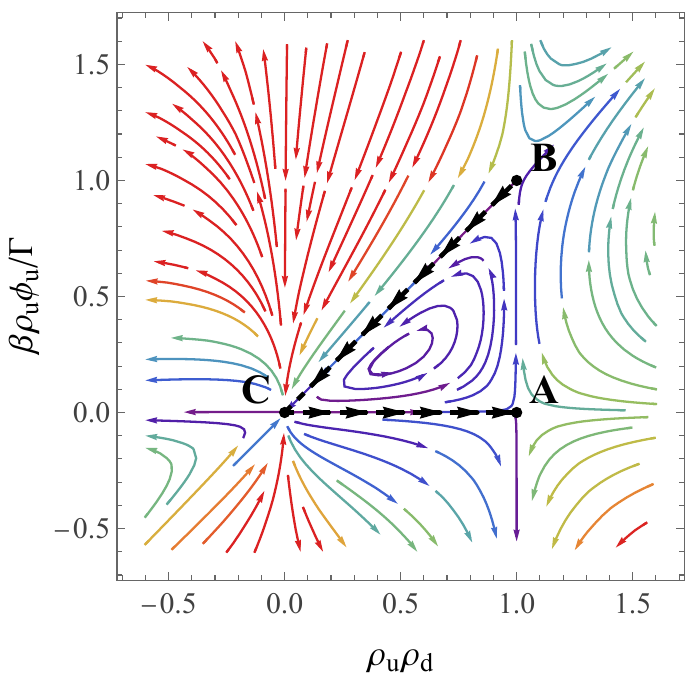}
}
\caption{Phase portrait for zero-dimensional version of Eqs.~\eqref{eq:App:EOM} on the plane $\{\rho_{\textsf{u}}\rho_{\textsf{d}},\beta \rho_{\textsf{u}}\phi_{\textsf{u}}/\Gamma\}$. Black line denotes trajectory from the fixed point B (active phase) to the fixed point A (absorbing state) via the fixed point C.
}
\label{Fig:PhasePortrait}
\end{figure}

In this Appendix, we compute the lifetime $\tau_{\rm MS}$ of the active phase in a finite volume $L^d$. Its exponential dependence on the volume is given by the action of a homogeneous fluctuation (instanton) that connects the active phase to the absorbing state, while the pre-exponential factor is determined by Gaussian fluctuations around it. For an initial state $G_0(\rho)$ in the active phase, this lifetime can be extracted by expanding the generating functional at later time $T$ with $\rho_{\sf{a}}(T)=0$ as $G_T(0){=}1{-}\exp({-}T/\tau_{\rm MS}){\simeq}T/\tau_{\rm MS}$ for $\max\{\Gamma^{-1},L^2/D\}{\ll}T{\ll}\tau_{\rm MS}$ (cf. Eq.~\eqref{eq:Gt:as:D} for a zero-dimensional case). Here we set the coefficient in front of the exponential, $\exp({-}T/\tau_{\rm MS})$, to unity, which assumes that the initial distribution is close to the metastable state. For example, for an initial Poisson distribution with the uniform average density $\Gamma/\beta$, this coefficient differs from unity only by an exponentially small amount, which is beyond our accuracy. Writing $G_T$ as the path integral with the action \eqref{eq:S:final} on the time interval $0{<}t{<}T$, we find
\begin{equation}
\frac{1}{\tau_{\rm MS}}=\frac{d}{dT}\,
\frac{\displaystyle\int_{\rho_{\textsf{a}}(T)=0}\!\!\!\mathcal{D}\rho_{\textsf{a}}\mathcal{D}\phi_{\textsf{a}}\,e^{i\mathcal{S}_{\textsf{eff}}}\,G_0(\rho_{\textsf{a}}(0))}
{\displaystyle\int_{\rho_{\textsf{a}}(T)=1}\!\!\!\mathcal{D}\rho_{\textsf{a}}\mathcal{D}\phi_{\textsf{a}}\,e^{i\mathcal{S}_{\textsf{eff}}}\,G_0(\rho_{\textsf{a}}(0))} .
\label{eq:App:ratio}
\end{equation}
The fields $\phi_{\textsf{a}}$ are not fixed at the boundaries for both integrals. The denominator is equal to unity, but it will be convenient to keep it in this form for normalization purposes. 

\subsection{Instanton}
First, we need to identify a classical solution of the equations of motion (instanton) that dominates the path integral in the numerator of Eq.~\eqref{eq:App:ratio}. To this end, we consider the equations of motion for the hydrodynamic action \eqref{eq:S:final}:
\begin{gather}
(\partial_t{-}D_{\textsf{a}}\nabla^2) \phi_{\textsf{a}} {=} {-} \rho_{\bar{\textsf{a}}} [\beta  \phi_{\textsf{u}}\phi_{\textsf{d}}{-}\Gamma_{\bar{\textsf{a}}} \rho_{\bar{\textsf{a}}}\phi_{\bar{\textsf{a}}}] {-} \Gamma_{\textsf{a}} (1{-}2\rho_{\textsf{u}}\rho_{\textsf{d}}) \phi_{\textsf{a}}, \notag \\
(\partial_t{+}D_{\textsf{a}}\nabla^2) \rho_{\textsf{a}} {=}{-}(1{-}\rho_{\textsf{u}}\rho_{\textsf{d}}) [\beta \phi_{\bar{\textsf{a}}}  {-} \Gamma_{\textsf{a}}\rho_{\textsf{a}}] .
\label{eq:App:EOM}
\end{gather}
We note that these equations possess the following global integral of motion: $\int d^d\bm{x}\sum_{\textsf{a}}s_{\textsf{a}}\rho_{\textsf{a}}\phi_{\textsf{a}}{=}C$ that corresponds to the conservation of total number of particles in the model, cf. Eq. \eqref{eq:dens:rho:phi}. For the half-filled case considered here, $C{\equiv}0$. 

Equations \eqref{eq:App:EOM} have a fixed point A at $\rho_{\textsf{u}}{=}\rho_{\textsf{d}}{=}1$ and $\phi_{\textsf{u}}{=}\phi_{\textsf{d}}{=}0$, which corresponds to the absorbing state, and a fixed point B at $\rho_{\textsf{u}}{=}\rho_{\textsf{d}}{=}1$ and $\phi_{\textsf{u}}{=}\phi_{\textsf{d}}{=}\Gamma/\beta$, corresponding to the active phase. In addition, there is a fixed point C at $\rho_{\textsf{u}}{=}\rho_{\textsf{d}}{=}0$ and $\phi_{\textsf{u}}{=}\phi_{\textsf{d}}{=}0$. All three fixed points possess unstable directions (see Fig.~\ref{Fig:PhasePortrait}).

As one can see, a system that reaches the fixed point B (active phase) can flow back to the fixed point A (absorbing state) via the fixed point C. To find the corresponding homogeneous solution, it is convenient to introduce the variables $\rho{=}\rho_{\textsf{u}}\rho_{\textsf{d}}$ and $\phi{=}\rho_{\textsf{u}}\phi_{\textsf{u}}{=}\rho_{\textsf{d}}\phi_{\textsf{d}}$, cf. Eq. \eqref{eq:dens:rho:phi}. Neglecting spatial derivatives, we then find
\begin{equation}
\partial_t \phi = \Gamma \rho \phi - \beta \frac{\phi^2}{\rho} , \quad 
\partial_t \rho = -(1-\rho)(2\beta \phi-\Gamma \rho)  .
\label{eq:xy}
\end{equation}
We are interested in solutions of the above equations with the following boundary conditions:
\begin{equation}
  \rho(-\infty)=1, \, \phi(-\infty)=\frac{\Gamma}{\beta}, \quad 
  \rho(+\infty)=\phi(+\infty)=0 .
\end{equation}
The sought solution is
\begin{equation}
  \bar{\phi}=\frac{\Gamma}{\beta}\bar{\rho}= \frac{\Gamma}{\beta} \frac{1}{1+e^{\Gamma t}}.
\end{equation}
In terms of the original fields, the corresponding solution reads
\begin{equation}
    \rho_{\textsf{a}}=\frac{1}{[1+e^{\Gamma t}]^{\Gamma_{\bar{\textsf{a}}}/\Gamma}}, \qquad \phi_{\textsf{a}} = \frac{\Gamma/\beta}{[1+e^{\Gamma t}]^{\Gamma_{{\textsf{a}}}/\Gamma}}  .
    \label{eq:App:sol:rho-phi}
\end{equation}
We note that this solution corresponds to a vanishing Hamiltonian, $H=0$.
Therefore, we find
\begin{gather}
iS^{BC}_{\rm eff} {=}\sum_{\textsf{a}} \int\limits_{-\infty}^\infty dt\, \phi_{\textsf{a}}\partial_t \rho_{\textsf{a}} {=} {-} \sum_{\textsf{a}} \int\limits_{-\infty}^\infty d\tau \frac{e^{\tau} \Gamma_{\bar{\textsf{a}}}/\beta}{(1+e^{\tau})^2} 
 {=} {-}\frac{\Gamma}{\beta} .
\end{gather}
The fixed point C corresponds to the final condition $\rho_{\textsf{a}}(T){=}0$ in the numerator of Eq.~\eqref{eq:App:ratio}. The solution connecting the fixed points C and A is trivial, $\phi_{\textsf{a}}{=}0$, and thus does not contribute to the action.
Hence, the total hydrodynamic action evaluated on this solution is $iS^{BCA}_{\rm eff} = -L^d \Gamma/\beta$, and $1/\tau_{\rm MS}$ is proportional to the exponentially suppressed factor $\propto\exp\{-L^d \Gamma/\beta\}$.

The instanton \eqref{eq:App:sol:rho-phi} is not unique. In addition to the position of its center, $t\rightarrow t-t_0$, it can be transformed by the symmetry $\rho_{\textsf{a}}{\to}e^{i s_{\textsf{a}}\theta}\rho_{\textsf{a}}$, $\phi_{\textsf{a}}{\to}e^{-i s_{\textsf{a}}\theta}\phi_{\textsf{a}}$ of the action \eqref{eq:S:final}, which is related to the conservation of the total number of particles. Therefore, there are two zero modes among the fluctuations around the instanton.

Next, we discuss the calculation of the prefactor in $1/\tau_{\rm MS}$, which involves Gaussian fluctuations around the instanton as well as a non-perturbative account of the zero modes.

\subsection{Gaussian fluctuations and zero modes\label{App:G:2}}

For the sake of simplicity, we consider fluctuations in the symmetric case, $\Gamma_{\textsf{u}}{=}\Gamma_{\textsf{d}}{=}\Gamma/2$ and $D_{\textsf{u}}{=}D_{\textsf{d}}{=}D/2$. We write $\rho_{\textsf{a}}{=}\bar{\rho}^{1/2}{+}\delta\rho_{\textsf{a}}$ and $\phi_{\textsf{a}}{=}(\Gamma/\beta)(\bar{\rho}^{1/2}{+}\delta\phi_{\textsf{a}})$. We also introduce the symmetric and antisymmetric field combinations
\begin{equation}
\delta\rho_{\pm}=\frac{\delta\rho_{\textsf{u}}\pm\delta\rho_{\textsf{d}}}{\sqrt{2}},\qquad \delta\phi_{\pm}=\frac{\delta\phi_{\textsf{u}}\pm\delta\phi_{\textsf{d}}}{\sqrt{2}} .
\end{equation}
The Gaussian action for fluctuations, expanded in real spatial harmonics (one for each wave vector $\bm{q}$), is given by
\begin{gather}
i\mathcal{S}^{(2)}_{\textsf{eff}}{=}\frac{\Gamma L^d}{\beta}\sum_{\bm{q}}\sum_{\sigma=\pm}\int dt\Bigl[\delta\phi_{\sigma}\Bigl(\partial_t{-}\frac{Dq^2}{2}\Bigr)\delta\rho_{\sigma}
{+}\frac{a_\sigma}{2}\,\delta\rho_{\sigma}^2\notag\\
{+}b_\sigma\,\delta\rho_{\sigma}\delta\phi_{\sigma}{+}\frac{c_\sigma}{2}\,\delta\phi_{\sigma}^2\Bigr] ,
\label{eq:App:S2}
\end{gather}
where $\bm{q}{=}2\pi\bm{n}/L$, and
\begin{equation}
\begin{aligned}
a_+&=2\Gamma\bar{\rho}, & b_+&={-}\frac{\Gamma}{2}(1{+}\bar{\rho}), & c_+&=\Gamma(1{-}\bar{\rho}),\\
a_-&=0, & b_-&={-}\frac{\Gamma}{2}(1{-}\bar{\rho}), & c_-&={-}\Gamma(1{-}\bar{\rho}) .
\end{aligned}
\label{eq:App:abc}
\end{equation}
Accordingly, the numerator of Eq.~\eqref{eq:App:ratio} factorizes,
\begin{equation}
G_T(0)=e^{-\frac{\Gamma L^d }{\beta} }\prod_{\bm{q}}Z_{+,q}Z_{-,q} ,
\label{eq:App:factor}
\end{equation}
where $Z_{\sigma,q}$ denotes the integral over a single harmonic in the sector $\sigma$. The integration measure for each harmonic is $(\Gamma L^d /\beta) d\delta\rho_\sigma\, d\delta\phi_\sigma/(2\pi i)$.

For $\bm{q}{\neq}0$, there are no zero modes, and the Gaussian integrals are computed in a standard way. In the sector `$-$', the variable $\delta\rho_-$ enters the action \eqref{eq:App:S2} linearly since $a_-{=}0$. Being a Lagrange multiplier, it forces $\delta\phi_-$ to obey a linear equation without a source. Since fluctuations of the difference of densities of the two species relax to zero in the active phase, we find $Z_{-,q}{=}1$. In the sector `$+$', integration over $\delta\phi_+$ followed by the rescaling $\delta\rho_+{\to}(1{-}\bar{\rho})^{1/2}\delta\rho_+$ results in a quadratic form with the operator ${-}\partial_t^2{+}\omega_q^2{-}2\Gamma^2\bar{\rho}(1{-}\bar{\rho})$, where $\omega_q{=}(\Gamma{+}Dq^2)/2$. Its last term originates from $a_+$. Without this term, the integral is equal to unity for the same reason as in the sector `$-$'. Therefore, $Z_{+,q}^{-2}$ is given by the ratio of the determinants of the above operator and of the operator ${-}\partial_t^2{+}\omega_q^2$, which is equal to $(2\omega_q{-}\Gamma)/(2\omega_q{+}\Gamma)$. Hence,
\begin{equation}
Z_{+,q}=\Bigl(1+\frac{2\Gamma}{Dq^2}\Bigr)^{1/2},\qquad Z_{-,q}=1, \qquad \bm{q}\neq 0 .
\label{eq:App:Zq}
\end{equation}

The homogeneous sector, $\bm{q}{=}0$, contains both zero modes mentioned above. The shift of $t_0$ generates the zero mode in the sector `$+$', $\delta\rho_+{=}\delta\phi_+{\propto}\partial_t\bar{\rho}^{1/2}$, whereas the rotation by the angle $\theta$ generates the zero mode in the sector `$-$', $\delta\rho_-{=}{-}\delta\phi_-{\propto}\bar{\rho}^{1/2}$. The integrals over these modes are not Gaussian and have to be performed exactly. Based on the intuition from the conventional double-well tunneling problem, one can expect integration over $t_0$ to yield the overall factor $T$, while the integrations over $t_0$ and $\theta$ should each produce a square root of the instanton action.

Fortunately, in our case, there is a shortcut that allows us to easily take into account both zero modes. We note that $e^{-\Gamma L^d/\beta}Z_{+,0}Z_{-,0}$ is the generating function of the zero-dimensional problem at $\rho{=}0$. The latter obeys Eq.~\eqref{eq:App:Gteq}, with $\beta$ substituted by $\beta/L^d$. From the semiclassical analysis performed at the end of Appendix~\ref{App:0DRD}, we conclude that $G_T(0)\approx 1 - e^{-T /\tau_{\rm{MS},0} }\simeq T/\tau_{\rm{MS},0}$
where  $1/\tau_{\rm{MS},0}= \frac{\Gamma^2 L^d}{\beta} e^{-\frac{\Gamma L^d}{\beta}}$, cf. Eq.~\eqref{eq:App:lambda1}, and thus 
\begin{equation}
   Z_{+,0}Z_{-,0}= \frac{\Gamma^2 L^d}{\beta}\, T \;.\label{eq:App:tau0}
\end{equation}

Finally, after combining Eqs.~\eqref{eq:App:ratio}, \eqref{eq:App:factor}, \eqref{eq:App:Zq}, and \eqref{eq:App:tau0}, we obtain the main result of this Appendix
\begin{equation}
\frac{1}{\tau_{\rm MS}}=\frac{L^d\,\Gamma^2}{\beta}\,\exp\Bigl({-}\frac{L^d\,\Gamma}{\beta}\Bigr)\prod_{\bm{q}\neq 0}\Bigl(1+\frac{2\Gamma}{Dq^2}\Bigr)^{1/2} .
\label{eq:App:res}
\end{equation}
For $L{\ll}\sqrt{D/\Gamma}$ the product is close to unity, and the lifetime is given by $\tau_{\rm{MS},0}$. For $d{=}1$ the product is equal to $\sinh( L \sqrt{\Gamma/2D})/(L \sqrt{\Gamma/2D})$. Then, for $L{\gg}\sqrt{D/\Gamma}$, we obtain Eq.~\eqref{eq:timeMS:3} in the main text. For arbitrary dimension, the contribution to the product in Eq.~\eqref{eq:App:res} from large wave vectors, $q{\gg}\sqrt{\Gamma/D}$, is $\exp[L^d\Gamma\int_{\bm{q}}1/(Dq^2)]$. It results in the substitution of $1/\beta$ by $1/\beta{-}\int_{\bm{q}}1/(Dq^2)$ in the exponent of Eq.~\eqref{eq:App:res}. This is exactly the one-loop renormalization of the ratio $\Gamma/\beta$, see Appendix~\ref{App:RG}. Thus, fluctuations around the instanton with $\bm{q}{\neq}0$ are responsible for the renormalization of the parameters of the hydrodynamic action in the exponent, cf. Eq.~\eqref{eq:timeMS:1}. For example, for $d{=}2$ and $L{\gg}\sqrt{D/\Gamma}$, cutting off the product at $q{\sim}1/l$ (a numerical factor under the logarithm depends on the way of cutting off and is absorbed into $l$), we find
\begin{equation}
\frac{1}{\tau_{\rm MS}}\propto \frac{\sqrt{D}\Gamma^{3/2} L}{\beta}\exp\Bigl[{-}\frac{L^2\Gamma}{\beta}\Bigl(1{-}\frac{\beta}{2\pi D}\ln\frac{\sqrt{D/\Gamma}}{l}\Bigr)\Bigr] ,
\label{eq:App:res:d2}
\end{equation}
up to a numerical prefactor.

A few comments are in order. Equation \eqref{eq:App:res} is a one-loop result. It requires $ \Gamma L^d/\beta {\gg}1$ and a weak coupling, $\beta\Gamma^{(d-2)/2}/D^{d/2}{\ll}1$. Since the next correction to the exponent is of the order of $( \Gamma L^d/\beta)(\beta\Gamma^{(d-2)/2}/D^{d/2})^2$, the pre-exponential factor in Eq.~\eqref{eq:App:res} is meaningful provided this correction is small. 

We also note that the solution \eqref{eq:App:sol:rho-phi} does not account for fixed spatial boundary conditions for the fields $\rho_{\textsf{a}}$ and $\phi_{\textsf{a}}$. An analysis similar to that in Ref.~\cite{Meerson2011} then suggests a small correction to the action $iS^{BCA}_{\rm eff}$ of order $L^{d-1} (\Gamma/\beta)^{1-1/d}$.

\bibliography{Lindblad-ref,Lindblad-ref-0}
\end{document}